\documentclass[twocolumn,tighten,trackchanges,twocolappendix]{aastex7}
\usepackage{CJK}
\usepackage{amsmath}
\usepackage{multirow}
\usepackage{xspace}
\usepackage{hyperref}
\usepackage[table]{xcolor}
\usepackage[shortlabels]{enumitem}
\usepackage{colortbl}
\DeclareUnicodeCharacter{202F}{\,}
\usepackage{placeins}
\begin{document}
\title{Matching Anisotropic Strange Quark Stars properties with observational Constraints: Implications for Massive Pulsars and Secondary Components of GW190814 and GW200210}		
	\author[0009-0005-3888-1901]{F. Azadi}
	\affil{Physics Department and Biruni Observatory, Shiraz University, Shiraz 71454, Iran}
	\email{farnooshazadi@hafez.shirazu.ac.ir}
			\author[0000-0002-8193-7270]{S. M. Zebarjad}
	\affil{Physics Department and Biruni Observatory, Shiraz University, Shiraz 71454, Iran}
	\email{zebarjad@shirazu.ac.ir}
	\author[0000-0002-3938-5820]{G. H. Bordbar}
\affil{Physics Department and Biruni Observatory, Shiraz University, Shiraz 71454, Iran}
\email{ghbordbar@shirazu.ac.ir}
	\author[0009-0004-8575-0376]{J. Sedaghat}
\affil{Physics Department and Biruni Observatory, Shiraz University, Shiraz 71454, Iran}
\email{j.sedaghat@shirazu.ac.ir}
\correspondingauthor{S. M. Zebarjad}
\email{zebarjad@shirazu.ac.ir}

\begin{abstract}
	The secondary components of gravitational-wave (GW) mergers, such as GW190814 and GW200210, fall within the lower mass gap, challenging current models of compact object structures. In this work, we investigate whether these high-mass objects, along with massive pulsars such as PSR J0740+6620 and PSR J0952$-$0607, can be consistently interpreted as anisotropic strange quark stars (SQSs). The pressure anisotropy is determined self-consistently from the Einstein field equations, with the radial equation of state (EOS) by using  the MIT bag and Nambu--Jona-Lasinio (NJL) frameworks. We perform the calculations with and without the color--flavor-locked (CFL) phase. It is seen that in the absence of the CFL phase, the tidal deformability and causality constraints restrict the maximum masses up to $2.06 \,M_{\odot}$, and neither the isotropic nor the anisotropic configurations can reach the mass-gap region or the secondary-component masses inferred for GW190814 and GW200210. In the presence of CFL phase, for both isotropic and anisotropic configurations, we obtain the allowed range of the bag constant $B$ by imposing the tidal deformability constraint from GW170817 together with the observed mass--radius constraints of compact stars. We show that the  inclusion of the CFL phase with gap parameters $\Delta_{\rm CFL}=200$ and $250\,\mathrm{MeV}$, particularly in the presence of pressure anisotropy, significantly modifies the mass--radius relation and allows SQS configurations to reach the lower mass-gap region while satisfying the relevant observational constraints. Finally, we evaluate the compactness, surface redshift, and Buchdahl–Andréasson bound for anisotropic configurations, as well as the Buchdahl limit for isotropic cases.
\end{abstract}
\section{Introduction}
In the final stage of stellar evolution, once nuclear fusion reactions cease within a luminous star, gravitational forces begin to outweigh the internal pressure generated by fusion. This imbalance can result in the formation of an extremely dense stellar object known as a compact star \citep{Glendenning2012,Schmitt2010,Karttunen2007,Kumar2021}. The true internal structure of compact stars remains one of the most intriguing open questions in astrophysics. Various theoretical models propose different compositions, each leading to distinct physical properties and equations of state (EOSs).

Some models describe compact stars as being composed entirely of hadronic matter, with neutrons as the dominant constituents. The properties of these stars depend on the adopted EOS. Their central densities can reach the order of \(10^{15}\,\mathrm{g\,cm^{-3}}\),  while their radii are less than $14 $ km \citep{Miller918}. Observations of pulsars with masses around \(2\,M_\odot\) provide important constraints on the EOS of dense hadronic matter \citep{Glendenning2012,Wiringa1988,Karami2022,Mazhari2024,Weber2005,Tolos2024,Sedaghat2024}.
  Other models suggest that compact stars may be hybrid in nature.  In these stars, quarks may exist in a deconfined state in the core, while the outer regions consist of hadronic matter. Two main scenarios are proposed: a) An abrupt phase transition between quark matter and hadronic matter, with a sharp boundary. b) A gradual transition, starting with a pure quark core, followed by a mixed phase of quark and hadronic matter, and eventually transitioning into pure hadronic matter toward the outer layers \citep{Glendenning2012,Sedaghat2024,EslamPanah2019,Blaschke2001,Yang2024}. Some theories go further, proposing that compact stars may be entirely composed of quark matter, based on a novel state known as strange quark matter (SQM). Unlike neutron stars, which consist mainly of neutrons, strange quark stars (SQSs) may contain up, down, and strange quarks in a deconfined state. 
%A specific subclass, known as 
 SQSs are believed to form when the pressure and density inside the star become so extreme that up and down quarks convert into strange quarks, resulting in a stable configuration of strange matter \citep{Glendenning2012,Weber2005,Sedaghat2024,Sedaghat2022,Deb2021,Sedaghat-2022,Terazawa1989,Witten1984,Bodmer1971,FarhiJaffe1984}.

SQM is a fascinating theoretical concept in high-energy physics.
% According to hypotheses proposed by researchers such as Weber,
If SQM does exist, it could represent the most stable state of matter under the framework of Quantum Chromodynamics (QCD) \citep{Weber2005}. This idea suggests that SQM might be even more stable than ordinary nuclear matter \citep{Zhang2024}.
However, the existence of stable SQM remains purely theoretical, with no direct experimental confirmation to date \citep{Clemente2025}. Distinguishing between different types of compact stars-whether they are conventional neutron stars, hybrid stars with a quark core, or entirely composed of SQM-is an extremely challenging task. Such differentiation requires highly precise observational data, including pulsar timing, spectral analysis, and gravitational wave signatures \citep{Zhang2024}.
These observations are crucial for placing tighter constraints on the EOS of ultra-dense matter, which governs the internal structure and behavior of compact stars \citep{Zhang2024}.
Researchers have found that the inner structure of neutron stars with about 1.4 $M_\odot$ can be explained well using standard models of hadronic matter-that is, matter made of neutrons and protons. But when it comes to heavier neutron stars, close to twice the Sun's mass, new signs appear that match what we expect from SQM, where quarks and gluons are no longer confined inside particles. These signs strongly suggest that the most massive stable neutron stars may have cores made of SQM \citep{Annala2020}.

In studies of stellar structure, it is commonly assumed that the radial pressure  and the tangential pressure are equal. This assumption leads to an isotropic solution of the structure equations. However, there is no fundamental physical requirement that pressure must be equal in all directions. In fact, under many physical conditions, especially in dense matter, pressure may vary depending on direction. The energy density exhibits a non-trivial dependence on the radial coordinate, while no explicit angular dependence is assumed due to spherical symmetry. As a result, only the radial direction is associated with non-vanishing spatial gradients of the energy density. From a physical perspective, a quark moving in the radial direction effectively experiences spatial variations in the local medium properties, whereas motion in the tangential directions occurs within surfaces of approximately constant density. This directional dependence may lead to different effective interaction rates and transport properties along radial and tangential directions, implying an anisotropic effective mean free path.
	Such anisotropy in the microscopic transport properties can, in general, induce deviations of the quark momentum distribution from perfect isotropic equilibrium (Fermi–Dirac form). At the macroscopic level, these deviations can be encoded as shear stresses in the effective energy–momentum tensor, which ultimately manifest as difference between radial and tangential pressures in relativistic stellar configurations. 
%This pressure anisotropy necessitates an anisotropic solution to the structure equations, 
This pressure anisotropy necessitates an anisotropic solution to the structure equations \citep{anisotrop1,anisotrop2,anisotrop3},
which can provide a more realistic description of stellar behavior \citep{Kumar2021,Becerra2024}. In this work, we perform an analytic study of SQSs under anisotropic conditions to investigate the impact of pressure anisotropy on their structural properties. We first review the main methods used to model anisotropy and then present our approach in detail, explaining how the structural properties of compact stars are obtained within a fully analytic framework. In our analysis, we employ a general three‑parameter quadratic EOS, and all results related to the anisotropy parameter are expressed in terms of these coefficients. We then specify these parameters for two EOSs describing SQM: the Nambu–Jona-Lasinio (NJL) model \citep{Yazdizadeh2019,Ziaei2012,Bordbar2019,Klevansky1992,Pinto2022,Li2020,Buballa1999,Mishustin2000,Hanauske2001,E.Panah2024,Chu2016,Gholami2025} and the MIT bag model \citep{Deb2018,Li2010,Hinterbichler2012,Podder2024,Bordbar2006,Bordbar2013,Bahri2012,Peivand2011,Yazdizadeh2019,Ziaei2012,aziz}.
	
At sufficiently high baryon densities and low temperatures, the formation of the color--flavor-locked (CFL) phase is expected to occur in quark matter. This phase can significantly modify the EOS and consequently affect the structural properties of compact stars. In particular, \citet{Bombaci2021,Roupas2021} showed that the CFL phase can increase the maximum mass of SQSs and allow them to reach the mass-gap region. Therefore, the effects of the CFL phase should also be considered in the present analysis.
	
The structure of the paper is outlined as follows: In  section \ref{ani2}, we present the analytical method for calculating the anisotropy parameter using the MIT bag and NJL EOSs.
% In the next section, we present the method for obtaining the anisotropy parameter based on the parameters of a general quadratic EOS.
  In Section \ref{structure}, we investigate the structural properties, specifically the mass–central pressure and mass–radius relations for two typical bag constants including  $B=50$ and $80~\mathrm{MeV/fm}^{3}$. In section \ref{CFL}, we investigate the color-superconductivity phase consistent with the observational constraints for both the MIT bag and NJL models.
Finally, Section~\ref{compare} analyzes the constraints on compactness and gravitational redshift for both the MIT bag and NJL models.
It is worth noting that the EOS calculations were performed using natural units, whereas the structural properties of the stars were derived using Einstein's field equations in geometrized units.
\section{Analytical calculation of  anisotropy parameter by MIT bag and NJL EOSs}
\label{ani2}
In our model, the pressure is anisotropic, meaning that the radial pressure $P_r$ and the tangential pressure $P_t$ are not equal. The behavior of anisotropy in compact stars is still poorly understood, and several different approaches have been proposed to investigate it. We suppose that both components of pressure are functions of the radial coordinate r. Therefore, the space-time metric remains spherically symmetric.
	There are two main approaches to modeling such systems.\\
	\textbf{Method 1}: A specific formula for the anisotropy parameter ($\Delta(r) = P_t(r)-P_r(r)$) is assumed, and then the TOV equations are solved numerically. This is similar to the approach used by Bowers and Liang \citep{Bowers}.\\
	\textbf{Method 2}: A physically reasonable profile for the energy density ($\epsilon(r)$) is chosen initially. Then, using Einstein's field equations, and the EOS, the radial pressure, tangential pressure, and the anisotropy parameter are calculated analytically. This method, as suggested by \citep{Gleiser2022, Deb2018, Mak2002} does not require the anisotropy parameter to be guessed beforehand.
	Our work builds upon and extends the methods presented in \citep{Deb2018, Mak2002}. In these studies, the authors investigated anisotropic SQSs by first selecting an energy density profile and then solving Einstein's field equations. Specifically, the authors in \citep{Deb2018} present a detailed analysis of SQSs within an anisotropic model and propose candidates for anisotropic stars.
	However, the model utilizes the MIT bag model, which is less accurate than the NJL model and may not effectively capture the true behavior of quarks in SQM. We adopt a similar approach, employing the NJL model as a more accurate and physically grounded method to obtain the structural properties of SQS. We will compare our results with those from the MIT bag model.

We further study several important physical constraints, including the Herrera cracking condition, the causality condition for the sound speeds of both radial and tangential pressure components, and the tidal deformability. We demonstrate that these constraints impose significant additional restrictions on the allowed stellar configurations. In particular, the tidal deformability and the Buchdahl–Andréasson bound were not investigated in the original analysis of \citep{Deb2018}. In addition, we investigate the impact of the color-superconducting phase and demonstrate its important role in determining the structural properties and maximum masses of SQSs.

We begin by deriving the Einstein field equations within the framework of an anisotropic model. This process involves identifying the components of the energy-momentum tensor and substituting them into the field equations to obtain precise relations among physical parameters such as radial pressure, tangential pressure, and energy density.
As previously mentioned, we suppose that radial and tangential pressures are functions of radial coordinate. Therefore, to derive the equation for the structure of a star, we first use the Schwarzschild metric to describe the space-time inside a spherically symmetric, ultra-dense star, as follows  \citep{Deb2018},
\begin{align}
	ds^2=e^{\nu (r)} {dt}^2-e^{\lambda (r)} {dr}^2 -r^2 \left(d\theta ^2+\sin^2 \theta{d\phi} ^2\right).
\end{align}
In this metric, the potentials $\nu$ and $\lambda$ are functions dependent on the radial coordinate r. The energy-momentum tensor for an anisotropic matter distribution is expressed as follows  \citep{Deb2018},
\begin{align}\label{t}
	T_{a}^{b}=\left(
	\begin{array}{cccc}
		-\epsilon  & 0 & 0 & 0 \\
		0 & P_r & 0 & 0 \\
		0 & 0 & P_t & 0 \\
		0 & 0 & 0 & P_t \\
	\end{array}
	\right),
\end{align}
where $\epsilon$ is the energy density, $P_r$ is the radial pressure, and $P_t$ is the tangential pressure. By adopting this metric and the corresponding energy-momentum tensor, and by setting the cosmological constant to zero, the Einstein field equations in the geometrized unit system, where $G = c = 1$ take the following form,
\begin{align}\label{G}
	G_{ab}=8 \pi T_{ab}.
\end{align}
By substituting Eq. \eqref{t} into Eq. \eqref{G}, the Einstein field equations for an anisotropic, spherically symmetric stellar system take the following form \citep{Deb2018},
\begin{align}\label{1}
	e^{-\lambda}\Bigg(\frac{\lambda^{\prime}}{r}-\frac{1}{r^{2}}\Bigg)+\frac{1}{r^{2}}=8\pi \epsilon,
\end{align}
\begin{align}\label{2}
	e^{-\lambda}\Bigg(\frac{\nu^{\prime}}{r}+\frac{1}{r^{2}}\Bigg)-\frac{1}{r^{2}}=8\pi P_{r},
\end{align}
\begin{align}\label{3}
	\frac{e^{-\lambda}}{2}\Bigg(\nu^{''}+\frac{{\nu^{\prime}}^{2}}{2}+\frac{\nu^{\prime}-\lambda^{\prime}}{r}-\frac{\nu^{\prime}\lambda^{\prime}}{2}\Bigg)=8\pi P_{t},
\end{align}
in which $\lambda'$ and $\nu'$ denote the derivatives of the functions $\lambda(r)$ and $\nu(r)$ with respect to the radial coordinate $r$, respectively.
 %A quadratic function provides an excellent fit to NJL EOS over the relevant range of energy densities. Therefore, the analytical calculations presented in this work are based on the following general three-parameter quadratic representation of the EOS:
% \begin{equation}
% 	P(r) = -\beta_0 + \beta_1 \epsilon(r) + \beta_2 \epsilon(r)^2.
% \end{equation} 
% Here $\beta_0$ must be positive to satisfy the bag constant requirements; $\beta_1$ must be positive to ensure a positive speed of sound; and we consider $\beta_2>0$ to be consistent with our NJL model EOS obtained in Appendix \ref{appendix1}. The resulting expressions for the radial pressure, tangential pressure, and anisotropy parameter can therefore be applied to any quark‑matter EOS with the same functional form by simply substituting the corresponding coefficients. In the following we present this methodology in detail.
The mass function associated with a spherically symmetric stellar system is defined as follows,
\begin{align}\label{24}
	%m_{eff}=m%+\frac{E^{2}}{8\pi}
	m(r)=4\pi\int_{0}^{r} \epsilon(r')\, r'^{2} \,dr'.%+\frac{E^{2}}{8\pi}
\end{align}
By applying Eq. \eqref{24}, and in conjunction with Eq. \eqref{1}, the result is obtained as follows,
\begin{align}\label{25}
	e^{-\lambda(r)}=1-\frac{2m(r)}{r}.%+\frac{q^{2}}{r^{2}}
\end{align}
Following \citep{Deb2018,Mak2002} to obtain singularity free
monotonically decreasing SQM energy density function, $\epsilon(r)$, we define
\begin{align}\label{26}
	\epsilon(r)=\epsilon_{c}\Bigg[1-\Bigg(1-\frac{\epsilon_{0}}{\epsilon_{c}}\Bigg)\frac{r^{2}}{R^{2}}\Bigg],
\end{align}
where, $R$ is the radius of the star and $\epsilon_{c}$ corresponds to the central density of the star, while $\epsilon_{0}$ characterizes the surface density. We have chosen this quadratic profile for two reasons:
\textbf{First}, It is the simplest polynomial function that strictly satisfies all necessary boundary and  conditions for a compact stellar interior: it is finite at the center $(\epsilon(r=0)=\epsilon_c)$, has a vanishing density gradient at the center $(d\epsilon/dr_{r=0}=0)$, and is monotonically decreasing throughout the star.
	\textbf{Second}, the SQM is self-bound and therefore, at the surface where pressure vanishes, the energy density remains strictly positive. By keeping $\epsilon_0$ as a free non-zero parameter, our profile explicitly captures the fundamental self-bound nature of SQS.
A limitation of the adopted quadratic energy-density profile is that it is phenomenological rather than being derived directly from the underlying microphysics of dense quark matter. Consequently, although it satisfies  physical conditions and captures the self-bound nature of SQSs through a finite surface density, it may not fully reproduce the detailed density distribution predicted by more sophisticated microscopic models. Nevertheless, its mathematical simplicity allows to perform an analytical calculation.
From Eqs.\eqref{24}--\eqref{26}, together with the Einstein field equations, Eqs. \eqref{1}--\eqref{3}, and the EOS we obtain expressions for the physical parameters $\lambda(r)$, $\nu^{\prime}(r)$, $\epsilon(r)$, $P_r(r)$ and $P_t(r)$ in Appendix \ref{f1}.
In the next section, we explain how the structural properties such as  mass-central pressure relations and mass-radius plots are calculated by knowing anisotropy parameter, $\Delta(r)$. To this end we obtain the parameters of  EOS by using NJL and MIT bag models in Appendix \ref{appendix1}. The parameters ($\beta_{0},\,\beta_{1},\,\beta_{2}$) of EOSs for these models are shown in Table \ref{tab:eosNM}.
\section{Structural properties of SQSs}
\label{structure}
	In this section, we demonstrate how the mass-central pressure and mass-radius curves can be obtained using the parameters of the  EOS and the anisotropy parameter. 	
	 In this part, we systematically compute three key curves for our EOSs:
	\begin{enumerate}[A)] 
		\item The mass versus central pressure curve,
		\item The anisotropy parameter as a function of radial coordinate,
		\item The mass versus radius profile.
	\end{enumerate}
		Furthermore, to better illustrate how anisotropy modifies these profiles, the corresponding isotropic curves are plotted alongside them for comparison. These isotropic profiles are derived from the TOV equations \citep{Ziaei2012}.
	
Our primary objective is to investigate whether anisotropy can lead to the formation of massive compact objects, particularly those lying within the mass-gap region \citep{E.Panah2024,MG}.%)In the following analysis, we show that, even when relatively soft EOSs are considered, sufficiently high masses cannot be achieved in the anisotropic configuration. This result motivates us to explore anisotropic stellar configurations in the color-superconducting phase and to investigate whether they can account for compact objects with such high masses. This analysis will be presented after this section.%
  By incorporating the anisotropy parameter and imposing the boundary condition that its radial derivative vanishes at the stellar surface, i.e., $\Delta^{\prime}(R) = 0$ \citep{Deb2018}, together with Eqs.~\eqref{ecn}, we derive the mass–central pressure and mass–radius relations. 		We begin by analyzing the mass–central pressure relationship in detail.
	
\begin{figure}
		\centering
		\includegraphics[width=\columnwidth]{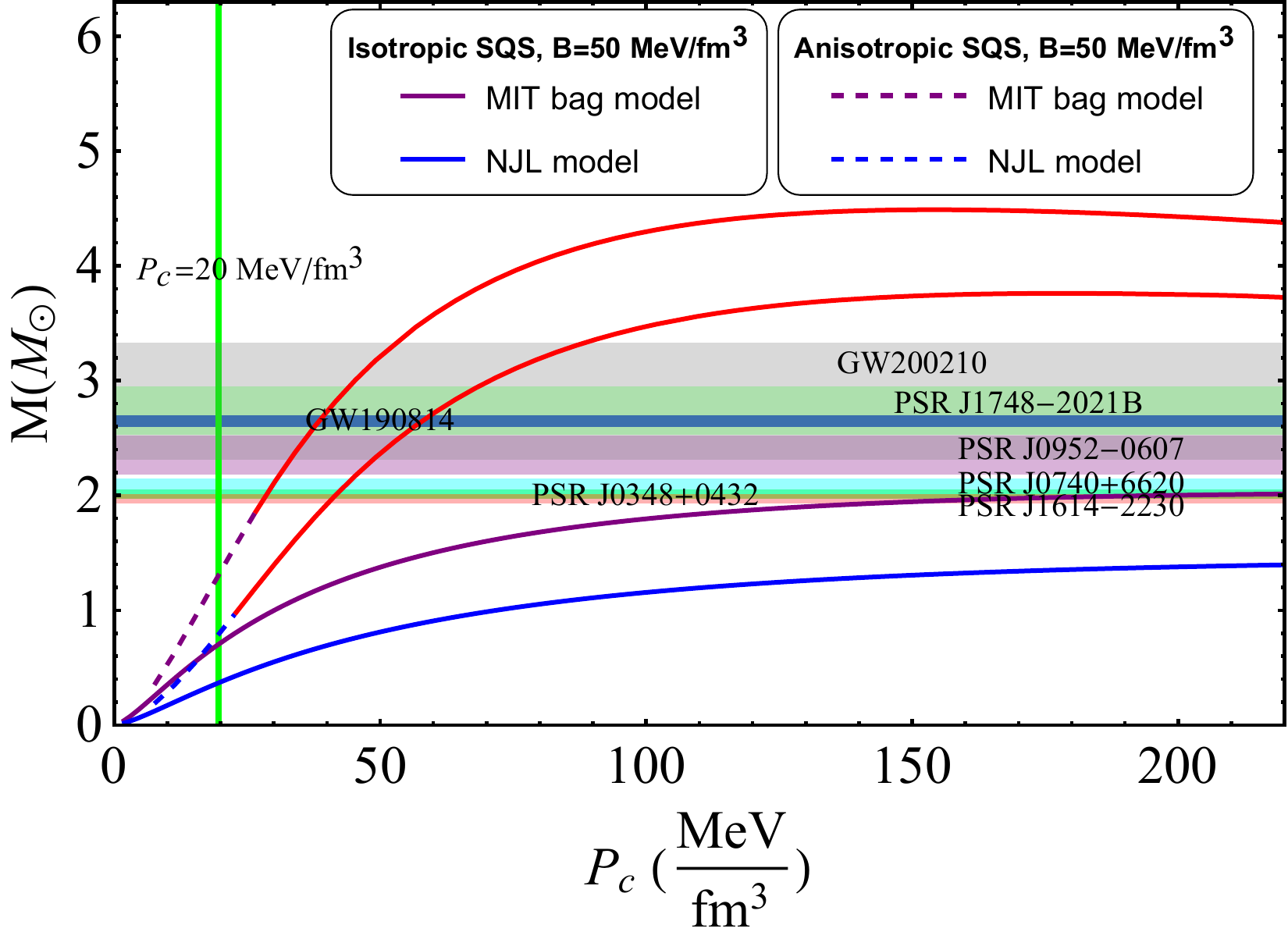}
		\includegraphics[width=\columnwidth]{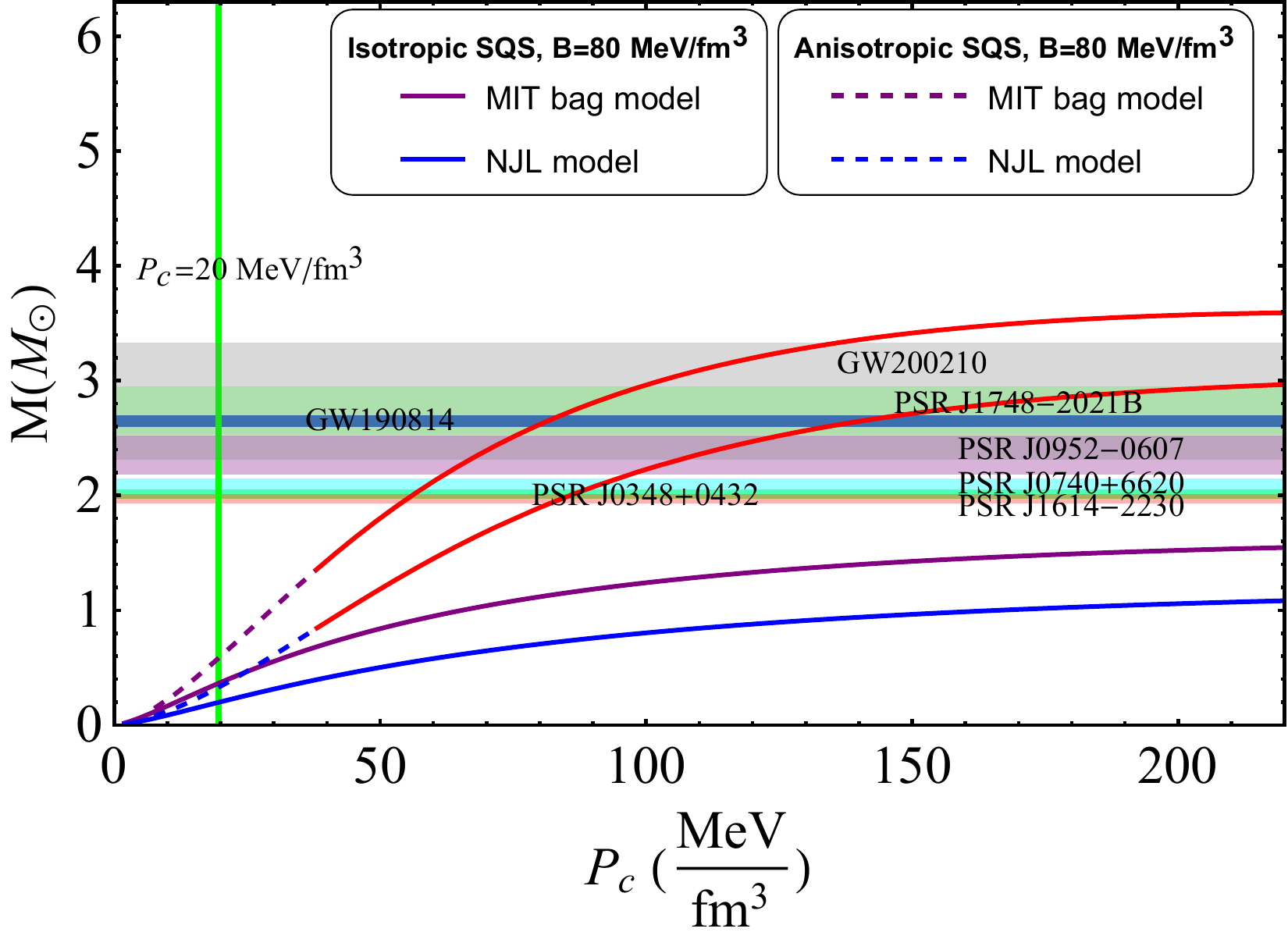}
			\caption{Mass versus central pressure for SQSs for isotropic and anisotropic cases with bag constants $B=50$ and $80\,\mathrm{MeV/fm^3}$. The horizontal light gray band indicates the constraint from the compact object merger GW200210. Various other observational constraints are overlaid as horizontal shaded bands, color-coded as follows: cyan for PSR J0740+6620, light green for PSR J0348+0432, red for PSR J1614-2230, purple for PSR J0952-0607, blue for GW190814, and dark green for PSR J1748-2021B. In the anisotropic configurations, the solid red lines indicate the physically unacceptable region where the tangential sound speed violates the causality condition.
		}
		\label{pcmn}
	\end{figure}

	\textbf{A) Analysis of the Mass–Central Pressure Curve:}
	Now, we investigate the relationship between mass and central pressure within the obtained EOSs. 
To investigate the differences between the MIT and NJL models for isotropic and anisotropic configurations, we consider two typical values of the bag constant $B=50$ and $80~\mathrm{MeV/fm}^{3}$.  Figure~\ref{pcmn} presents the dependence of the gravitational mass of SQSs on the central pressure $P_c$ for both the NJL and MIT bag models.
%	 We consider isotropic and anisotropic configurations for these two %values of the bag constant.
%	Figure~\ref{pcmn} presents the dependence of the gravitational mass of SQSs on the central pressure \(P_c\) for both the  
%	NJL model and MIT bag model, considering  isotropic and anisotropic  cases for two different values of the bag constant, \textcolor{black}{$B=50$ and $80$ $\frac{MeV}{fm^3}$}. 
Several important features can be extracted from these plots.
	First, the plots display a limiting behavior of the stellar mass as 
	\(P_c\) increases which clearly demonstrate the existence 
	of a maximum mass for anisotropy and isotropy SQSs. In our analysis, we gradually increase the central pressure until the derivative of mass with respect to central pressure remains non-negative, i.e., $\frac{dM}{dP_c} \geq 0$ \citep{Chandrasekhar1964, baner,baner2}.
	Second, a comparison between the NJL and MIT bag model reveals that for a fixed value of 
	central pressure \(P_c\) and the same value of the bag constant, the NJL 
	model predicts lower stellar masses than the MIT bag model. This outcome can 
	be traced to the different ways quark interactions are incorporated. In the MIT bag model the interactions are represented globally by a constant bag pressure, leading to a constant speed of sound, which is oversimplified (see Appendix \ref{sos}). In contrast, in the NJL model the interactions are incorporated dynamically through the generation of effective quark masses. This mechanism results in a softer EOS and, consequently, significantly smaller maximum masses compared with the MIT bag model. In this sense, the inclusion of dynamical quark interactions in the 	NJL framework reduces the overall mass that the star can sustain. 	
Third, in the anisotropic case, as shown in Fig. \ref{pcmn}, the corresponding curves are divided into two regions, represented by dashed lines and solid red lines. 
	The dashed lines satisfy the causality condition for the tangential sound speed ($0 \leq v_t^2 \leq 1$). The solid red lines indicate the regions where this condition is violated.
%	The dashed lines correspond to the physically acceptable configurations, whereas the solid red lines mark the central-pressure range where the tangential sound speed violates the causality condition. 
	This feature is explicitly shown in Appendix \ref{sos} for  anisotropic configurations. Consequently, although anisotropy enables the stellar configurations to support larger masses, these high-mass configurations cannot be regarded as physically viable, as they lie in a region where the causality condition is violated. 
 In order to investigate the effect of anisotropy in a physically consistent regime, we consider a typical central pressure such as \(P_c = 20 \, \text{MeV}/\text{fm}^3\),  for which the causality condition is satisfied for both the radial and tangential components. 
In the following analysis, we investigate the behavior of the anisotropy parameter for SQSs with two values of the bag constant, $B=50$ and  \(80\, \text{MeV}/\text{fm}^3\).

\begin{figure}
		\centering
			\includegraphics[width=8.5cm]{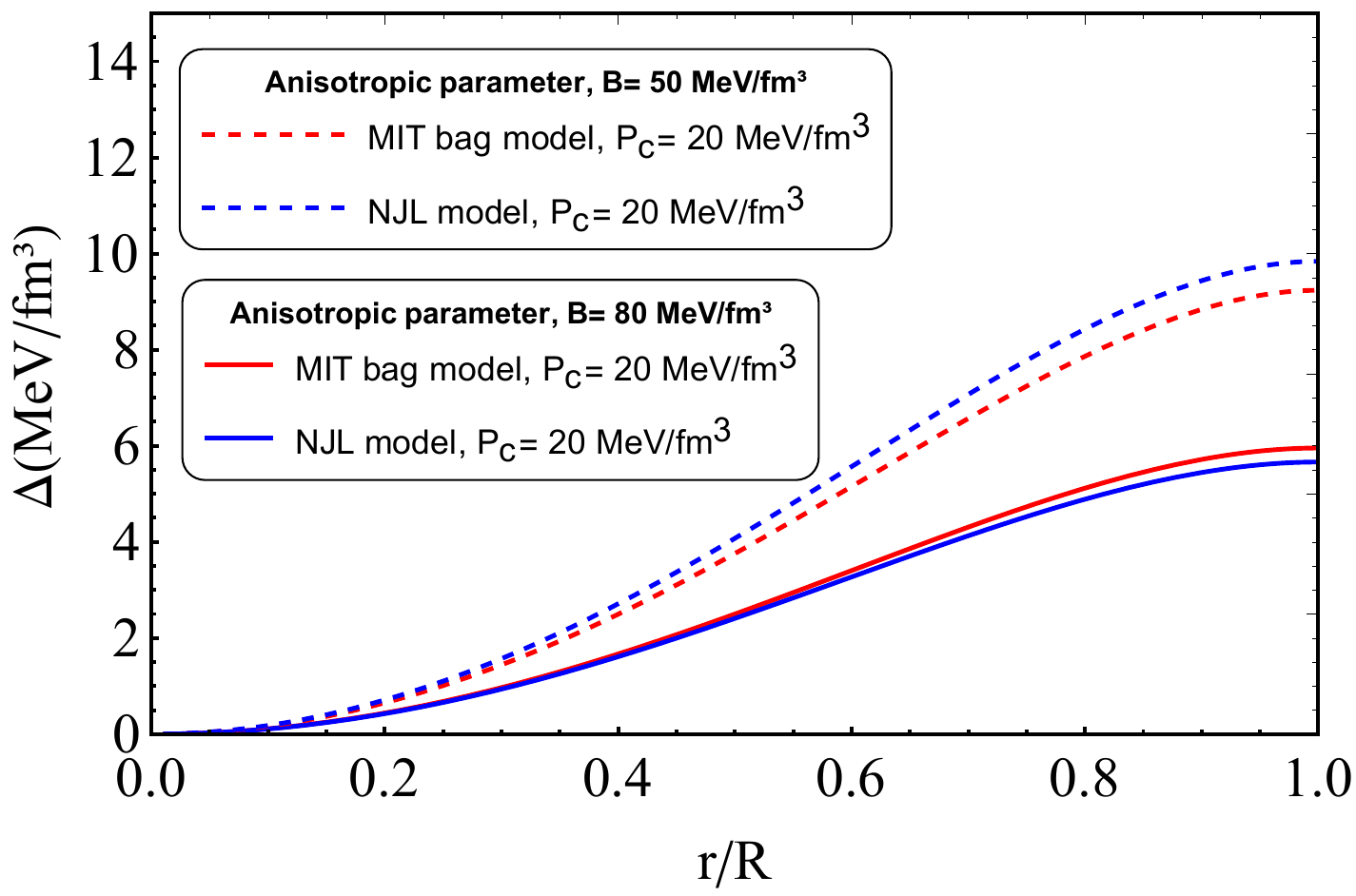}
		\caption{Variation of $\Delta$ as a function of the radial coordinate $r/R$  for two different bag constants, $B=50$ and $80\,\mathrm{MeV/fm^3}$}.
		\label{delmn}
	\end{figure}

	\textbf{B) Analysis of the Anisotropy Parameter Behavior:}
We analyze the behavior of pressure anisotropy by plotting the anisotropy parameter $\Delta$ as a function of the radial coordinate $r$. The profiles are obtained at a fixed central pressure of $P_c=20\,\text{MeV}/\text{fm}^3$ for different values of the bag constant $B$. This central pressure corresponds to stellar configurations that satisfy the causality condition. We then present the corresponding mass--radius relations.
%	Prior to presenting the mass-radius curve, we analyze the anisotropy parameter as a function of the radial coordinate at a fixed central pressure of \textcolor{black}{ \(P_c = 20 \, \text{MeV}/\text{fm}^3\)} and different values of the bag constant. 
	This investigation is carried out for both the  NJL model and MIT bag model, allowing for a more detailed analysis of pressure anisotropy and its influence on the internal structure of SQSs.
	Figure~\ref{delmn} depicts the behavior of the anisotropy parameter 
	\(\Delta = P_{t}(r) - P_{r}(r)\) as a function of the normalized radial coordinate 
	\(\tfrac{r}{R}\), at a central pressure of 
	\(P_c = 20 \, \text{MeV}/\text{fm}^3\). The horizontal axis represents the 
	dimensionless radial coordinate \(\frac{r}{R}\), ranging from the center 
	(\(r=0\)) to the stellar surface (\(r=R\)).   
	The figure shows that the anisotropy increases monotonically from the center 
	outward, reaching its maximum value near the surface. This indicates that the 
	tangential pressure exceeds the radial pressure most strongly in the outer 
	layers of the star. At the stellar center, spherical symmetry enforces 
	\(P_r(0) = P_t(0)=P_c\), so that \(\Delta(0)=0\). 
	As one moves outward, the radial 
	pressure \(P_r\) gradually decreases and must vanish at the stellar surface in 
	order to match smoothly with the vacuum exterior. The tangential pressure 
	\(P_t\), however, is not subject to the same boundary condition and may remain 
	finite at \(r=R\). Consequently, \(\Delta\) attains its maximum at the surface, 
	where \(P_r \to 0\) but \(P_t\) does not vanish. Physically, this behavior can be 
	interpreted as the manifestation of residual tangential stresses in the outer 
	layers of SQM, which are not suppressed in the same way as the 
	radial component. 
%	A clear distinction between the NJL model and the MIT bag model is that the magnitude of 
%	\(\Delta\) is consistently larger in the NJL case for the same value of the bag constant.
%	In other words, the NJL model predicts stronger anisotropic effects than the MIT bag model. This behavior is again explained by the different treatment of quark interactions in the two models discussed earlier.
%	 The density‑dependent effective quark masses in the NJL model soften the EOS and produce steeper pressure gradients.
% Consequently, the difference between tangential and radial pressures becomes larger, leading to an enhanced anisotropy parameter compared with the MIT case. 
Furthermore, the results indicate that a decrease in the bag constant leads to an increase in anisotropy, which is a  consequence of the stiffening of the EOS.
	In the next step of our analysis, we examine the mass-radius curve for both the MIT and NJL models. 
%	This investigation enables a more detailed evaluation of the structural behavior of SQSs within each framework and highlights the differences in their predictions regarding key physical properties such as maximum mass and stellar radius.
		\begin{figure}
\includegraphics[width=\columnwidth]{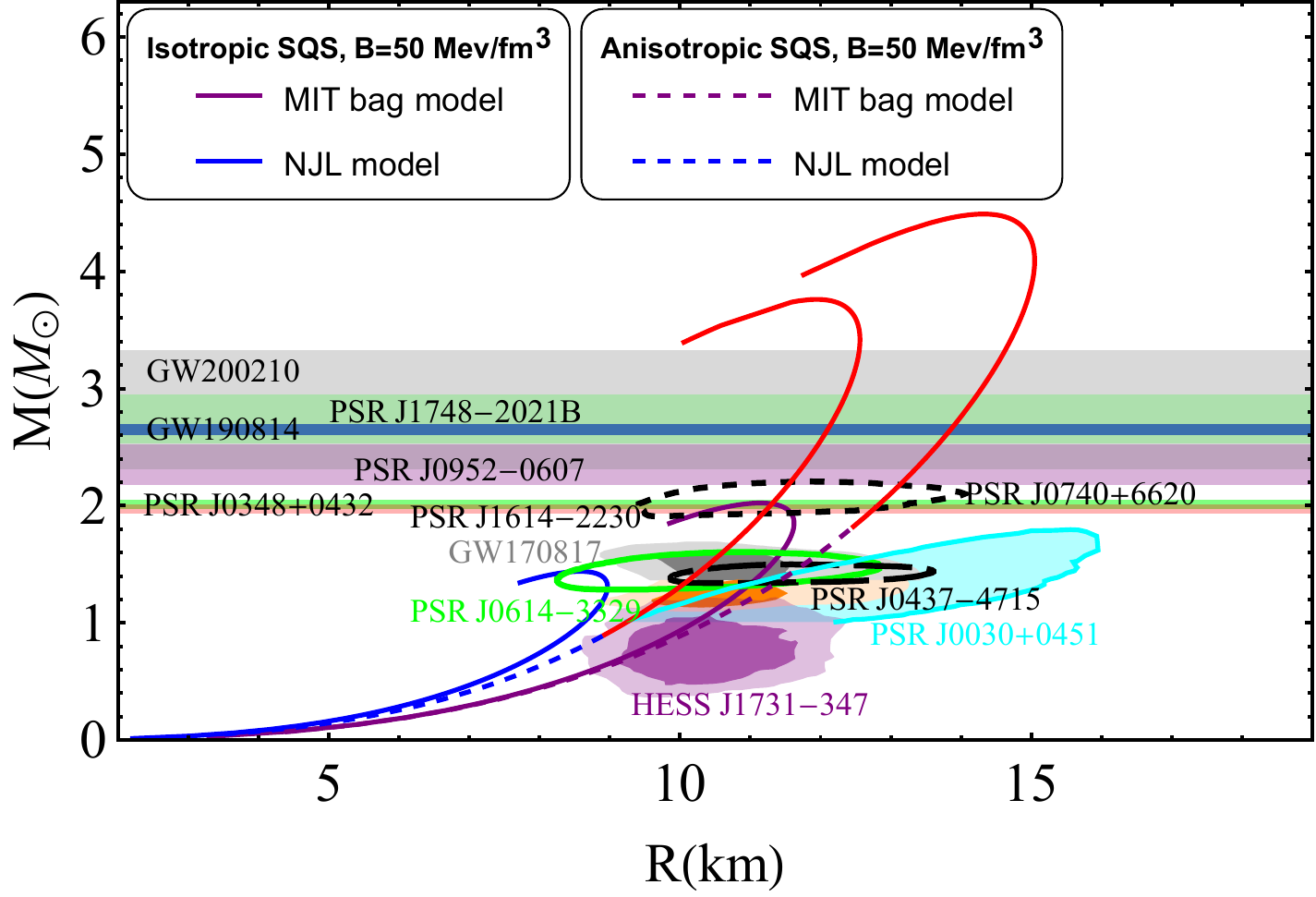}
\includegraphics[width=\columnwidth]{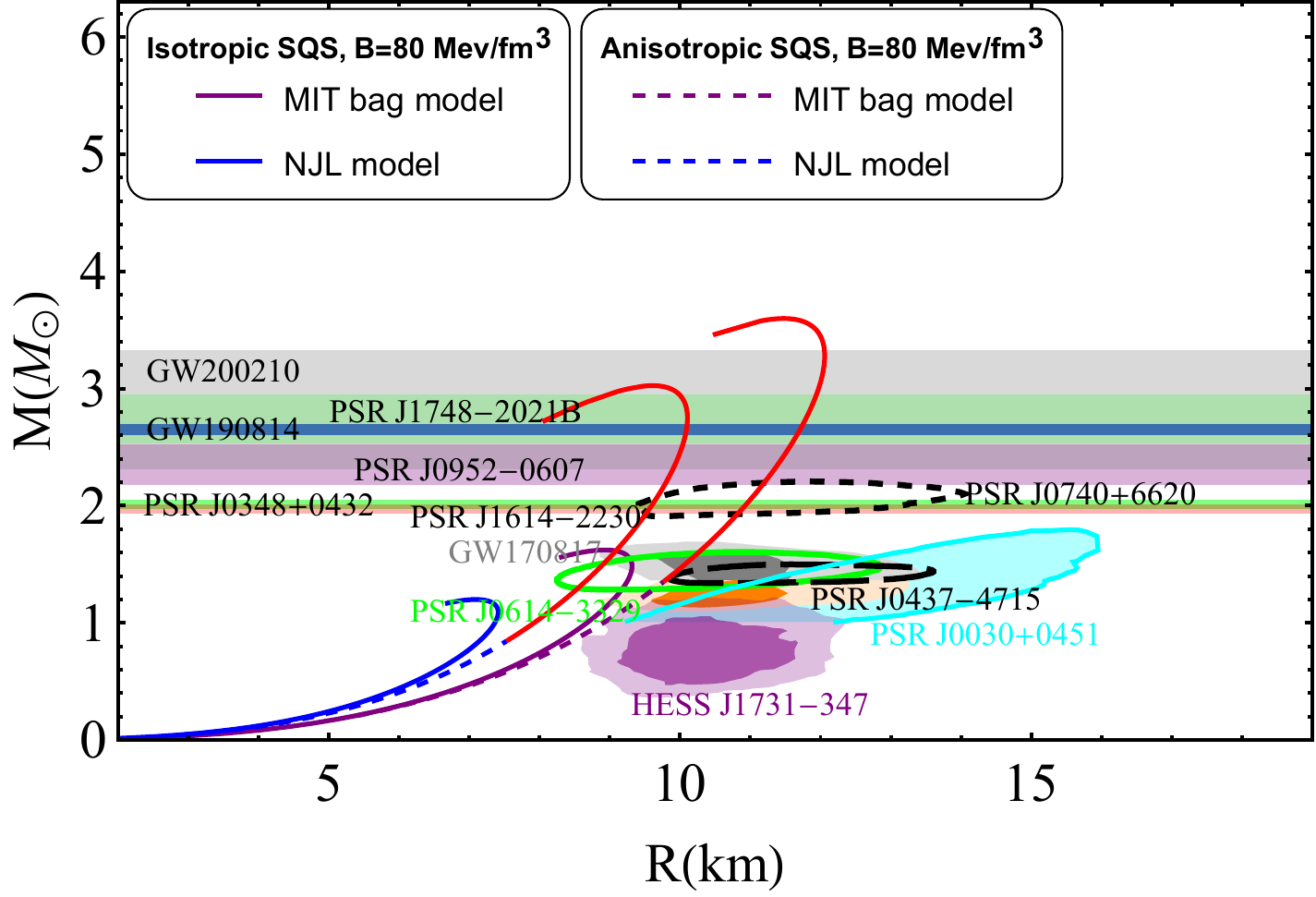}
		\caption{Mass-radius relations for SQSs in the isotropic and anisotropic cases with bag constants $B=50$ and $80\,\mathrm{MeV/fm^3}$. 	The horizontal light gray band indicates the constraint from the compact object merger GW200210. Other observational constraints are overlaid as horizontal shaded bands, color-coded as follows: dark green for PSR J1748-2021B, blue for GW190814,  purple for PSR J0952-0607, light green for PSR J0348+0432 and red for PSR J1614-2230. The long and short black dashed contour  lines represent the mass-radius constraints for PSR J0437-4715 and PSR J0740+6620, respectively. The green contour indicates the mass-radius confidence region for PSR J0614-3329.	The gray and orange shaded regions represent the constraints from the binary neutron star merger GW170817, while the cyan region shows the constraints from PSR J0030+0451.  The light and dark purple contours represent the mass-radius confidence regions for the compact object in HESS J1731$-$347. For anisotropic configurations, the solid red lines indicate the physically unacceptable region where the tangential sound speed violates the causality condition.}\label{mr-mn}
	\end{figure}	
		
	\textbf{C) Analysis of the Behavior of the Mass–Radius Curves:}
	Ultimately, we examine the mass-radius relationship for both  the NJL model and MIT bag model, aiming to uncover how each framework characterizes the structural properties of SQSs.
	%\textbf{Mass--radius relation in the anisotropic case:}  
	Figure~\ref{mr-mn} shows the mass--radius relations for anisotropic and isotropic SQSs in our EOSs for two different values of the bag constant.
	In particular, 
	these plots complement the mass--central pressure diagrams of Fig.~\ref{pcmn}, 
	illustrating how the limiting behavior of the mass translates directly into the 
	mass--radius plane.  
	In the anisotropic case, the additional term 
\(\frac{2}{r}(P_t(r) - P_r(r))\) acts effectively as an outward force whenever 
	\(P_t(r) > P_r(r)\). This reduces the steepness of the radial pressure gradient, 
	allowing the stellar matter to support more mass against gravitational collapse. 
	In other words, tangential stresses provide an extra stiffness to the system, 
	permitting equilibrium configurations with larger total masses than those 
	predicted in the isotropic limit.
However, as discussed  in Fig. \ref{pcmn}, not all of these masses are physically allowed. The solid red curves in the mass–radius plot are not physically acceptable  correspond to the same configurations in Fig. \ref{pcmn}.
\begin{deluxetable}{lcccccc}
	%	\tabletypesize{\scriptsize}
	\tablecaption{
			Properties of SQSs based on the MIT and NJL models for isotropic and anisotropic configurations. $M_{\rm TOV}$ and $R_{\rm TOV}$ denote the maximum mass and corresponding radius obtained from the TOV equations. $M_{\rm PH}$ and $R_{\rm PH}$ denote the maximum physically allowed mass and corresponding radius, respectively.
			\label{tab:mit-njl}
	}
	
	\tablehead{
		\colhead{Configuration} &
		\colhead{$M_{\rm TOV}\,(M_\odot)$} &
		\colhead{$R_{\rm TOV}\,(\mathrm{km})$} &
		\colhead{$M_{\rm PH}\,(M_\odot)$} &
		\colhead{$R_{\rm PH}\,(\mathrm{km})$} &
		\colhead{$B\,(\mathrm{MeV/fm^3})$}
	}
	\startdata
	\multicolumn{6}{c}{\textbf{MIT bag model}} \\
	\tableline
	Isotropic     & 2.02 & 11.14 & 2.02 & 11.14  & 50 \\
	Isotropic     & 1.62 & 8.93  & 1.62 & 8.93   & 80 \\
	Anisotropic   & 4.49 & 14.32 & 1.71 & 12.25  & 50 \\
	Anisotropic   & 3.60 & 11.48 & 1.40 & 9.87   & 80 \\
	\tableline
	\multicolumn{6}{c}{\textbf{NJL model}} \\
	\tableline
	Isotropic     & 1.44 & 8.58 & 1.44 & 8.58  & 50 \\
	Isotropic     & 1.20 & 7.09  & 1.20 & 7.09  & 80 \\
	Anisotropic   & 3.76 & 11.94 & 0.89 & 8.90  & 50 \\
	Anisotropic   & 3.02 & 9.61 & 0.84 & 7.53   & 80 \\
	\enddata
\end{deluxetable}
Figure~\ref{mr-mn} includes well-known low-mass and high-mass pulsars  and  components of some binaries such as 
	\begin{itemize}
		\item {PSR~J0348+0432}, with a measured mass of 
		\(2.01 \pm 0.04\,M_\odot\) \citep{J.Antoniadis}, 
		\item {PSR~J1614$-$2230}, with a measured mass of 
		\(1.97 \pm 0.04\,M_\odot\) \citep{J1614-2230}, 
		\item {PSR~J0952$-$0607}, an ultra-massive pulsar with a measured 
		mass of \(2.35 \pm 0.17\,M_\odot\) \citep{J0952},
		\item {PSR~J1748$-$2021B}, a super-massive compact object with a proposed mass of 
		\(2.74 \pm 0.21\,M_\odot\) \citep{p.Freire2008}.  
				\item The mass--radius contour inferred for PSR~J0740 + 6620~\citep{Miller918}
			\item  The mass--radius contour inferred for PSR~J0437 - 4715~\citep{PSRJ0437-4715}
			\item  The mass--radius contour inferred for PSR~J0614 - 3329~\citep{Mauviard2025}
			\item The mass-radius constraint from GW170817\citep{GW170817}
			\item The mass-radius constraint from PSR J0030+0451\citep{PSRj00300451}
			\item	Secondary component of GW190814, with an inferred mass of approximately \(2.6\,M_\odot\) \citep{GW}  
	\item Secondary component of GW200210 with the mass \(2.83 ^{+0.47}_{-0.42}\,M_\odot\) \citep{Abbottgw200210},
	\item {HESS J1731$-$347}, a low-mass compact object with an estimated mass of \(0.77^{+0.20}_{-0.17}\,M_\odot\) and radius of \(10.4^{+0.86}_{-0.78}\,\mathrm{km}\) \citep{Doroshenko2022,Sagun2023}.
\end{itemize}
Table~\ref{tab:mit-njl} summarizes the maximum masses and corresponding radii of the isotropic and anisotropic configurations  for $B=50$ and $B=80~\,\mathrm{MeV/fm^3}$. The quantities $M_{\rm TOV}$ and $R_{\rm TOV}$ denote the maximum mass and its corresponding radius obtained from the TOV solutions. In contrast, $M_{\rm PH}$ and $R_{\rm PH}$ denote the corresponding maximum mass and radius which are consistent with causality constraint  (see Appendix \ref{sos}). This shows a large modification between $M_{TOV }$  and $M_{\rm PH}$. As can be seen in the mass–radius curves in Fig.~\ref{mr-mn}, several observationally inferred pulsars have masses exceeding \(2\,M_\odot\) but the physical configurations in Table ~\ref{tab:mit-njl} can not reach these pulsars. The only exception is the isotropic MIT bag model with \(B=50\,\mathrm{MeV}/\mathrm{fm}^3\), which is able to reproduce the observed mass of PSR~J0348+0432.

It should be mentioned that in Appendix ~\ref{tidalcon} we have explicitly shown that the tidal deformability condition  imposes strict restrictions on the bag constant  of  isotropic MIT bag model as $B \geq \,48\,\, \mathrm{MeV/fm^3}$. This  puts a limit on maximum physical masses of SQS to be  $M_{\rm PH}\,\leq 2.06(M_\odot)$. In addition, we have shown in Appendix ~\ref{tidalcon} that in anisotropic configurations the causality condition on tangential component ($0<v_t^2<1$) restricts  masses more than	2\(M_\odot\). A summary of this results are presented in Table~\ref{tab:mit-njl-tidal} of Appendix ~\ref{tidalcon}.  In a nut shell, we have shown that there is absolutely no way to reach masses greater than 2.06\(M_\odot\) by using isotropic and anisotropic  models presented in this section.  	These results motivate us to incorporate the CFL color-superconducting phase and examine whether the inclusion of color superconductivity can lead to an increase in the maximum mass of the stellar configurations.
This approach is investigated in detail in the following section. \textcolor{black}{At the end of this section, we provide Table~\ref{M-R without CFL} to summarize the limitations of the configurations without the CFL phase in satisfying the mass–radius constraints from pulsar observations and components of GW170817.}
\begin{deluxetable}{lcccccc} \label{M-R without CFL}
	\tabletypesize{\scriptsize}
	\tablecaption{\textcolor{black}{Assessing mass–radius constraints from pulsar observations and  components of GW170817 without incorporating the CFL phase.}}
	\tablehead{
		\colhead{Configs} &
		\colhead{HESS J1731-347} &
		\colhead{J0030+0451} &
		\colhead{J1614-2230} &
		\colhead{J0437-4715} &
		\colhead{J0740+6620} &
		\colhead{GW170817 (1st \& 2nd)}
	}
	\startdata
	\multicolumn{7}{c}{\textbf{MIT bag model}} \\ 
	\tableline
	Isotropic ($B=50$ MeV/fm$^3$) & \checkmark & \checkmark & \checkmark & \checkmark & \checkmark & \checkmark \\
	Isotropic ($B=80$ MeV/fm$^3$) & $\times$ & $\times$ & $\times$ & $\times$ & $\times$ & \checkmark \\
	Anisotropic ($B=50$ MeV/fm$^3$) & \checkmark & \checkmark & \checkmark & \checkmark & $\times$ & \checkmark \\
	Anisotropic ($B=80$ MeV/fm$^3$) & \checkmark & $\times$ & \checkmark & $\times$ & $\times$ & $\times$ \\
	\tableline
	\multicolumn{7}{c}{\textbf{NJL model}} \\ 
	\tableline
	Isotropic ($B=50$ MeV/fm$^3$) & $\times$ & $\times$ & $\times$ & $\times$ & $\times$ & $\times$ \\
	Isotropic ($B=80$ MeV/fm$^3$) & $\times$ & $\times$ & $\times$ & $\times$ & $\times$ & $\times$ \\
	Anisotropic ($B=50$ MeV/fm$^3$) & \checkmark & $\times$ & $\times$ & $\times$ & $\times$ & $\times$ \\
	Anisotropic ($B=80$ MeV/fm$^3$) & $\times$ & $\times$ & $\times$ & $\times$ & $\times$ & $\times$ \\
	\enddata
\end{deluxetable}
\begin{figure}
	\centering
	\includegraphics[width=\columnwidth]{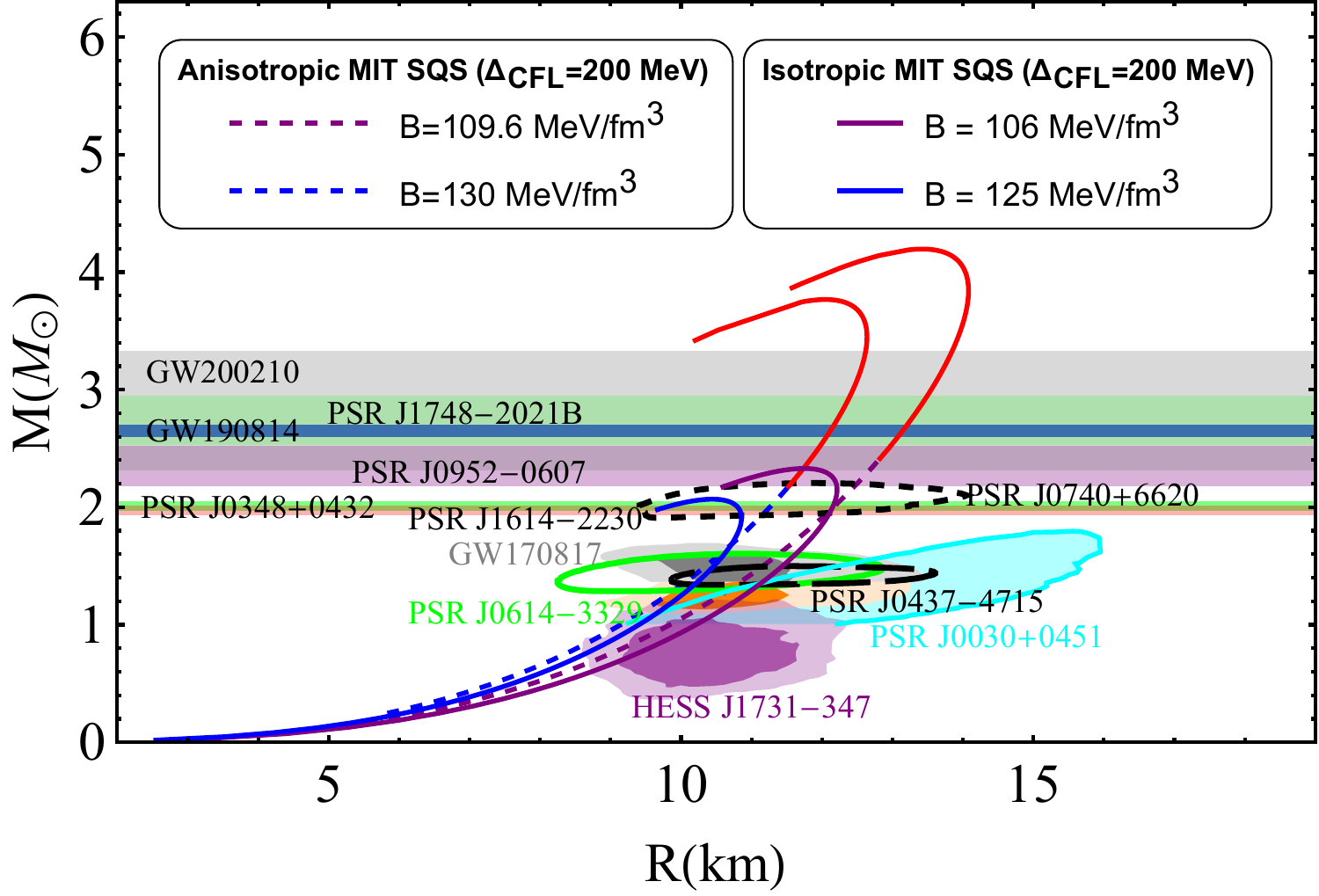}
	\includegraphics[width=\columnwidth]{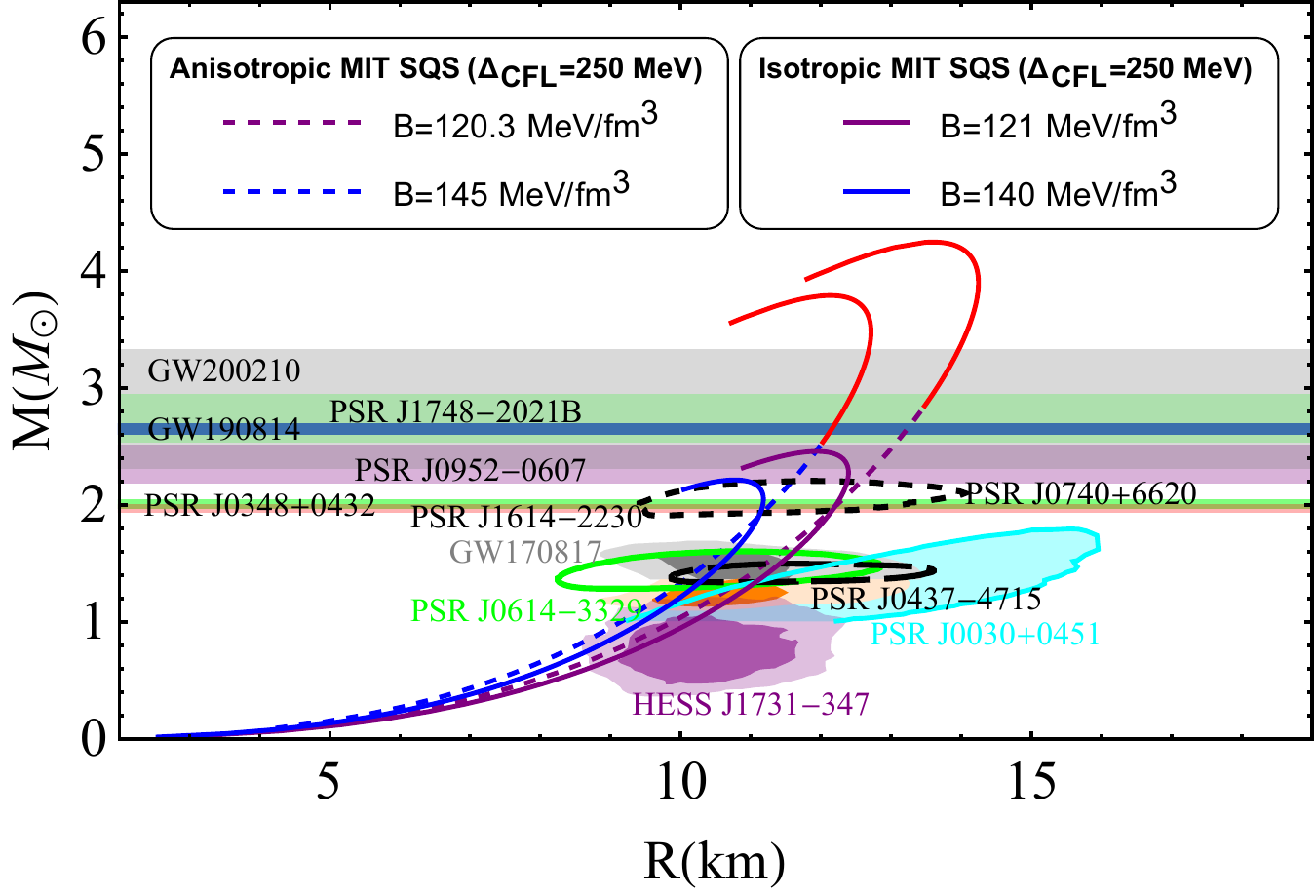}
	\caption{Mass–radius relations for SQSs in the isotropic and anisotropic MIT bag model with the CFL phase for gap parameters ${\Delta}_{\rm CFL}=200$ and $250$ MeV and for $B_{min}$ and $B_{max}$ corresponding to different models. The solid red lines indicate the physically unacceptable region where the tangential sound speed violates the causality condition. The description of observational horizontal bands and contour lines are the same as those presented in Figure~\ref{mr-mn}.}\label{mr-mit-cfl}
\end{figure}
\begin{figure}
	\centering
	\includegraphics[width=\columnwidth]{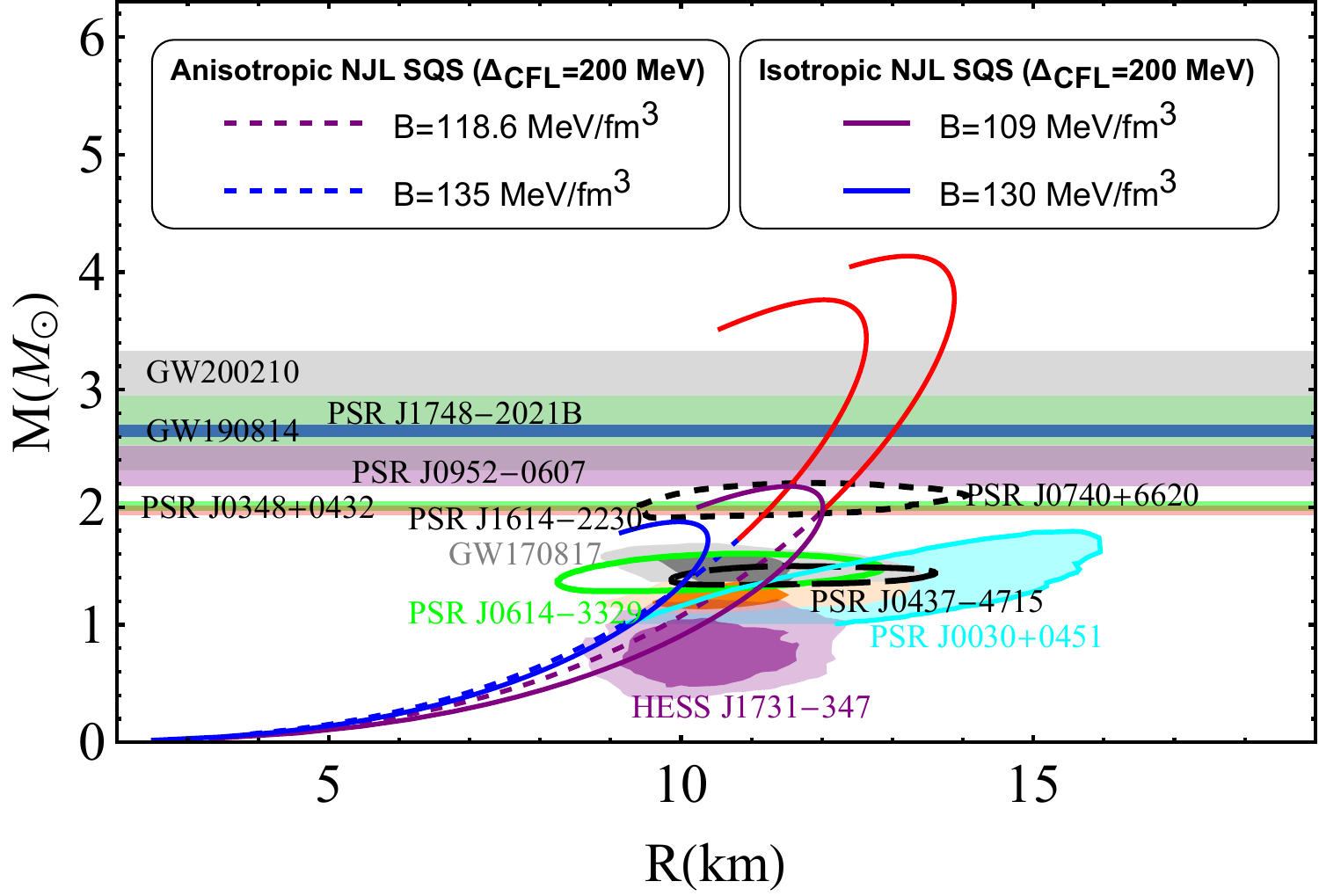}
	\includegraphics[width=\columnwidth]{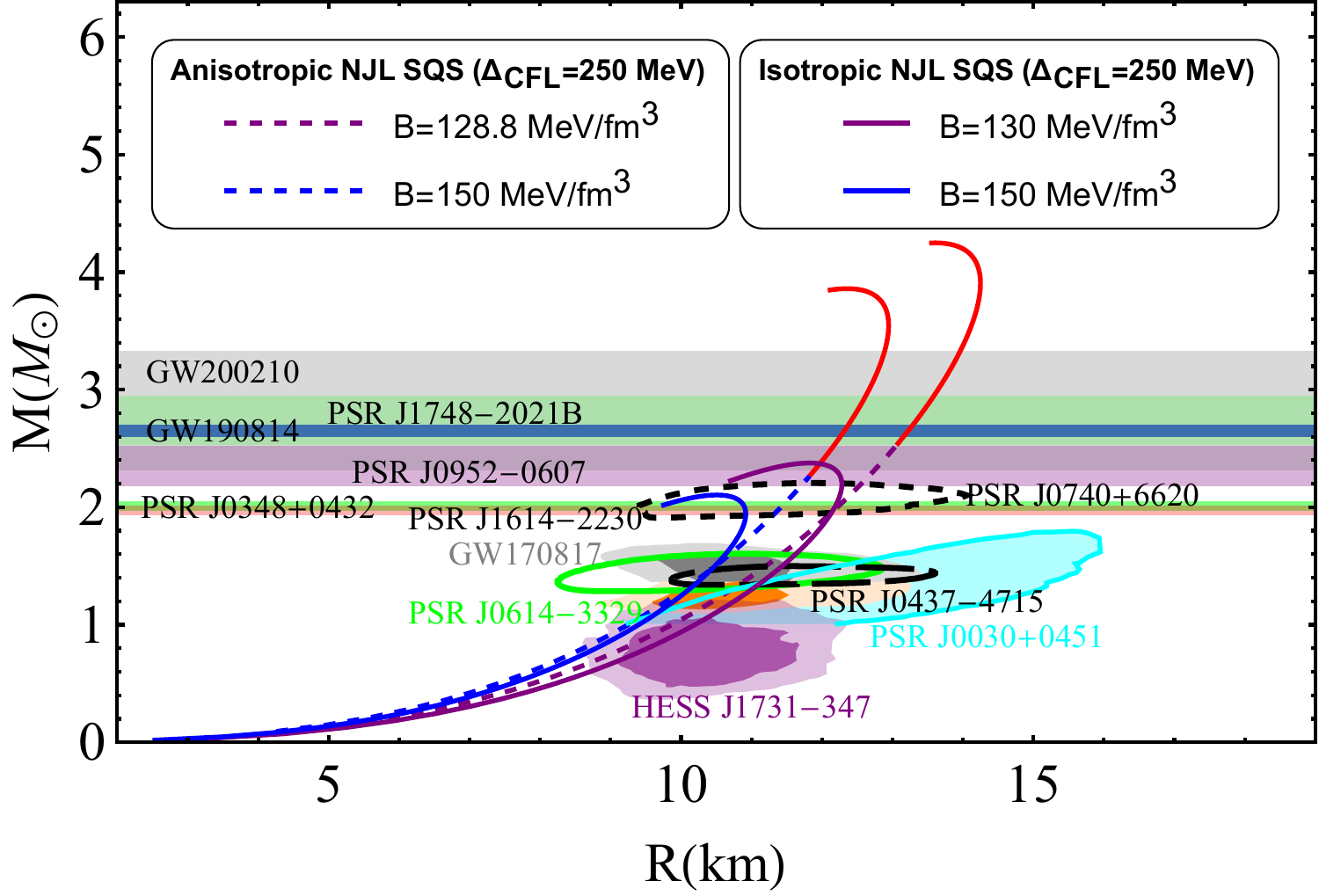}
	\caption{Mass–radius relations for SQSs in the isotropic and anisotropic MIT bag model with the CFL phase for gap parameters ${\Delta}_{\rm CFL}=200$ and $250$ MeV and for $B_{min}$ and $B_{max}$ corresponding to different models.	 The solid red lines indicate the physically unacceptable region where the tangential sound speed violates the causality condition. The description of observational horizontal bands and contour lines are the same as those presented in Figure~\ref{mr-mn}}\label{mr-njl-cfl}
\end{figure}
\section{Color-Superconductivity Phase consistent with the Observational Constraints}\label{CFL}
At sufficiently high baryon densities and low temperatures, quark matter may undergo color superconductivity, in which quarks near the Fermi surface form Cooper pairs through attractive interactions. One of the important consequences of Cooper-pair formation in quark matter is the emergence of the CFL phase, in which the color and flavor degrees of freedom become locked through the pairing of quarks of all three flavors, \(u\), \(d\), and \(s\) \citep{Alford1999}.
	\begin{deluxetable}{ccccc}
	\tabletypesize{\scriptsize}
	\tablecaption{EOS parameters for the CFL phase,
		$P=-\beta_{0}+\beta_{1}\epsilon+\beta_{2}\epsilon^{2}$,
		in the MIT and NJL models for both isotropic and anisotropic configurations and for the CFL gap parameters $\Delta_{\rm CFL}=200$ and $250$ MeV.
		\label{tab:eoscfl}	
	}
	\tablehead{
		\colhead{}&
		\colhead{$B\,(\mathrm{MeV/fm^3})$} &
		\colhead{$\beta_{0}\,(\mathrm{MeV/fm^3})$} &
		\colhead{$\beta_{1}$} &
		\colhead{$\beta_{2}\,(\mathrm{MeV/fm^{3}})^{-1}$}
	}
	\startdata
	\multicolumn{5}{c}{\textbf{MIT bag model, ${\Delta}_{\rm CFL}=200$ MeV}} \\
	\tableline
	Isotropic&	106 & 96.67  & 0.43 & 0 \\
	Isotropic&	125 & 121.76  & 0.43 & 0 \\
	Anisotropic&\color{black}	109.6 & \color{black}118.41 &\color{black} 0.46 & 0 \\
	Anisotropic&	130 & 145.88  & 0.45 & 0 \\
	\tableline
	\multicolumn{5}{c}{\textbf{MIT bag model, ${\Delta}_{\rm CFL}=250$ MeV}} \\
	\tableline
	Isotropic&	121 & 113.65  & 0.49 & 0 \\
	Isotropic&	140 & 138.88  & 0.49 & 0 \\
	Anisotropic&\color{black}	120.3 & \color{black}138.53 & \color{black}0.53 & 0 \\
	Anisotropic&	145 & 171.99  & 0.53 & 0 \\
	\tableline
	\multicolumn{5}{c}{\textbf{NJL model, ${\Delta}_{\rm CFL}=200$ MeV}} \\
	\tableline
	Isotropic&	109 & 95.92 & 0.42 & $3.5\times10^{-5}$ \\
	Isotropic&	130 & 119.35  & 0.41 & $2.7\times10^{-5}$ \\
	Anisotropic&\color{black}	118.6 & \color{black}106.45 & \color{black}0.41 &\color{black} $3.2\times10^{-5}$ \\
	Anisotropic&	135 & 125.44  & 0.40 & $2.6\times10^{-5}$ \\
	\tableline
	\multicolumn{5}{c}{\textbf{NJL model, ${\Delta}_{\rm CFL}=250$ MeV}} \\
	\tableline
	Isotropic&	130 & 150.36 & 0.61 & $1.17\times10^{-4}$ \\
	Isotropic&150 & 176.03  & 0.60 & $1.06\times10^{-4}$ \\
	Anisotropic&\color{black}	128.8 &\color{black} 149.53 & \color{black}0.61 & \color{black}$1.19\times10^{-4}$ \\
	Anisotropic&150 & 176.03  & 0.60 & $1.06\times10^{-4}$ \\
	\enddata
\end{deluxetable}
	
		The strength of the pairing is characterized by the gap parameter \(\Delta_{CFL}\). It sets the energy scale of Cooper-pair formation. The CFL phase modifies the thermodynamic potential of quark matter. This changes the pressure and energy density and consequently affects the EOS and stellar properties.
	The pairing of quarks also provides an additional contribution to the pressure. This can increase the stiffness of the EOS and the maximum mass of SQSs \citep{Alford2003,Alford2005}.
		
	To incorporate the CFL phase into the EOS, we follow the thermodynamic treatment of             ~\citep{Kurkela2010} and ~\citep{Cui2015}. The pairing gap \(\Delta_{CFL}\) introduces additional contributions to the quark number densities and pressure.  The  CFL contributions is achieved by adding the   term, $P_{CFL} $,   to the  pressure as
	
		\begin{align}
		P_{CFL}=\frac{3\Delta_{CFL}^2 {\bar{\mu}}^2}{\pi^2},
		\end{align}
			where $\bar{\mu}=\frac{\mu_{u}+\mu_{d}+\mu_{s}}{3}$.
			The chemical potentials are then determined self-consistently by imposing the conditions of beta equilibrium and charge neutrality. 		
			Color superconductivity has also been studied in connection with massive compact objects such as the secondary component of GW190814 \citep{Bombaci2021,Roupas2021}.
			The magnitude of the CFL gap is model dependent and is not expected to have a universal value. Previous studies have explored a broad range of gap parameters with the resulting stellar properties depending on the adopted quark-matter model and EOS parameters. For example, Bombaci et al. obtained a maximum mass of approximately \(2.58\,M_\odot\) for \(\Delta_{CFL}=80~\mathrm{MeV}\) within a phenomenological CFL quark-matter model \citep{Bombaci2021}. Roupas et al. also found that CFL strange quark stars with masses around \(2.6\,M_\odot\) can satisfy the relevant observational constraints for sufficiently large pairing gaps with \(\Delta_{CFL}\geq200~\mathrm{MeV}\) for their adopted parameters \citep{Roupas2021}.
			\textcolor{black}{However, the tidal deformability constraint imposed by GW170817 was not considered in \citep{Roupas2021}, whereas in the two-families model of \citep{Bombaci2021}, this constraint was tested only for the hadronic branch.}
				Motivated by these results, we investigate the effect of color superconductivity on SQSs by considering two representative values of the CFL gap \(\Delta_{CFL}=200\) and \(250~\mathrm{MeV}\). These values are applied consistently to both the MIT bag and NJL models. This allows us to investigate how CFL pairing modifies the EOS and the resulting stellar structure.
						The resulting parameters of the EOS for CFL quark matter in the NJL and MIT bag models, considering $\Delta_{\rm CFL}=200$ and $250\,\mathrm{MeV}$, are presented in Table~\ref{tab:eoscfl}.
			\begin{figure*}[htbp]
				\centering
				
				\begin{minipage}{0.48\textwidth}
					\centering
					\includegraphics[width=\textwidth]{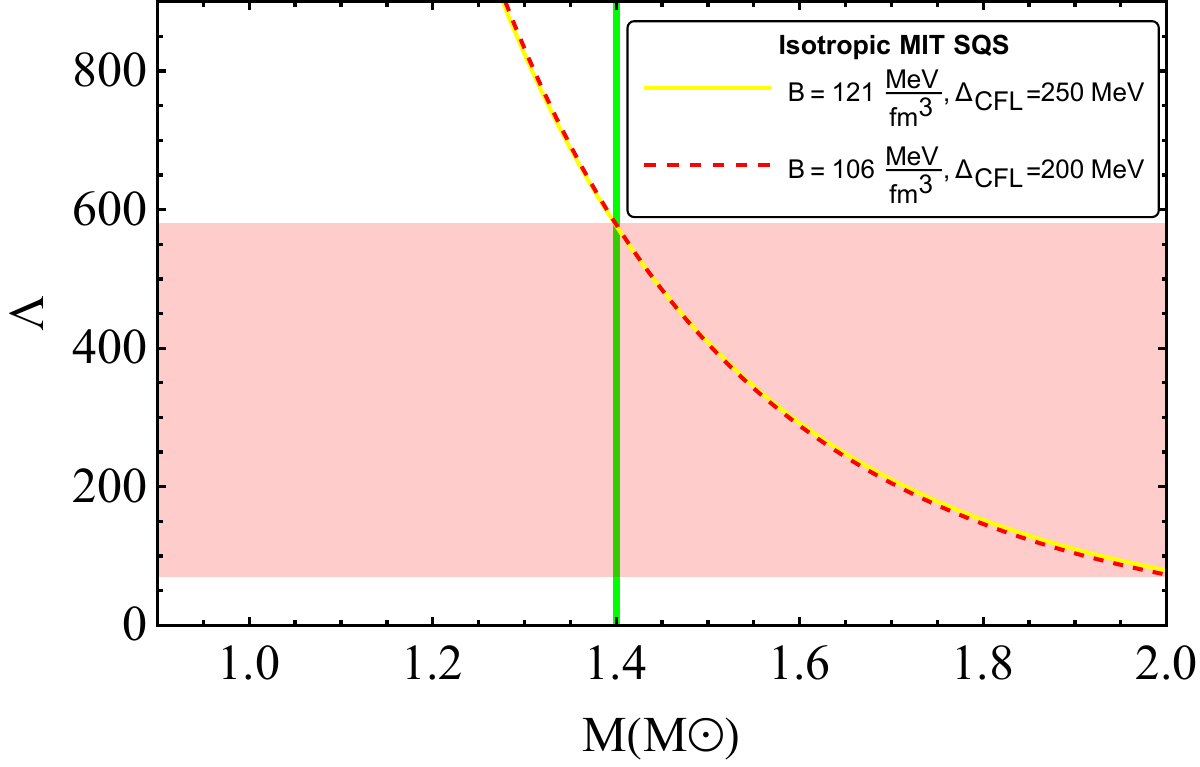}
				\end{minipage}
				\hfill
				\begin{minipage}{0.48\textwidth}
					\centering
					\includegraphics[width=\textwidth]{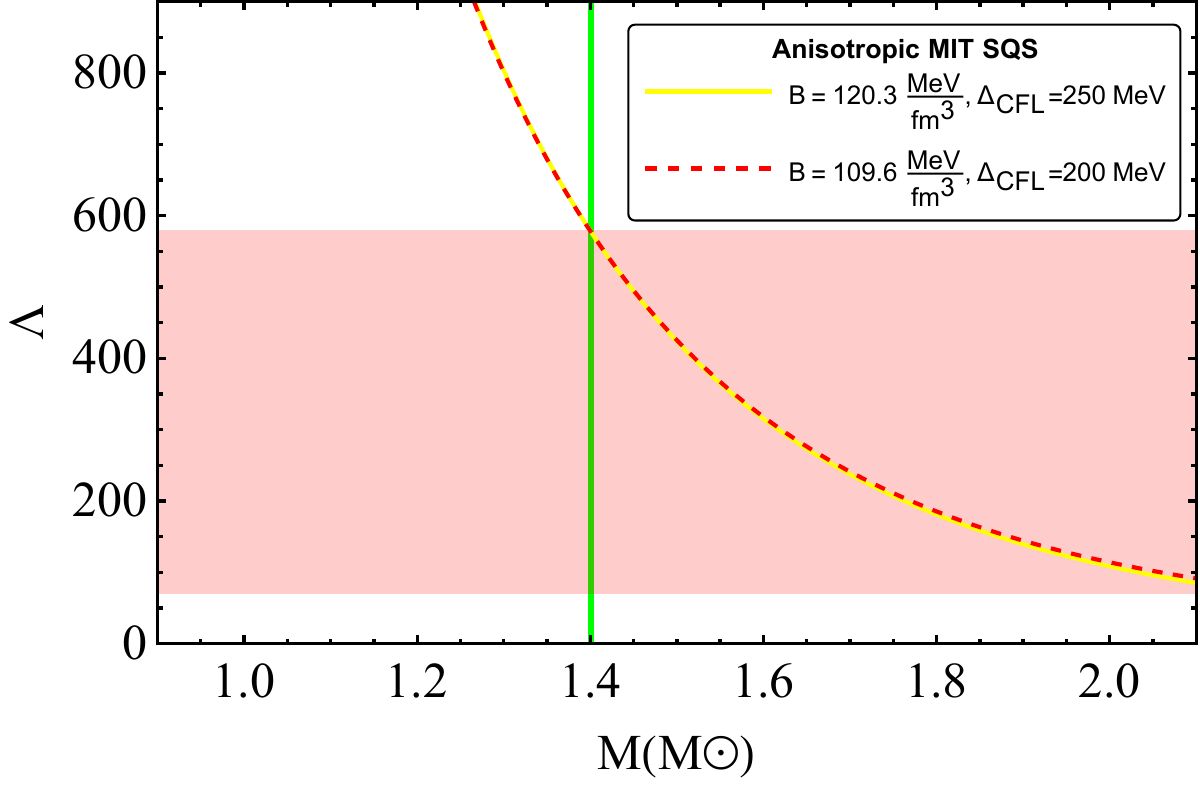}
				\end{minipage}
				
				\vspace{0.3cm}
				
				\begin{minipage}{0.48\textwidth}
					\centering
					\includegraphics[width=\textwidth]{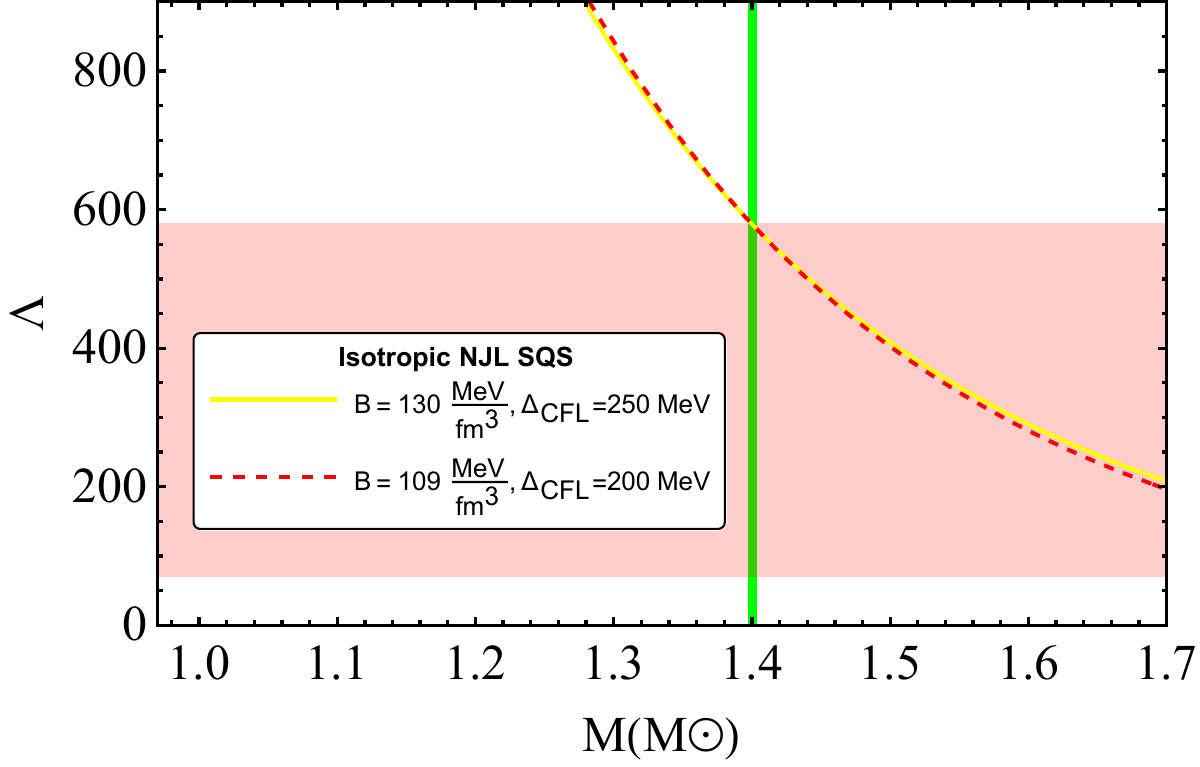}
				\end{minipage}
				\hfill
				\begin{minipage}{0.48\textwidth}
					\centering
					\includegraphics[width=\textwidth]{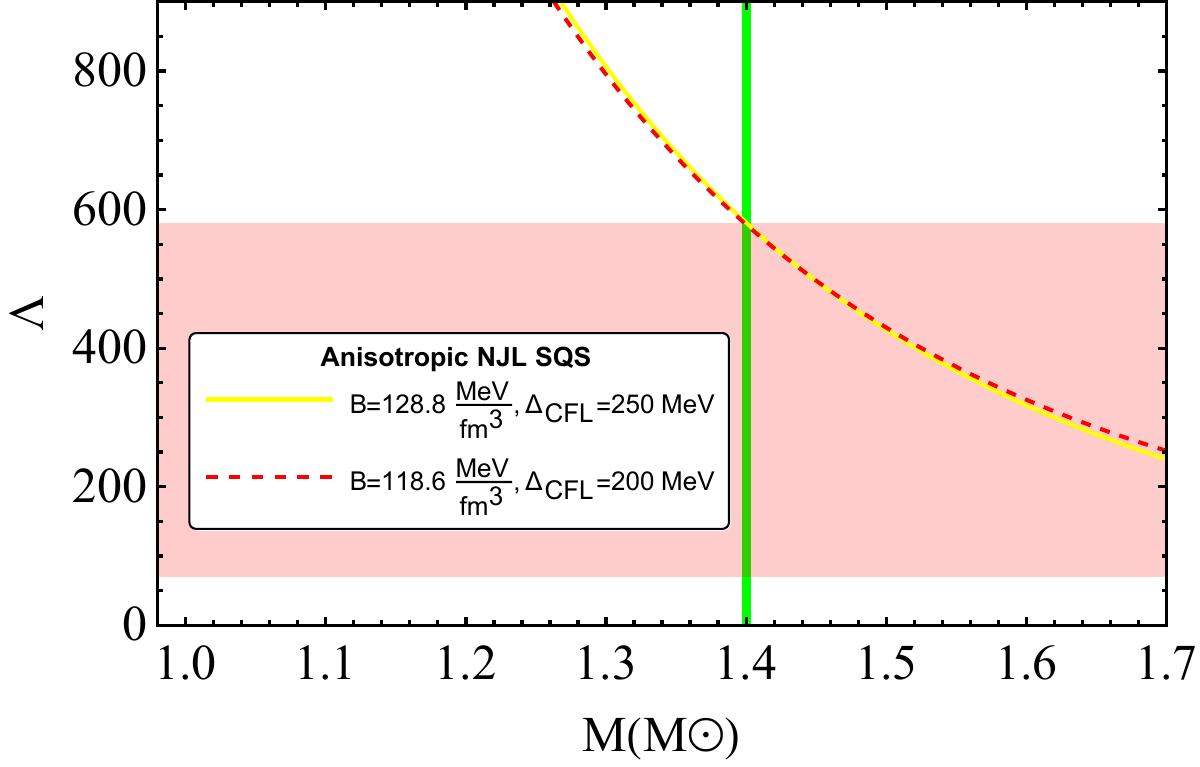}
				\end{minipage}
				
				\caption{Dimensionless tidal deformability $\Lambda$ for SQS configurations based on the MIT and NJL models with the CFL phase at the minimum value of $B$ for each $\Delta_{\rm CFL}$. The left panel corresponds to isotropic configurations, while the right panel corresponds to anisotropic configurations. The shaded region indicates the observational constraint from GW170817, $70 \leq \Lambda_{1.4M_\odot} \leq 580$.}
				\label{tidalBmin}
			\end{figure*}
			
	 	 	 Similar to the analysis presented in Section \ref{structure}, we determine the structural properties of the stellar configurations in CFL phase. It is worth noting that all the results presented in this section are obtained by imposing the relevant physical constraints, including the causality condition for both the radial and tangential sound speeds, the Herrera cracking condition and the observational constraints on the dimensionless tidal deformability and  the mass--radius inferred from various pulsars and the gravitational-wave event GW170817. Based on these constraints, we obtain the allowed range of the bag constant for both the NJL and MIT bag models for pairing gaps of \(\Delta_{\rm CFL}=200\) and \(250~\mathrm{MeV}\).
	 
	Figures~\ref{mr-mit-cfl} and~\ref{mr-njl-cfl} present the mass–radius relations of isotropic and anisotropic configurations obtained within the MIT bag and NJL models, respectively. As shown in these figures and Table~\ref{tab:mit-njl-cfl}, two values of the bag constant $B$ are obtained for each value of the CFL gap $\Delta_{\rm CFL}$. The minimum value of $B$ is determined by requiring both isotropic and anisotropic configurations to satisfy the tidal deformability constraint from GW170817 (see Figure~\ref{tidalBmin}), whereas the maximum value is chosen such that the resulting mass--radius curves pass through all the $M-R$ observational regions from various pulsars.
In fact, if $B$ is increased beyond $B_{\max}$, the resulting mass--radius curves no longer satisfy the mass--radius constraints from the observed pulsars.
 In addition, as shown in these figures, the anisotropic configurations are separated into two regions, represented by dashed lines  and solid red curves. The solid red curves correspond to the physically excluded configurations for which the tangential sound speed violates the causality condition, $0\leq v_t^2\leq1$.
 \begin{deluxetable}{cccccccccc}
	\tabletypesize{\scriptsize}
	
	\tablecaption{
			Properties of SQSs based on the isotropic and anisotropic MIT and NJL models with the CFL phase for gap parameters ${\Delta}_{\rm CFL}=200$ and $250$ MeV and different bag constants. $M_{\rm PH}$ and $R_{\rm PH}$ denote the maximum physically allowed gravitational mass and its corresponding radius, respectively. For anisotropic configurations, the quantity $\epsilon_c^{\rm crit}$ represents the maximum central energy density allowed by the causality condition. The quantity $\Lambda_{1.4M_\odot}$ represents the tidal deformability of a $1.4M_\odot$ star, subject to the GW170817 constraint, $70\leq\Lambda_{1.4M_\odot}\leq580$. The quantity $\epsilon_0/(n_B)_{\min}$ represents the energy per baryon at zero pressure. \(M_{\rm B}\) denotes the maximum mass allowed by the Buchdahl limit for isotropic configurations.
			\label{tab:mit-njl-cfl}
		}
		\tablehead{
			\colhead{Configs} &
			\colhead{$M_{\rm TOV}(M_\odot)$} &
			\colhead{$R_{\rm TOV}(\mathrm{km})$} &
			\colhead{$M_{\rm PH}(M_\odot)$} &
			\colhead{$R_{\rm PH}(\mathrm{km})$} &
			\colhead{$\epsilon_c^{\rm crit}(\mathrm{MeV/fm^3})$} &
			\colhead{$\Lambda_{1.4M_\odot}$} &
			\colhead{$B(\mathrm{MeV/fm^3})$}&
				\colhead{$\frac{\epsilon_0}{(n_B)_{\min}}\,(\mathrm{MeV})$}&
					\colhead{$M_{B}(M_\odot)$}
							}
		\startdata
		\multicolumn{10}{c}{\textbf{MIT bag model, ${\Delta}_{\rm CFL}=200$ MeV}} \\
		\tableline
		Isotropic & 2.33 & 11.75 & 2.33 & 11.75 & -- & 577.75 & $B_{\min}=106$&690.70&3.53\\
		Isotropic & 2.07 & 10.44 & 2.07 & 10.44 & -- & 314.39 & $B_{\max}=125$&737.37&3.14\\
		Anisotropic & \color{black}4.20 &\color{black} 13.42 & \color{black} 2.40 &\color{black} 12.80 &\color{black} 372.39 & \color{black}578.07 &\color{black} $B_{\min}=109.6$& \color{black}699.68&-- \\
		Anisotropic & 3.77 & 12.04 & 2.16 & 11.51 & 463.03 & 352.60 & $B_{\max}=130$&748.65&-- \\
		\tableline
		\multicolumn{10}{c}{\textbf{MIT bag model, ${\Delta}_{\rm CFL}=250$ MeV}} \\
		\tableline
		Isotropic & 2.46 & 11.94 & 2.46 & 11.94 & -- & 576.40 & $B_{\min}=121$ &625.12&3.59\\
		Isotropic & 2.21 & 10.77 & 2.21 & 10.77 & -- & 343.80 & $B_{\max}=140$ &665.49&3.23\\
		Anisotropic &\color{black} 4.25 &\color{black} 13.60 & \color{black}2.83 & \color{black}13.46 & \color{black}385.23 &\color{black} 577.56 &\color{black} $B_{\min}=120.3$& \color{black}623.08&-- \\
		Anisotropic & 3.79 & 12.13 & 2.52 & 12.01 & 483.42 & 341.26 & $B_{\max}=145$&674.97&-- \\
		\tableline
		\multicolumn{10}{c}{\textbf{NJL model, ${\Delta}_{\rm CFL}=200$ MeV}} \\
		\tableline
		Isotropic & 2.18 & 11.53 & 2.18 & 11.53 & -- & 578.33 & $B_{\min}=109$&752.55&3.46 \\
		Isotropic & 1.88 & 9.97 & 1.88 & 9.97 & -- & 262.38 & $B_{\max}=130$&811.48&2.99 \\
		Anisotropic &\color{black} 4.14 & \color{black}13.21 & \color{black}1.95 & \color{black}11.98 &\color{black} 362.57 & \color{black}577.09 &\color{black} $B_{\min}=118.6$&\color{black}779.87&-- \\
		Anisotropic & 3.76 & 12.03 & 1.72 & 10.81 & 434.32 & 383.63 & $B_{\max}=135$&824.21&-- \\
		\tableline
		\multicolumn{10}{c}{\textbf{NJL model, ${\Delta}_{\rm CFL}=250$ MeV}} \\
		\tableline
		Isotropic & 2.38 & 11.82 & 2.38 & 11.82 & -- & 578.60 & $B_{\min}=130$&672.10&3.55 \\
		Isotropic & 2.10 & 10.51 & 2.10 & 10.51 & -- & 318.23 & $B_{\max}=150$&720.66&3.16 \\
		Anisotropic & \color{black}4.25 & \color{black}13.61 & \color{black}2.53 &\color{black} 13.06 & \color{black}366.34 & \color{black}579.61 &\color{black} $B_{\min}=128.8$&\color{black}670.15&-- \\
		Anisotropic & 3.86 & 12.36 & 2.27 & 11.82 & 441.88 & 374.61 & $B_{\max}=150$&720.66&-- \\
		\enddata
	\end{deluxetable}
 
In contrast to the results presented in the previous section without the CFL phase, the inclusion of CFL pairing allows the anisotropic configurations to support substantially higher masses, including masses above $2M_\odot$. The purple and blue dashed curves denote anisotropic SQS configurations that are consistent with the observational mass–radius constraints of PSR J0614-3329, PSR J0030+0451, GW170817, PSR J0437-4715, and PSR J0740+6620. 
For comparison, the corresponding isotropic configurations with the same values of $\Delta_{\rm CFL}$ but different values of $B$ are also shown by the solid blue and purple curves.
Among the isotropic configurations shown in these figures, only the MIT bag model with $\Delta_{\rm CFL}=250$ MeV and $B=121~\mathrm{MeV/fm^3}$ reaches masses close to the lower end of the mass gap. This configuration has a maximum mass of $M_{\rm TOV}=2.46\,M_\odot$ and is represented by the purple curve.
Further details of the corresponding results are provided in Table~\ref{tab:mit-njl-cfl}. \textcolor{black}{It should be noted that the configuration with $\Delta=200 $ MeV and $B=135 ~\mathrm{MeV/fm^3}$    passes through M-R constraints   of all pulsars except PSR J0740+6620. This happens because this bag belongs to the border of the allowed region and  therefore, the configurations with bag constants lower than $135 ~\mathrm{MeV/fm^3}$  will certainly passes through this pulsar too. }
\section{constraints on compactness and  gravitational redshift }
Understanding the physical properties of compact astrophysical objects, such as neutron stars and SQSs, requires rigorous examination of key parameters including compactness and gravitational redshift. These parameters not only provide insights into the internal structure and stability of such objects but also serve as critical tests for theoretical models. In this section, we focus on analyzing the constraints on compactness and gravitational redshift within the framework of the NJL model and  MIT bag model.   We specifically consider the Buchdahl limit and  the Buchdahl--Andréasson  bound  for our configurations.
% In this regard, we restrict our analysis to the values of bag parameter ($B$) constrained by the tidal deformability and mass–radius measurements discussed in Section \ref{consonB}. 
\label{compare}
\subsection{Compactness}
	Compactness refers to a measure of how densely packed the mass of the star within its volume. It is defined as the ratio of the mass of the star to its radius, which gives an indication of how compact the star is compared to other types of stars. In geometrized units ($c=G=1$), compactness is commonly defined in the following form \citep{Sedaghat-2022},
\begin{align}
	\sigma=\frac{M}{R},
\end{align}
where M and R are related to the compact star's mass
and radius, respectively. To ensure causality within the EOS, the maximum compactness is constrained to $\sigma<\sigma_{max}=0.354$
	\citep{Lindblom1984}.
	The compactness results associated with  $M_{\rm PH}$ for the anisotropic approach are presented in Table 	\ref{tab:Herrera-mit-njl-z}, corresponding to the MIT and NJL models, respectively.
\subsection{Gravitational redshift}
In the study of compact star structures, one of the important quantities that provides insight into the intensity of the gravitational field is the gravitational redshift. This phenomenon, predicted by general relativity, describes how light or electromagnetic waves experience a decrease in frequency-or equivalently, an increase in wavelength-when escaping a strong gravitational field. The gravitational redshift serves as a direct indicator of the gravitational strength at the emission point and is mathematically expressed as \citep{Sedaghat-2022},
\begin{align}
	z=\frac{1}{\sqrt{1-\frac{2M}{R}}}-1.
\end{align}
\begin{deluxetable}{ccccccc}
	\tablecaption{The surface redshift, $z$, and the compactness, $\sigma$ for different values of $\Delta$ and $B$. All configurations satisfy the Buchdahl–Andréasson bound.
			\label{tab:Herrera-mit-njl-z}		
	}	
	\tablehead{
		\colhead{${\Delta}_{CFL}\,(\mathrm{MeV})$} &
		\colhead{$B\,(\mathrm{MeV/fm^3})$} &
		\colhead{$M_{\rm PH}\,(M_\odot)$} &
		\colhead{$R_{\rm PH}\,(\mathrm{km})$} &
		\colhead{$z$} &
		\colhead{$\sigma$}&
		\colhead{Buchdahl-Andréasson bound}
	}	
	\startdata
	\multicolumn{7}{c}{\textbf{Anisotropic MIT bag model}} \\
	\tableline
	200 &\color{black} $B_{\min}=109.6$ & \color{black}2.40 &\color{black} 12.80 &\color{black} 0.50 &\color{black} 0.28&\checkmark \\
	200 & $B_{\max}=130$ & 2.16 & 11.51 & 0.50 & 0.28&\checkmark \\
	250 & \color{black}$B_{\min}=120.3$ & \color{black}2.83 & \color{black}13.46 &\color{black} 0.63 & \color{black}0.31&\checkmark \\
	250 & $B_{\max}=145$ & 2.52 & 12.01 & 0.62 & 0.31& \checkmark\\
	\tableline
	\multicolumn{7}{c}{\textbf{Anisotropic NJL model}} \\
	\tableline
	200 & \color{black} $B_{\min}=118.6$ & \color{black}1.95 & \color{black} 11.98 & \color{black}0.39 & \color{black}0.24& \checkmark\\
	200 & $B_{\max}=135$ & 1.72 & 10.81 & 0.37 & 0.24& \checkmark\\
	250 & \color{black}$B_{\min}=128.8$ & \color{black}2.53 & \color{black}13.06 & \color{black}0.53 &\color{black} 0.29&\checkmark \\
	250 & $B_{\max}=150$ & 2.27 & 11.82 & 0.52 & 0.28& \checkmark\\
	\enddata
\end{deluxetable}
Table 	\ref{tab:Herrera-mit-njl-z}  summarize the results related to the gravitational redshift associated with the  $M_{\rm PH}$.
%Tables \ref{mi} and \ref{nj} summarize the  results associated with gravitational redshift.
The maximum gravitational redshift is 0.85, occurring when the stiffest EOS is assumed and {the speed of sound is taken to be speed of light.
($v_r^{2}=\frac{dP_r}{d\epsilon}\leq 1$)} \citep{Lindblom1984}. 
\subsection{Buchdahl Limit}
The Buchdahl bound provides an upper limit on the compactness of a static, spherically symmetric star with isotropic pressure and an energy density that does not increase outwards \citep{Buchdahl1959}.
	%	One of the important results in the study of compact objects is the Buchdahl theorem \citep{Buchdahl1959}. It establishes an upper bound on the mass-to-radius ratio of a static, spherically symmetric star whose energy density does not increase outwards.
	 In geometrized units, this bound is given by
	\begin{equation}
		M < \frac{4R}{9},
	\end{equation}
	where \(M\) and \(R\) denote the gravitational mass and radius of the star, respectively.
	In this study, we evaluate the Buchdahl limit using the maximum physically permissible mass, \(M_{\rm PH}\), and its corresponding radius, \(R_{\rm PH}\), which determine the maximum compactness of the configurations considered. The corresponding Buchdahl mass is defined as \(M_{\rm B}=\frac{4R_{\rm PH}}{9}\). Our results show that \(M_{\rm PH}<M_{\rm B}\) for all the compact star configurations considered, indicating that their maximum physically permissible masses remain below the corresponding Buchdahl limits (see Table \ref{tab:mit-njl-cfl}) \citep{Sedaghat2022}.
\subsection{The Buchdahl--Andréasson Compactness Bound}
 For anisotropic configurations, Andréasson derived a more general compactness bound under less restrictive assumptions \citep{Andreasson2008}. This bound is given by
	\begin{figure}
		\includegraphics[width=\columnwidth]{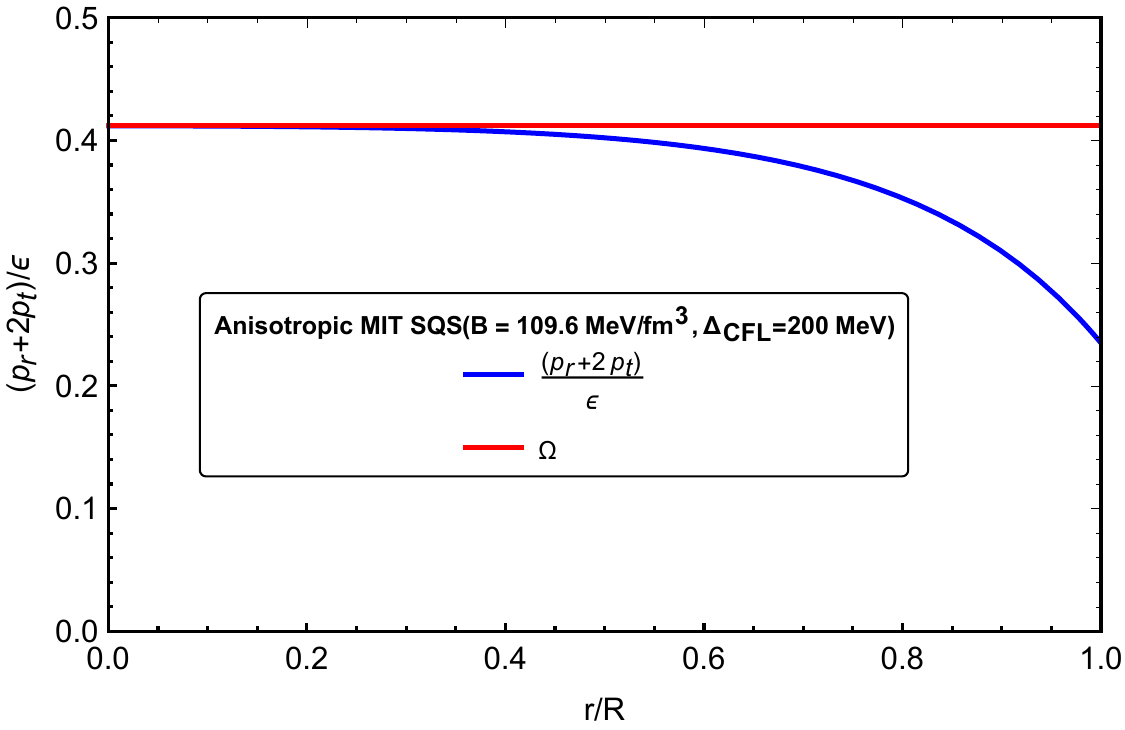}
		\caption{Radial profiles of \((p_r+2p_t)/\epsilon\) and the value of the parameter \(\Omega\) corresponding to \textcolor{black}{ \(M_{PH}=2.40\,M_{\odot}\) and \(R_{PH}=12.80\,\mathrm{km}\)}, for an anisotropic MIT bag SQS in the CFL phase with \textcolor{black}{\(B=109.6\,\mathrm{MeV/fm^3}\)} and \(\Delta_{\mathrm{CFL}}=200\,\mathrm{MeV}\).}
		\label{omega}
	\end{figure}
\begin{equation}
	\sup_{r>0}\frac{2m(r)}{r}
\leqslant
\frac{(1+2\Omega)^2-1}{(1+2\Omega)^2},
	\label{eq:buchdahl_andreasson}
\end{equation}
where  $\Omega$ is defined  as a positive number through the  matter condition
\begin{equation}
\frac{	P_r+2P_t}{\epsilon}\leqslant\Omega,
	\label{eq:andreasson_condition}
\end{equation}
and sup stands for the supremum  which means the largest value of $2m(r)/r$ over the relevant radial domain.
\begin{figure}
	\includegraphics[width=\columnwidth]{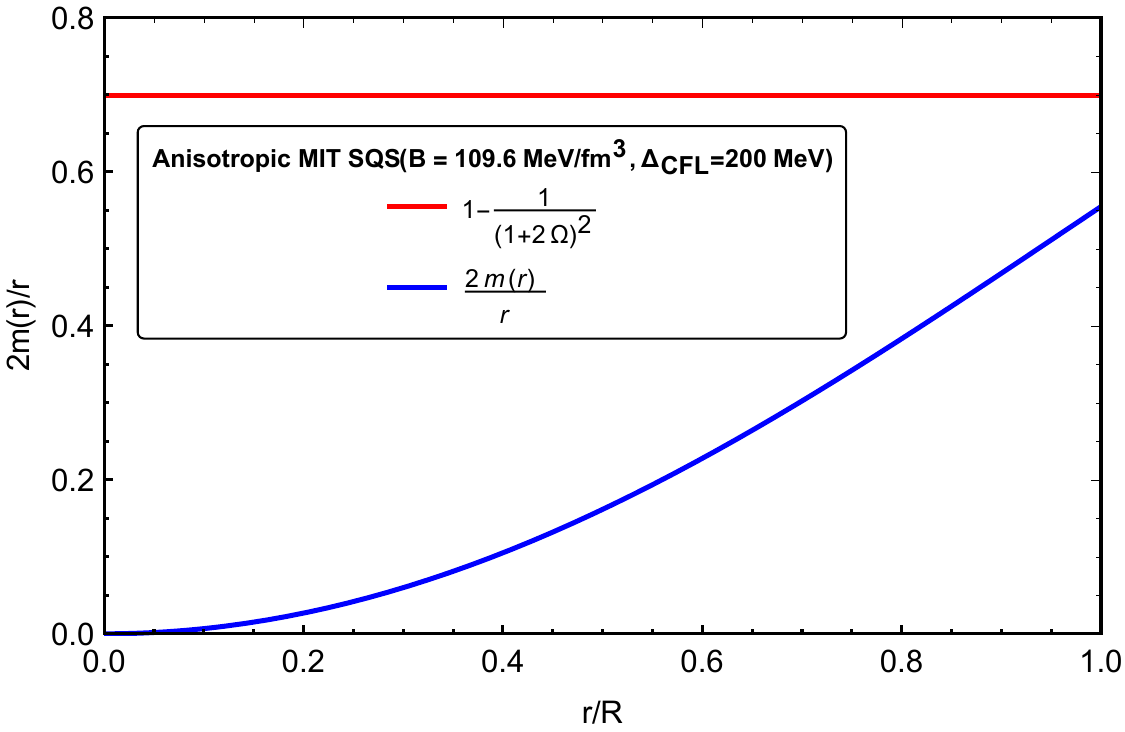}
	\caption{Radial profiles of \(2m(r)/r\) and the corresponding Buchdahl--Andréasson upper bound, \(\displaystyle 1-\frac{1}{(1+2\Omega)^2}\), for \textcolor{black}{ \(M_{PH}=2.40\,M_{\odot}\) and \(R_{PH}=12.80\,\mathrm{km}\).}}
	\label{limitBA}
\end{figure}
We examined the Buchdahl–Andréasson bound for anisotropic configurations in the CFL phase for both the MIT bag and NJL models. All configurations satisfy this bound (see Table \ref{tab:Herrera-mit-njl-z}). As an example, Figs.~\ref{omega} and \ref{limitBA} show the results for the anisotropic MIT bag model in the CFL phase with \textcolor{black}{ \(B=109.6\,\mathrm{MeV/fm^3}\)} and a gap parameter of \(\Delta_{\mathrm{CFL}}=200\,\mathrm{MeV}\), corresponding to \textcolor{black}{\(M_{\mathrm{PH}}=2.40\,M_{\odot}\) and \(R_{\mathrm{PH}}=12.80\,\mathrm{km}\)}.
In Fig.~\ref{omega}, the left-hand side of Eq.~\eqref{eq:andreasson_condition} is shown by the blue curve, while the constant parameter \textcolor{black}{\(\Omega=0.412\)} is represented by the red line. The red line lies above the blue curve for all values of \(r\), satisfying the condition.
In Fig.~\ref{limitBA}, the left-hand side of Eq.~\eqref{eq:buchdahl_andreasson} is shown by the blue curve, while the right-hand side, \(1-1/(1+2\Omega)^2=\textcolor{black}{0.699}\), is represented by the red line. The blue curve remains below the red line, confirming that the Buchdahl–Andréasson bound is satisfied.
%%%%%%%%%%%%%%%%%%%%%%%%%%%%%%%%%%%%%%%%%%%%%%%%%%%%%%%%%%%%%%%%%%%%%%%%%%%%%%%%%%%%
\section{Conclusion}
\addcontentsline{toc}{section}{Conclusion}
Our main motivation in this work was to obtain the SQS masses in the mass gap region consistent with $M-R$ observational  constraints from different pulsars and tidal deformabilty from GW170817 event.  To this end, we employed MIT bag and NJL models in both isotropic and anisotropic configurations with and without CFL phase. In the absence of the CFL phase, we have calculated  structural properties of SQSs for two different typical bag constants, $B=50$ and $80  \,\mathrm{MeV/fm^3}$. We then investigated  different constraints such as stability of SQM, the causality of both radial and tangential pressure components, Herrera cracking criterion and tidal deformability from  GW170817. In case of anisotropic configurations, we indicated that although they lead to SQSs with masses in the mass gap region, the causality condition on tangential pressure component reduces the allowed masses significantly (see Table
 \ref{tab:mit-njl}). This Table shows that the only case which can reach to the $M_{PH}$  $\sim 2.\,M_\odot$ is the isotropic configuration in MIT bag model with $B=50 ~\mathrm{MeV/fm^3}$.
 
  Moreover, we have shown  the allowed range of bag constants for both NJL and MIT model consistent with all observational and theoretical constraint  for both isotropic and anisotropic  cases in Appendix~\ref{tidalcon}. The maximum mass achieved in all cases is $M_{PH} = 2.06\,M_\odot$.   Therefore, we concluded that there is no chance to obtain SQSs with masses in mass gap region in the absence of CFL phase in both MIT bag and NJL models.

Next, we continued our calculations in the presence of CFL phase for the gap parameters $\Delta=200$ and $250\, MeV$. For each value of $\Delta$ in  anisotropic case, we obtained the allowed region of bag constant with its minimum value comes from tidal deformability constraint. The  maximum value  for bag constant obtained by imposing the corresponding $M-R$ plot  passes through all observational mass-radius contours of different pulsars. For this region of bag constant ($B_{min}<B<B_{max}$), the allowed  masses and radii of SQSs are in mass gap region which satisfy all the theoretical and observational constraints. On the other hand, we showed that tidal deformability forbids masses grater that $ 2.46 M_{\odot}$ in isotropic case (see Table \ref{tab:mit-njl-cfl}).
Therefore, our results for the CFL phase demonstrate that anisotropic configurations significantly extend the range of physically allowed masses. In particular, massive compact objects such as PSR J0740+6620, PSR J0952$-$0607, PSR~J1748$-$2021B, and the secondary components of GW190814 and GW200210 can be consistently described within anisotropic framework. 

Furthermore, we calculated the compactness,  surface redshift and Buchdahl--Andréasson condtion for anisotropic configurations in the CFL phase corresponding to the allowed bag parameter ranges, providing additional insight into the physical properties of the resulting strange quark stars. These results are summarized in Table~\ref{tab:Herrera-mit-njl-z}.
Therefore, our study shows that anisotropy is not only a natural result of the field equations, but also an important component for connecting dense SQM models with observations.
\appendix
The following appendices provide a detailed derivation of the EOS for the MIT bag and NJL models at typical bag constants $B = 50$ and $80~\mathrm{MeV/fm^3}$ in absence of CFL phase. We also verify causality, Witten's stability, the Herrera cracking condition, tidal deformability, and pressure anisotropy. This  procedure is analogously applied to the CFL phase, but is omitted here for brevity.\\

\section{EOS of SQM within the NJL model and MIT bag model in quadratic form}
\label{appendix1}
%\label{sec:eos}
An EOS is a mathematical relation between pressure (P) and energy density ($\epsilon$). Understanding the EOS enables us to investigate various thermodynamic properties, such as the speed of sound and the adiabatic index, as well as to determine the structural features of compact stars \citep{Sedaghat2024}. 
Furthermore to derive the EOS, we adopt certain conditions, including local charge neutrality and beta equilibrium.

The Nambu–Jona-Lasinio (NJL) model is an effective field theory that describes quark interactions.
% via local four-point interactions.
It incorporates spontaneous chiral symmetry breaking, a key mechanism for understanding quark mass generation in low-energy QCD (order of $1\, \text{GeV}$). In general, the Lagrangian of the (2+1)-flavor NJL model takes the following form \citep{Li2020,Mishustin2000,Hanauske2001,E.Panah2024,Chu2016},

\begin{align}
	\mathcal{L}_{NJL}=\nonumber&\bar{\psi}(i{\partial}\!\!\!\slash-m)\psi +\sum_{i=0}^{8} G \big\lbrack(\bar{\psi}\lambda_{i}\psi)^{2} + (\bar{\psi} i \gamma_{5} \lambda_{i} \psi)^{2}\big\rbrack\\
	&-K\big(\det\big\lbrack\bar{\psi}(1+\gamma_{5})\psi)\big\rbrack+\det\big\lbrack\bar{\psi}(1-\gamma_{5})\psi)\big\rbrack\big).
\end{align}
The first term corresponds to the kinetic and mass contributions, with its components defined as follows: $\psi$ is quark field, a Dirac spinor with three flavors (up, down, strange) and $\bar{\psi} = \psi^\dagger \gamma^0$ is Dirac adjoint of the quark field. $\partial\!\!\!\slash = \gamma^\mu \partial_\mu$ is Feynman slash notation for the derivative operator. $m$ is current quark mass matrix in flavor space, typically diagonal:
	$m = \text{diag}(m_u, m_d, m_s)$
	representing the bare masses of the up, down, and strange quarks \citep{Li2020,Buballa1999}. 
	The second term corresponds to the four-fermion interaction, with its components given below: $G$ is coupling constant for the four-fermion interaction. $\lambda^{i}$  ($i=1\rightarrow8$) is the Gell-Mann matrix in flavor space, and $\lambda^{0}=\sqrt{\frac{2}{3}}I$ ($I$ is the identity matrix) \citep{Li2020,Buballa1999}.
	The third term corresponds to the six-fermion interaction, with its components detailed below:  $K$ is six-fermion interaction coupling constant. $\gamma_5 = i\gamma^0\gamma^1\gamma^2\gamma^3$ is chirality matrix \citep{Li2020,Buballa1999}. 

In the NJL model, the mean-field approximation is applied to the interaction terms \citep{Liu2021}. Rather than accounting for the full complexity of quark-quark interactions, this approach assumes that each quark interacts with an average field generated by the surrounding quarks. Within this framework, we compute the dynamical quark mass $M_{i}$, which arises due to spontaneous chiral symmetry breaking \citep{Li2020},
\begin{align}\label{gap}
	M_{i}=m_{i}-4G\langle\bar{\psi}\psi\rangle_{i}+2K\langle\bar{\psi}\psi\rangle_{j}\langle\bar{\psi}\psi\rangle_{k},
\end{align}
which determines the constituent quark mass $M_{i}$ in terms of the quark condensate, commonly referred to as the gap equation. The indices $i$, $j$ and $k$ represent quark flavors. For instance, if $i$ corresponds to the up quark, then $j$ and $k$ denote the down and strange quarks, respectively.
The $\langle\bar{\psi}\psi\rangle_{i}$ and $\langle\psi^{\dagger}\psi\rangle_{i}$ are the quark
condensate and quark number density of flavor i, respectively.
For $T=0$, ${\mu_{i}}\neq0$ \citep{Li2020},
\begin{align}\label{chegalesh}
	\resizebox{\columnwidth}{!}{$
		{\langle\bar{\psi}\psi\rangle}_{i}=
		\begin{cases}
			-\frac{3M_{i}}{\pi^{2}}\int_{\sqrt{{\mu_{i}}^{2}-M_{i}^{2}}}^{+\infty}dp\frac{[1-Erf(\sqrt{M_{i}^{2}+p^{2}}\sqrt{\tau_{UV}})]p^{2}}{\sqrt{M_{i}^{2}+p^{2}}},\,\quad M_{i}<\mu_{i}\\
			\frac{3M_{i}}{4\pi^{2}}\Big[-M_{i}^{2}Ei(-M_{i}^{2}\tau_{UV})-\frac{e^{-M_{i}^{2}\tau_{UV}}}{\tau_{UV}}\Big],\quad\qquad M_{i}>\mu_{i}
		\end{cases}$}
\end{align}
\begin{align}\label{number}
	n_{i}=\langle\psi^{\dagger}\psi\rangle_{i}=
	\begin{cases}
		\frac{1}{\pi^{2}}\big(\sqrt{{\mu_{i}}^{2}-M_{i}^{2}}\big)^{3},\quad \mu_{i}>M_{i},\\
		0,\qquad\qquad\qquad\qquad\!\! \mu_{i}<M_{i},
	\end{cases}
\end{align}
where $\tau_{UV}$ is related to the ultrablack cutoff $\Lambda_{UV}$ as $\tau_{UV}=\Lambda_{UV}^{-2}$. Here $
Ei(x)=-\int_{-x}^{\infty} dy \frac{e^{-y}}{t}$ and $
Erf(x)=\frac{2}{\sqrt{\pi}}\int_{0}^{x} e^{-\eta^{2}}d\eta$ are the exponential integral function and error function, respectively \citep{Li2020}.
 In Ref.~\cite{Li2020}, by assuming the isospin symmetry ($m_u = m_d = \bar{m}=3$ MeV)  and $m_s \simeq 103$ MeV, the remaining free parameters---the proper-time cutoff $\Lambda_{\text{UV}}$, the four-fermion coupling $G$, and the 't Hooft six-fermion coupling $K$---are fixed  by  fitting  to the  observables such as $f_\pi \simeq 92$ MeV, $m_\pi \simeq 135$ MeV, $m_K \simeq 495$ MeV, and $m_\eta \simeq 548$ MeV. The parameters of   NJL model are summarized in Table~\ref{parameters}.
\begin{deluxetable}{cc}\label{parameters}
	\tablecaption{Parameters of the NJL model and experimental observables used in the parameter fitting procedure. The current quark masses $m_u$ and $m_s$ are fixed before the fitting process \citep{Li2020}. \label{tab:NJL-parameters}}
	\tablehead{
		\colhead{Parameter} &
		\colhead{Value}
	}
	\startdata
	$\Lambda_{\rm UV}$ & $1350\,\mathrm{MeV}$ \\
	$G$ & $1.46\times10^{-6}\,\mathrm{MeV}^{-2}$ \\
	$K$ & $2.55\times10^{-14}\,\mathrm{MeV}^{-5}$ \\
	$m_u=m_d$ & $3\,\mathrm{MeV}$ \\
	$m_s$ & $103\,\mathrm{MeV}$ \\
%	$f_\pi$ & $92\,\mathrm{MeV}$ \\
%	$M_\pi$ & $135\,\mathrm{MeV}$ \\
%	$M_{K^0}$ & $495\,\mathrm{MeV}$ \\
%	$M_\eta$ & $548\,\mathrm{MeV}$ \\
%	$M_{\eta'}$ & $958\,\mathrm{MeV}$ \\
	\enddata
\end{deluxetable}

For a mixture of up, down, and strange quarks in quark stars, certain physical conditions must be satisfied:
\begin{itemize}
	\item Beta equilibrium is a state achieved when the chemical potentials of particles are balanced through weak interactions  \citep{Kurkela2010,Sedaghat2025},
\end{itemize}
\begin{align}
	\nonumber d&\rightarrow u+e+\bar{\nu_{e}}\quad\&\quad u+e\rightarrow d+\nu_{e}\\
	s&\rightarrow u+e+\bar{\nu_{e}}\quad\&\quad u+e\rightarrow s+\nu_{e}
\end{align}
\begin{align}
	s+u\longleftrightarrow d+u
\end{align}
which result in the following constraints for the chemical
potentials of the quarks,
\begin{align}\label{beta}
	\mu_{s}=\mu_{d}\equiv\mu,\qquad\&\qquad\mu_{u}=\mu-\mu_{e}.
\end{align}
\begin{itemize}
	\item Local charge neutrality refers to the condition in which, within a small and localized region of a system, the total positive and negative charges are balanced such that there is no net electric charge in that specific area,
	\begin{align}\label{local}
		\frac{2}{3} n_{u} - \frac{1}{3}  n_{d} - \frac{1}{3}  n_{s} - n_{e}=0,
	\end{align}
	where, the electron number density $n_{e}$ is given by $n_{e}=\frac{\mu_{e}^{3}}{3\pi^{2}}=\frac{(\mu-\mu_{u})^{3}}{3\pi^{2}}$.
	\item Baryon number density refers to the number of baryons per unit volume in a given region of space,
	\begin{align}\label{baryon}
		n_{B}=\frac{n_{u}+n_{d}+n_{s}}{3}.
	\end{align}
\end{itemize}
\begin{deluxetable}{ccccc}
	\tablecaption{Parameters of the EOS, $P=-\beta_{0}+\beta_{1}\,\epsilon+\beta_{2}\,\epsilon^{2}$, in the MIT and NJL models. Here, $n_{B_{min}}$ is the minimum baryon number density and $n_0$ is the nuclear saturation density.\label{tab:eosNM}}
	\tablehead{
		\colhead{$n_{B_{min}}(\mathrm{GeV})$} &
		\colhead{$B(\mathrm{MeV/fm^{3}})$} &
		\colhead{$\beta_{0}(\mathrm{MeV/fm^{3}})$} &
		\colhead{$\beta_{1}$} &
		\colhead{$\beta_{2}(\mathrm{MeV/fm^{3}})^{-1}$}
	}
	\startdata
	\multicolumn{5}{c}{\textbf{NJL model}} \\
	\tableline
	1.82 $n_0$&50 & 61.63 & 0.20 & $3.6\times10^{-5}$ \\
	2.64 $n_0$&80 & 99.70  & 0.20 & $3.4\times10^{-5}$ \\
	\tableline
	\multicolumn{5}{c}{\textbf{MIT bag model}} \\
	\tableline
	1.63 $n_0$&	50 & 71.34 & 0.33 & 0 \\
	2.29 $n_0$&	80 & 111.23  & 0.33 & 0 \\
	\enddata
\end{deluxetable} 
\begin{figure}
	\includegraphics[width=\columnwidth]{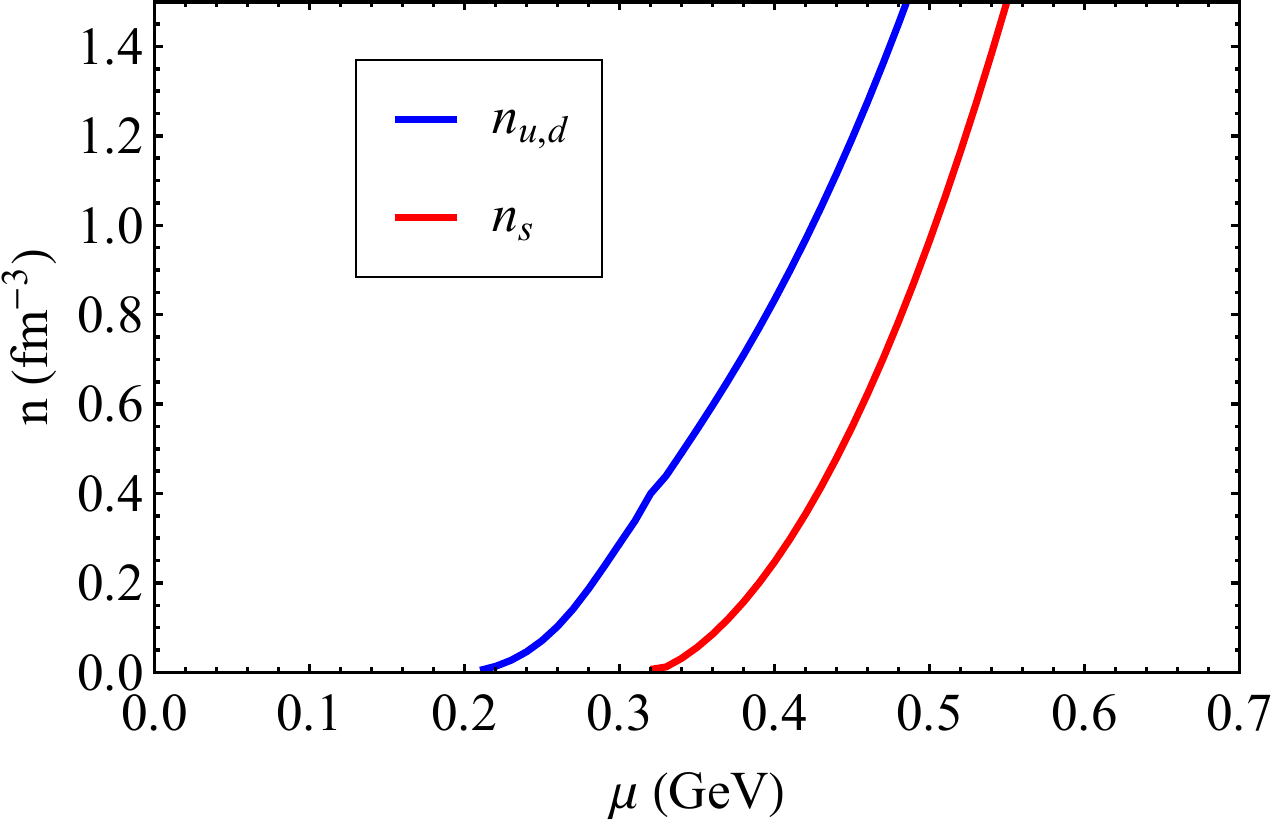}
	\caption{Quark number densities $n_i$ versus chemical potential $\mu_i$ for the three flavors ($u$, $d$, $s$). The curves are obtained from the NJL model and agree with the $\alpha=0$ case of Ref.~\cite{Li2020}.}
	\label{nq-mu}
\end{figure}
To extract the EOS, we adopt an approach similar to that of Ref.~\citep{Li2020}. In the first step, the system of gap equations (Eqs.~ \eqref{gap}) is solved for given values of the chemical potentials of each flavor, $\mu_i$, yielding the dynamical masses $M_i$.
Substituting these masses into  Eq.~\eqref{number}, the quark number density as function of $\mu_i$,  is computed for all three quark flavors; the results are displayed in Fig.~\ref{nq-mu}. These results  are consistent with the corresponding curve for $\alpha=0$ in Ref.~\citep{Li2020}. 
It is nothing that these functions depend only on the set of model parameters and the regularization scheme listed in Table~\ref{parameters}, and remain valid as long as these parameters are unchanged.
In the second step, Eqs.~(\ref{beta}), (\ref{local}) and \eqref{baryon} are used to identify physical chemical potentials.   The only input at this stage is the baryon number density $n_B$ defined in \eqref{baryon}. We start by choosing a minimum value of baryon number density, $n_{B_{min}}$, as the surface value and then increase it to a large value such as $\sim 10 n_0$. For each specified value of $n_{B_{min}}$, the Eqs.~\eqref{beta}, \eqref{local} and \eqref{baryon} are solved simultaneously to determine the unique set $(\mu_u,\mu_d,\mu_s,\mu_e)$.  \textcolor{black}{The pressure is then computed from}
\textcolor{black}{\begin{align}\label{press}
P(\mu_B)=P(0)+\int_{0}^{{\mu}_B} d\mu^{\prime}\,\, n_{B}(\mu^{\prime}),
\end{align}}
\textcolor{black}{where ${{\mu}_B}={{\mu}_u}+{{\mu}_d}+{{\mu}_s} $.  $P(0)$ is defined as minus of the bag pressure, $-B$, \citep{Li2020} where $B$ is obtained by imposing   $P({{\mu}_B}_0)=0$ in which  ${{\mu}_B}_0$ is the baryon chemical potential at the star surface corresponding to the $n_{B_{min}}$. }
 For each chosen $n_{B_{min}}$, there is a corresponding value of ${{\mu}_B}_0$ and therefore, a specific bag pressure. For example, the values $n_{B_{min}}=1.82\,n_0$ and $n_{B_{min}}=2.64\,n_0$ correspond to bag constants of $B=50$ and $80\,\mathrm{MeV/fm^3}$, respectively. 
 Finally, the energy density is obtained via the thermodynamic relation
 \begin{align}\label{energy}
 \epsilon({{\mu}_B})=-P({{\mu}_B})+{{\mu}_B} \,\, n_{B}({{\mu}_B}).
 \end{align}
  The EOS is subsequently obtained from the determined pressure and energy density. Table \ref{tab:eosNM} presents the EOSs corresponding to bag constants of \(B=50\) and \(80\,\mathrm{MeV/fm^3}\). As mentioned earlier,  we also derive the EOS within the MIT bag model framework. In the MIT bag model, the number density of a quark of flavor \(i\), \(n_i\), with rest mass \(m_i\), is given by the simple expression,
\begin{align}
	n_{i}=\frac{N}{V}=\frac{(\mu_i^{2}-m_i^{2})^{\frac{3}{2}}}{\pi^{2}}.
\end{align}
By applying the same conditions used for the NJL EOS—namely beta equilibrium and local charge neutrality—and using Eqs. \eqref{press} and \eqref{energy}, we derive the EOSs for the MIT bag model corresponding to bag pressures of \(B=50\) and \(80\,\mathrm{MeV/fm^3}\), as listed in Table \ref{tab:eosNM}.

A fundamental difference between the EOS of the NJL model and that of the MIT bag model lies in how the quark number density is treated. In the MIT model, the number density has a simple form and is computed using fixed quark rest masses. In contrast, the NJL model provides a more detailed description in which the number density is obtained using dynamically generated quark masses within the mean-field approximation. This distinction has a significant impact on the resulting EOS. 

Another important difference concerns quark confinement. Although the NJL model accounts for dynamically generated quark masses through chiral symmetry breaking, it does not explicitly incorporate quark confinement. The MIT bag model, on the other hand, accounts for confinement phenomenologically by assuming that quarks are confined within a finite region, known as the bag, with the bag constant representing the energy density difference between the confined and vacuum phases.
	
\begin{figure}
	\includegraphics[width=\columnwidth]{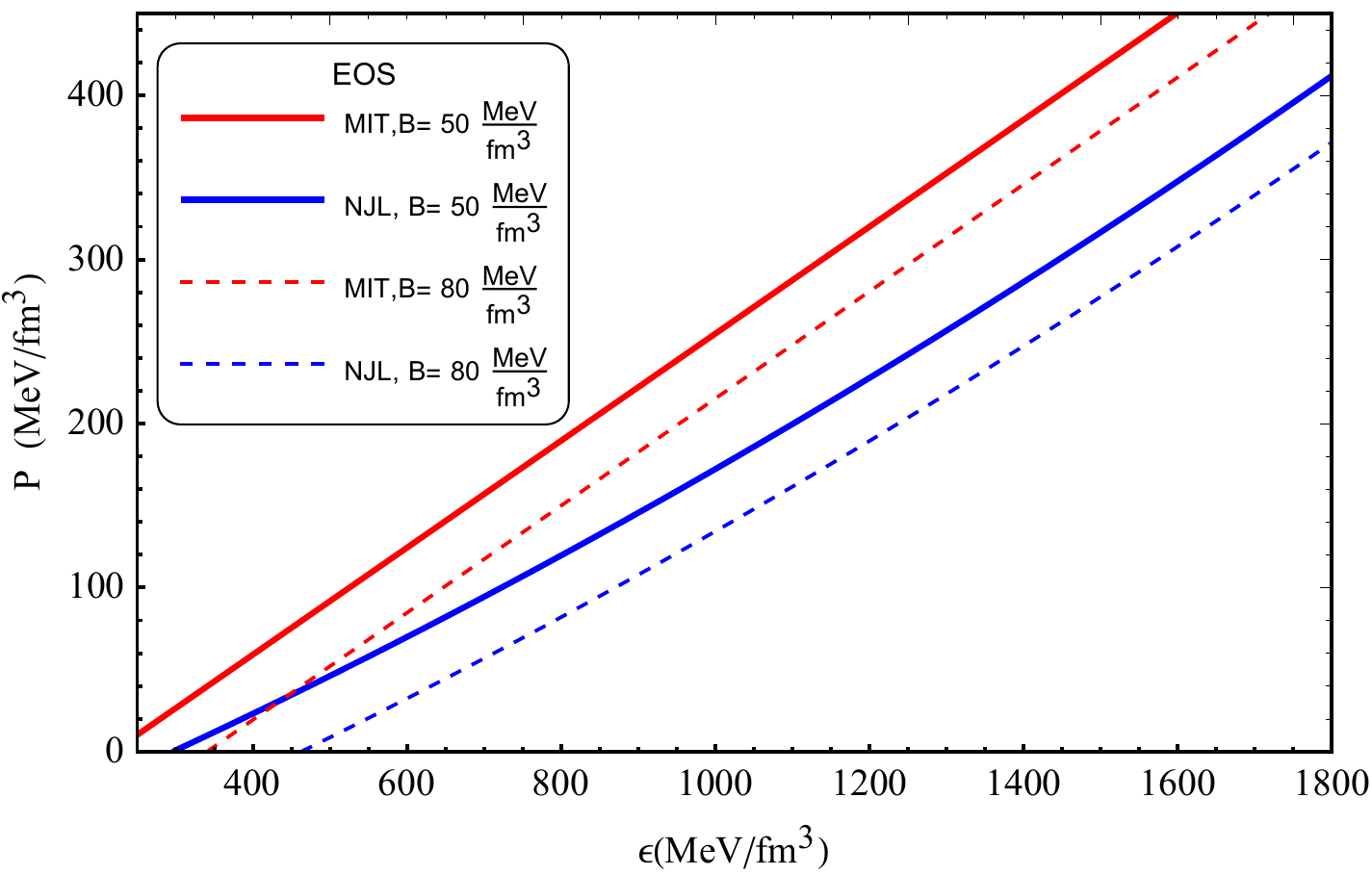}
	\caption{Equations of state for two different bag constants, $B=50\,\mathrm{MeV/fm^3}$ and $B=80\,\mathrm{MeV/fm^3}$.}
	\label{eos}
\end{figure}

	Figure \ref{eos} shows for a given energy density, the MIT bag model yields a higher pressure than the NJL model. As noted earlier, this difference stems from the inclusion of quark interactions and dynamically generated masses in the NJL model, which add to the system’s energy. Consequently, the MIT EOS is noticeably stiffer than the NJL EOS. A stiffer EOS generally supports a larger maximum stellar mass because it provides higher pressure at a given energy density. This additional pressure more effectively counterbalances gravity, allowing the star to sustain a greater mass without collapsing into a black hole.
	\section{Derivation of Anisotropic Parameter}
	\label{f1}
	The concept of anisotropy $(\Delta)$ in pressure arises, which represents the difference between tangential and radial pressures  \citep{Kumar2021,Deb2018},
	\begin{align}\label{delta}
	\Delta(r)=P_{t}(r)-P_{r}(r).
	\end{align}
	Now we adopt a general quadratic EOS with three non-negative parameters for the radial pressure as a function of energy density, \(P(r) = -\beta_0 + \beta_1 \epsilon(r) + \beta_2 \epsilon(r)^2\). Here $\beta_0$ must be positive to satisfy the bag constant requirements; $\beta_1$ must be positive to ensure a positive speed of sound; and we consider $\beta_2>0$ to be consistent with our NJL model.
	By setting the pressure to zero, the energy density at the surface is obtained as follows,
	\begin{align}\label{27n}
	P\nonumber=&-\beta_0+\beta_1\, \epsilon +\beta_2 \,\epsilon^2\\&
	\xrightarrow{\color{black}P=0}  \epsilon_{0}=\frac{-\beta_1+\sqrt{\beta_1^2+4 \beta_0 \beta_2}}{2 \beta_2}.
	\end{align}
	Using Eqs. \eqref{24}, \eqref{26}, and \eqref{27n}, the central energy density is obtained based on the mass($M$) and radius($R$) of the star,
	\begin{small}
		\begin{align}\label{ecn}
		%\epsilon_c=\frac{0.596831 \left( M-0.00144933 R^3\right)}{R^3}
		\epsilon_c=-\frac{3 \left(-2 \pi  R^3 \beta_1-5 M \beta_2 +2 \pi  R^3\sqrt{\beta_1^2+4 \beta_0 \beta_2}\right)}{8 \pi  \beta_2 R^3}.
		\end{align}
	\end{small}
	Note that the limits of the integral in Eq. \eqref{24} are considered from zero to the $R$ of the star. Then, by substituting Eqs. \eqref{27n} and \eqref{ecn} into Eq. \eqref{26}, the energy density function in terms of the mass and radius of the star is obtained,
	\begin{align}\label{32n}
	%\epsilon(r)=\frac{M \left(0.596831 R^2-0.596831 r^2\right)}{R^5}+\frac{0.00144168 r^2}{R^2}-0.000865007
	\epsilon(r)\nonumber=&-\frac{15 M r^2}{8 \pi  R^5}+\frac{15 M}{8 \pi  R^3}+\frac{3 \beta_1}{4 \beta_2}-\frac{5 \beta_1 r^2}{4 \beta_2 R^2}\\&-\frac{3 \sqrt{4 \beta_0 \beta_2+\beta_1^2}}{4 \beta_2}+\frac{5 r^2 \sqrt{4 \beta_0 \beta_2+\beta_1^2}}{4 \beta_2 R^2}.
	\end{align}
	%The energy density diagram for the minimum baryon density of 2.5 times the nuclear saturation density is shown in Figure \ref{enjl}.\\
	By substituting Eqs. \eqref{24} and \eqref{32n} into the  \eqref{25}, 
	%first Einstein field equation, Eq. \eqref{1}
	the $\lambda$ parameter is obtained,
	\begin{align}\label{lambda}
	\resizebox{\columnwidth}{!}{
		$	\lambda =-\ln \left(\frac{r^2 \left(\beta_2 M \left(3 r^2-5 R^2\right)+2 \pi  R^3 \left(R^2-r^2\right) \left(\sqrt{4 \beta_0 \beta_2+\beta_1^2}-\beta_1\right)\right)}{\beta_2 R^5}+1\right).$}
	\end{align}
	Now by substituting Eq. \eqref{32n} into the quadratic EOS, the radial pressure becomes as follows,
	\begin{scriptsize}
		\begin{align}\label{33n}
		P_r(r)\nonumber=&-\beta_0+\beta_1\, \epsilon(r) +\beta_2 \,\epsilon(r)^2\\\nonumber
		=&\frac{5 (R^2-r^2)}{64 \pi ^2 \beta_2 R^{10}}	\bigg\{
		60 \pi  \beta_2 M R^3 r^2 \left(\sqrt{4 \beta_0 \beta_2+\beta_1^2}-\beta_1\right)\\\nonumber&+	12 \pi  \beta_2 M R^5 \left(5 \beta_1-3 \sqrt{4 \beta_0 \beta_2+\beta_1^2}\right)+45 \beta_2^2 M^2 \left(R^2-r^2\right)\\\nonumber&+8 \pi ^2 R^6 \left(R^2 \left(3 \beta_1 \left(\beta_1-\sqrt{4 \beta_0 \beta_2+\beta_1^2}\right)+2 \beta_0 \beta_2 \right)\right)\\&+8 \pi ^2 R^6 \left(-5 r^2 \left(-\beta_1 \sqrt{4 \beta_0 \beta_2+\beta_1^2}+2 \beta_0 \beta_2+\beta_1^2\right)\right)
		\bigg\}.
		\end{align}
	\end{scriptsize}
	By substituting Eqs. \eqref{lambda} and \eqref{33n} into Einstein's second equation, Eq. \eqref{2}, the parameter $\nu^{\prime}$ is obtained,
	\begin{scriptsize}
		\begin{align}
		\nu^{\prime}(r)\nonumber=&\frac{1}{A}\times\bigg\{
		225 r\beta_2^2 M^2 \left(r^2-R^2\right)^2\\\nonumber&-300 \pi \beta_2 M R^3 r^5 \left(\sqrt{4 \beta_0 \beta_2+\beta_1^2}-\beta_1\right)\\\nonumber&-24 \pi  \beta_2 M R^5 r^3 \left(-20 \sqrt{4 \beta_0 \beta_2+\beta_1^2}+25 \beta_1+1\right)\\\nonumber&-4 \pi r \beta_2 M R^3\left(5 R^4 \left(9 \sqrt{4 \beta_0 \beta_2+\beta_1^2}-15 \beta_1-2\right)\right)\\\nonumber&-200\pi^2 r^3 R^6 \left(R^2-r^2\right) \left(-\beta_1 \sqrt{4 \beta_0 \beta_2+\beta_1^2}+2 \beta_0 \beta_2+\beta_1^2\right)
		\\\nonumber&-16\pi^2 rR^8 \left(R^2-r^2\right)\left(\sqrt{4 \beta_0 \beta_2+\beta_1^2}-5 \beta_0 \beta_2\right)\\&-8\pi^2 rR^8\beta_1\left(R^2-r^2\right) \left(15 \sqrt{4 \beta_0 \beta_2+\beta_1^2}-15 \beta_1-2\right)
		\bigg\},
		\end{align}
	\end{scriptsize}
	where
	\begin{scriptsize}
		\begin{align}
		A\nonumber=&8 \pi  R^5 \beta_2 \left(3 M r^4-5 M r^2 R^2+R^5\right)\\&-16 \pi^{2}  r^2 R^8 (r^2-R^2)\left(\sqrt{4 \beta_0 \beta_2+\beta_1^2}-\beta_1 \right).
		\end{align}
	\end{scriptsize}
	Finally, by substituting the necessary parameters into Einstein's third equation, Eq. \eqref{3}, the tangential pressure is obtained.
	\begin{scriptsize}
		\begin{align}
		P_{t}(r)\nonumber=&\frac{1}{D}
		\times\bigg\{
		50625\, \beta_2^4 M^4 r^2 \left(r^2-R^2\right)^4\\&\,\,\,\,\,\,\,\,\,\,\,\,\;-1800 \pi  \beta_2^3  M^2 R^3 \left(r^2-R^2\right)\boldsymbol{\kappa _1}\\\nonumber&\,\,\,\,\,\,\,\,\,\,\;-128 \pi ^4  r^2 R^{12} \left(r^2-R^2\right)\boldsymbol{\kappa_2}\\\nonumber&\,\,\,\,\,\,\,\,\,\,\;+240 \pi ^2 \beta_2^2  M R^6 \boldsymbol{\kappa_3}\,\,\,\,+\,\,128 \pi ^3 \beta_2  R^9 \boldsymbol{\kappa_4}
		\bigg\},
		\end{align}
	\end{scriptsize}
	where
	\begin{scriptsize}
		\begin{align}
		D\nonumber=&2048 \pi ^3 \beta_2 R^{15} \left(\beta_2 \left(3 M r^4-5 M r^2 R^2+R^5\right)\right)\\&+2048 \pi ^3 \beta_2 R^{15} \left(-2 \pi  r^2 R^3 \left(r^2-R^2\right) \left(\sqrt{4 \beta_0 \beta_2+\beta_1^{2}}-\beta_1\right)\right),
		\end{align}
	\end{scriptsize}
	\begin{scriptsize}
		\begin{align}
		\boldsymbol{\kappa_1}\nonumber=&4 R^7 \left(R^2-3 r^2\right)+M r^2 \left(r^2 R^4 \left(165 \sqrt{4 \beta_0 \beta_2+\beta_1^2}-225 \beta_1+34\right)\right)\\\nonumber&+M r^2 \left(75 r^6 \left(\sqrt{4 \beta_0 \beta_2+\beta_1^2}-\beta_1\right)\right)\\\nonumber&+M r^2 \left(-3 r^4 R^2 \left(65 \sqrt{4 \beta_0 \beta_2+\beta_1^2}-75 \beta_1+6\right)\right)\\&+M r^2 \left(+15 R^6 \left(5 \beta_1-3 \sqrt{4 \beta_0 \beta_2+\beta_1^2}\right)\right),
		\end{align}
	\end{scriptsize}
	\begin{scriptsize}
		\begin{align}
		\boldsymbol{\kappa_2}\nonumber=&625 r^6 \left(-2 \beta_0^2 \beta_2^2-4 \beta_0 \beta_1^2 \beta_2-\beta_1^4\right)\\\nonumber&+625 r^6 \left(2 \beta_0 \beta_1 \beta_2 \sqrt{4 \beta_0 \beta_2+\beta_1^2}+\beta_1^3 \sqrt{4 \beta_0 \beta_2+\beta_1^2}\right)\\\nonumber&+R^6 \left(12 \beta_1^2 (50 \beta_0 \beta_2+1)+2 \beta_0 \beta_2 (25 \beta_0 \beta_2+12)+225 \beta_1^4\right)\\\nonumber&+R^6 \left(-6 \beta_1 (25 \beta_0 \beta_2+2) \sqrt{4 \beta_0 \beta_2+\beta_1^2}-225 \beta_1^3 \sqrt{4 \beta_0 \beta_2+\beta_1^2}\right)\\\nonumber&-25r^4R^2\left(-4 \beta_1^2 \left(3 \sqrt{4 \beta_0 \beta_2+\beta_1^2}+50 \beta_0 \beta_2\right)\right)\\\nonumber&-25r^4R^2\left(18 \beta_0 \beta_1 \beta_2 \left(5 \sqrt{4 \beta_0 \beta_2+\beta_1^2}+2\right)-55 \beta_1^4\right)\\\nonumber&-25r^4R^2\left(-2 \beta_0 \beta_2 \left(6 \sqrt{4 \beta_0 \beta_2+\beta_1^2}+35 \beta_0 \beta_2\right)\right)\\\nonumber&-25r^4R^2\left(\beta_1^3 \left(55 \sqrt{4 \beta_0 \beta_2+\beta_1^2}+12\right)\right)\\\nonumber&+5r^2R^4\left(-4 \beta_1^2 \left(13 \sqrt{4 \beta_0 \beta_2+\beta_1^2}+155 \beta_0 \beta_2+1\right)\right)\\\nonumber&+5r^2R^4\left(13 \beta_1^3 \left(15 \sqrt{4 \beta_0 \beta_2+\beta_1^2}+4\right)-195 \beta_1^4\right)\\\nonumber&+5r^2R^4\left(-2 \beta_0 \beta_2 \left(22 \sqrt{4 \beta_0 \beta_2+\beta_1^2}+55 \beta_0\beta_2+4\right)\right)\\\nonumber&+10r^2R^4\beta_1 \left(2 \sqrt{4 \beta_0 \beta_2+\beta_1^2}\right)\\&+10r^2R^4\beta_1 \beta_0 \beta_2 \left(115 \sqrt{4 \beta_0 \beta_2+\beta_1^2}+74\right),
		\end{align}
	\end{scriptsize}
	\begin{scriptsize}
		\begin{align}
		\boldsymbol{\kappa_3}\nonumber=&-120 R^7 r^4 \left(\sqrt{4 \beta_0 \beta_2+\beta_1^2}-\beta_1\right)\\\nonumber&+32R^9 r^2 \left(4 \sqrt{4 \beta_0 \beta_2+\beta_1^2}-5 \beta_1\right)\\\nonumber&-8R^{11} \left(3 \sqrt{4 \beta_0 \beta_2+\beta_1^2}-5 \beta_1\right)\\\nonumber&+Mr^2\left(5 R^8 \left(-135 \beta_1 \sqrt{4 \beta_0 \beta_2+\beta_1^2}+138 \beta_0 \beta_2+147 \beta_1^2+4\right)\right)\\\nonumber&+Mr^2\left(-1125 r^8 \left(\beta_1 \sqrt{4 \beta_0 \beta_2+\beta_1^2}-2 \beta_0 \beta_2-\beta_1^2\right)\right)\\\nonumber&+Mr^2\left(90 r^6 R^2 \left(\beta_1 \left(45 \sqrt{4 \beta_0 \beta_2+\beta_1^2}+3\right)\right)\right)\\\nonumber&+Mr^2\left(90 r^6 R^2 \left(-3 \sqrt{4 \beta_0 \beta_2+\beta_1^2}-80 \beta_0 \beta_2-45 \beta_1^2\right)
		\right)\\\nonumber&+Mr^2\left(4 r^4 R^4 \left(-25 \beta_1 \left(54 \sqrt{4 \beta_0 \beta_2+\beta_1^2}+7\right)\right)\right)\\\nonumber&+Mr^2\left(4 r^4 R^4 \left(169 \sqrt{4 \beta_0 \beta_2+\beta_1^2}+2085 \beta_0 \beta_2+1365 \beta_1^2+3\right)\right)\\\nonumber&+Mr^2\left(2 r^2 R^6 \left(5 \beta_1 \left(315 \sqrt{4 \beta_0 \beta_2+\beta_1^2}+43\right)\right)\right)\\\nonumber&+Mr^2\left(2 r^2 R^6 \left(-187 \sqrt{4 \beta_0 \beta_2+\beta_1^2}\right)\right)\\&+Mr^2\left(2 r^2 R^6 \left(-2040 \beta_0 \beta_2-1635 \beta_1^2-16\right)\right),
		\end{align}
	\end{scriptsize}
	\begin{tiny}
		\begin{align}
		\boldsymbol{\kappa_4}\nonumber=&-10 R^7 \left(15 r^4 \left(\beta_1 \sqrt{4 \beta_0 \beta_2+\beta_1^2}-2 \beta_0 \beta_2-\beta_1^2\right)\right)\\\nonumber&-10 R^7 \left(-8 r^2 R^2 \left(2 \beta_1 \sqrt{4 \beta_0 \beta_2+\beta_1^2}-3 \beta_0 \beta_2-2 \beta_1^2\right)\right)\\\nonumber&-10 R^7 \left(R^4 \left(3 \beta_1 \sqrt{4 \beta_0 \beta_2+\beta_1^2}-2 \beta_0 \beta_2-3 \beta_1^2\right)\right)\\\nonumber&+Mr^2\left(-1875 r^8 \left(\beta_1^2 \sqrt{4 \beta_0 \beta_2+\beta_1^2}+\beta_0 \beta_2 \sqrt{4 \beta_0 \beta_2+\beta_1^2}\right)\right)\\\nonumber&+Mr^2\left(-1875 r^8 \left(-3 \beta_0 \beta_1 \beta_2-\beta_1^3\right)\right)\\\nonumber&-Mr^2\left(15 R^8 \left(60 \beta_1^2 \sqrt{4 \beta_0 \beta_2+\beta_1^2}+(15 \beta_0 \beta_2+2) \sqrt{4 \beta_0 \beta_2+\beta_1^2}\right)\right)\\\nonumber&-Mr^2\left(15 R^8 \left(-\beta_1 (115 \beta_0 \beta_2+2)-60 \beta_1^3\right)\right)\\\nonumber&+Mr^2\left(75 r^6 R^2 \left(\beta_1^2 \left(85 \sqrt{4 \beta_0 \beta_2+\beta_1^2}+9\right)\right)\right)\\\nonumber&+Mr^2\left(75 r^6 R^2 \left(-3 \beta_1 \left(3 \sqrt{4 \beta_0 \beta_2+\beta_1^2}+80 \beta_0 \beta_2\right)\right)\right)\\\nonumber&+Mr^2\left(75 r^6 R^2 \left(2 \beta_0 \beta_2 \left(35 \sqrt{4 \beta_0 \beta_2+\beta_1^2}+9\right)-85 \beta_1^3\right)\right)\\\nonumber&+Mr^2\left(-5 r^4 R^4 \left(\beta_1^2 \left(1605 \sqrt{4 \beta_0 \beta_2+\beta_1^2}+298\right)\right)\right)\\\nonumber&+Mr^2\left(-5 r^4 R^4 \left(-2 \beta_1 \left(149 \sqrt{4 \beta_0 \beta_2+\beta_1^2}+2085 \beta_0 \beta_2+3\right)\right)\right)\\\nonumber&+Mr^2\left(-5 r^4 R^4 \left(6 \sqrt{4 \beta_0 \beta_2+\beta_1^2}\right)\right)\\\nonumber&+Mr^2\left(-5r^4R^4\left(4 \beta_0 \beta_2 \left(255 \sqrt{4 \beta_0 \beta_2+\beta_1^2}+143\right)-1605 \beta_1^3\right)\right)\\\nonumber&+Mr^2\left(r^2 R^6 \left(25 \beta_1^2 \left(177 \sqrt{4 \beta_0 \beta_2+\beta_1^2}+31\right)-4425 \beta_1^3\right)\right)\\\nonumber&+Mr^2\left(r^2 R^6 \left(-\beta_1 \left(775 \sqrt{4 \beta_0 \beta_2+\beta_1^2}+10200 \beta_0 \beta_2+64\right)\right)\right)\\&+Mr^2\left(r^2R^6\left(2 \left(32 \sqrt{4 \beta_0 \beta_2+\beta_1^2}+75 \beta_0 \beta_2 \left(13 \sqrt{4 \beta_0 \beta_2+\beta_1^2}+9\right)\right)\right)\right).
		\end{align}
	\end{tiny}
	With the tangential pressure and radial pressure, the anisotropy parameter is obtained from Eq. \eqref{delta}. It is worth noting that by setting the EOS parameters used in \citep{Deb2018}, we can reproduce their results.

\section{Investigation of dynamical stability, causality and energy conditions}\label{sc}
Evaluating the physical viability of SQSs requires consideration of two key aspects: stability, which ensures equilibrium against gravitational collapse, and causality, which demands that internal signals propagate slower than light. In subsection~\ref{witten}, we investigate Witten's stability condition.  In \ref{sec:ind} and \ref{sos}, we study the adiabatic index and causality conditions, respectively.
\subsection{Witten's stability condition}\label{witten}
\begin{figure}
	\includegraphics[width=\columnwidth]{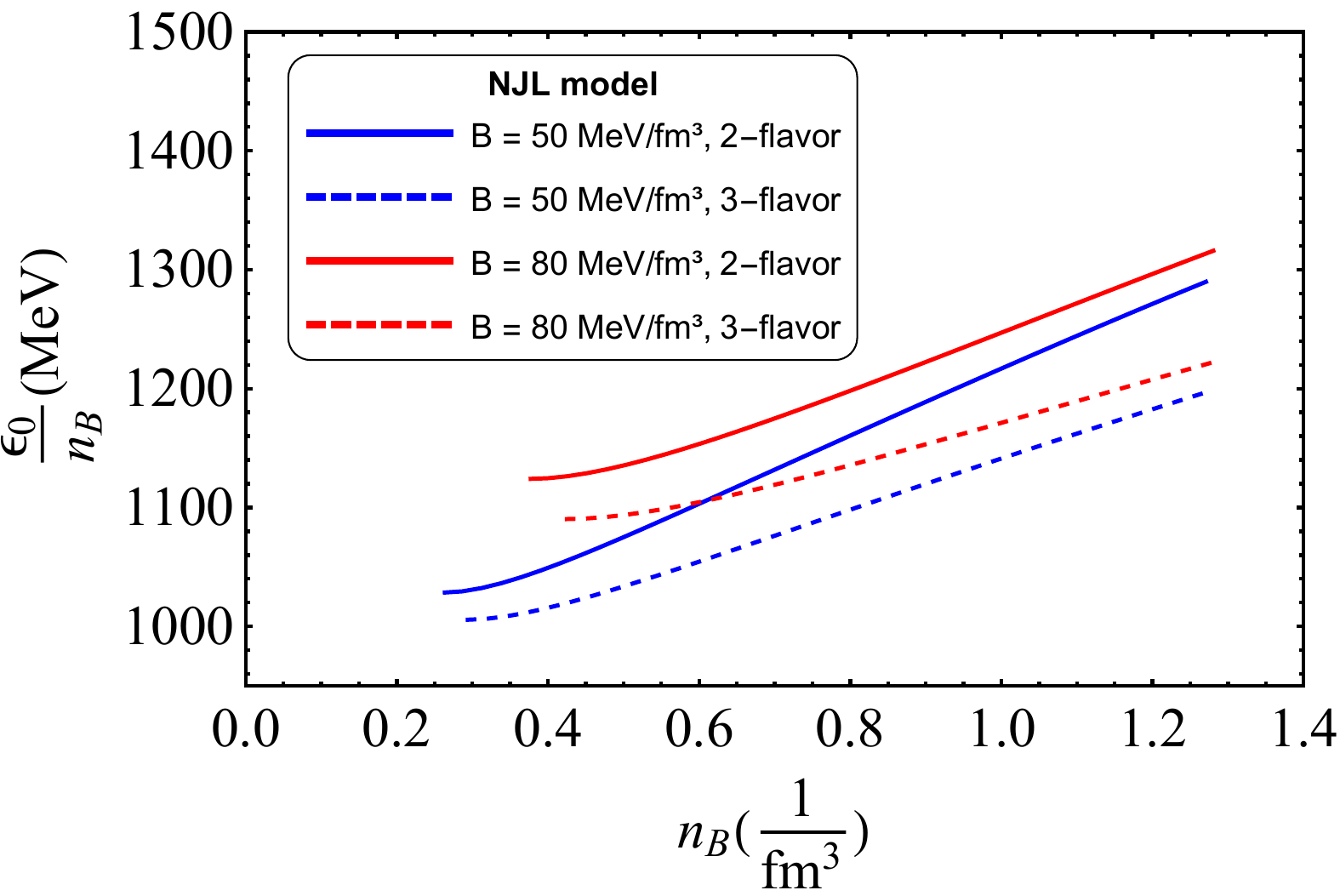}
	\caption{Energy per baryon at the stellar surface, \(\epsilon_0/n_B\), as a function of the baryon number density \(n_B\) for the NJL model with \(B=50\) and \(80~\mathrm{MeV/fm^3}\).}
		\label{2f-3f}
\end{figure}

The stability of SQM can be examined through the condition proposed by Witten \citep{Witten1984,Bodmer1971,FarhiJaffe1984,
	Weber2005,Li2020,Sedaghat2025}. If SQM exists, it may represent the true ground state of QCD, implying that the energy per baryon in SQM at vanishing pressure should be lower than that of the most stable nuclear matter. Using the baryon number density defined in Eq. \eqref{baryon}, the Witten's stability condition requires
\begin{align}
	\left.\frac{\epsilon}{n_B}\right|_{P_r=0}\equiv\frac{\epsilon_{0}}{(n_{B})_{min}}<930~\mathrm{MeV},
\end{align}
where \(\epsilon_0\) and $(n_{B})_{min}$ represent the energy density and baryon number density at stellar surface, respectively.
This condition ensures that SQM is energetically more favorable than the most stable nuclear matter at zero pressure.
As shown in Table \ref{tab:witten}, the MIT bag model satisfies the Witten's stability criterion for the selected range of the bag constant, whereas the NJL model does not. In cases where Witten's stability condition is not explicitly satisfied, it is common to show that the energy per baryon of three-flavor quark matter is lower than that of two-flavor quark matter \citep{Li2020}:
	 %However, in the NJL model, the energy per baryon of three-flavor quark matter is lower than that of two-flavor quark matter \citep{Li2020}:
	\begin{align}
		\left.\frac{\epsilon}{n_B}\right|_{\mathrm{3-flavor}}
		<
		\left.\frac{\epsilon}{n_B}\right|_{\mathrm{2-flavor}}.
	\end{align}
Figure \ref{2f-3f} illustrates this behavior by comparing the energy per baryon of quark matter with two and three flavors in the NJL model for $B=50$ and $80\,\mathrm{MeV/fm^3}$. In Section \ref{CFL}, we have shown that the inclusion of the CFL phase increases the stability of both the MIT and NJL models. In this phase, Witten's stability condition is explicitly satisfied for both models (see Table \ref{tab:mit-njl-cfl}).
%The inclusion of the CFL phase improves the stability of both the MIT and NJL models (see Table \ref{tab:mit-njl-cfl}).}
%\textcolor{black}{As shown in Table \ref{tab:witten}, the Witten stability criterion is satisfied by the MIT bag model for the selected range of the bag constant. In contrast, the NJL model does not satisfy this criterion. Nevertheless, within the NJL framework, the energy per baryon of three-flavor quark matter is lower than that of two-flavor quark matter,
%%	For the MIT bag model considered in this work, the Witten stability criterion is explicitly satisfied for the selected range of the bag constant. In contrast, this condition is not satisfied for the NJL model. Nevertheless, in the NJL framework, the energy per baryon of three-flavor quark matter is lower than that of two-flavor quark matter 
%\citep{Li2020},
%\begin{align}
%		\left.\frac{\epsilon}{n_B}\right|_{\mathrm{3-flavor}}
%	<
%	\left.\frac{\epsilon}{n_B}\right|_{\mathrm{2-flavor}}.
%\end{align}
%As shown in Fig. \ref{2f-3f}, the comparison between the two- and three-flavor energies per baryon for \(B=50\) and \(80\,\mathrm{MeV/fm^3}\) illustrates this behavior in the NJL model.
%}

\begin{deluxetable}{ccc}
	\tablecaption{Witten's stability condition. Energy per baryon at zero pressure ($\epsilon_0/(n_B)_{\min}$) for the MIT and NJL models with $B=50$ and $80~\mathrm{MeV/fm^{3}}$. The NJL results are presented for both three-flavor and two-flavor quark matter.
		\label{tab:witten}}
	\tablehead{
		\colhead{Model} &
		\colhead{$B\,(\mathrm{MeV/fm^{3}})$} &
		\colhead{$\frac{\epsilon_0}{(n_B)_{\min}}(\mathrm{MeV})$}
	}
	\startdata
	MIT&	50 & 829.88 \\
	MIT&	80 & 925.51 \\
	NJL&	50 & 1005.55 \\
	NJL&	80 & 1090.25 \\
	\enddata
\end{deluxetable}
\subsection{Adiabatic index}
\label{sec:ind}
\begin{figure}
	\includegraphics[width=\columnwidth]{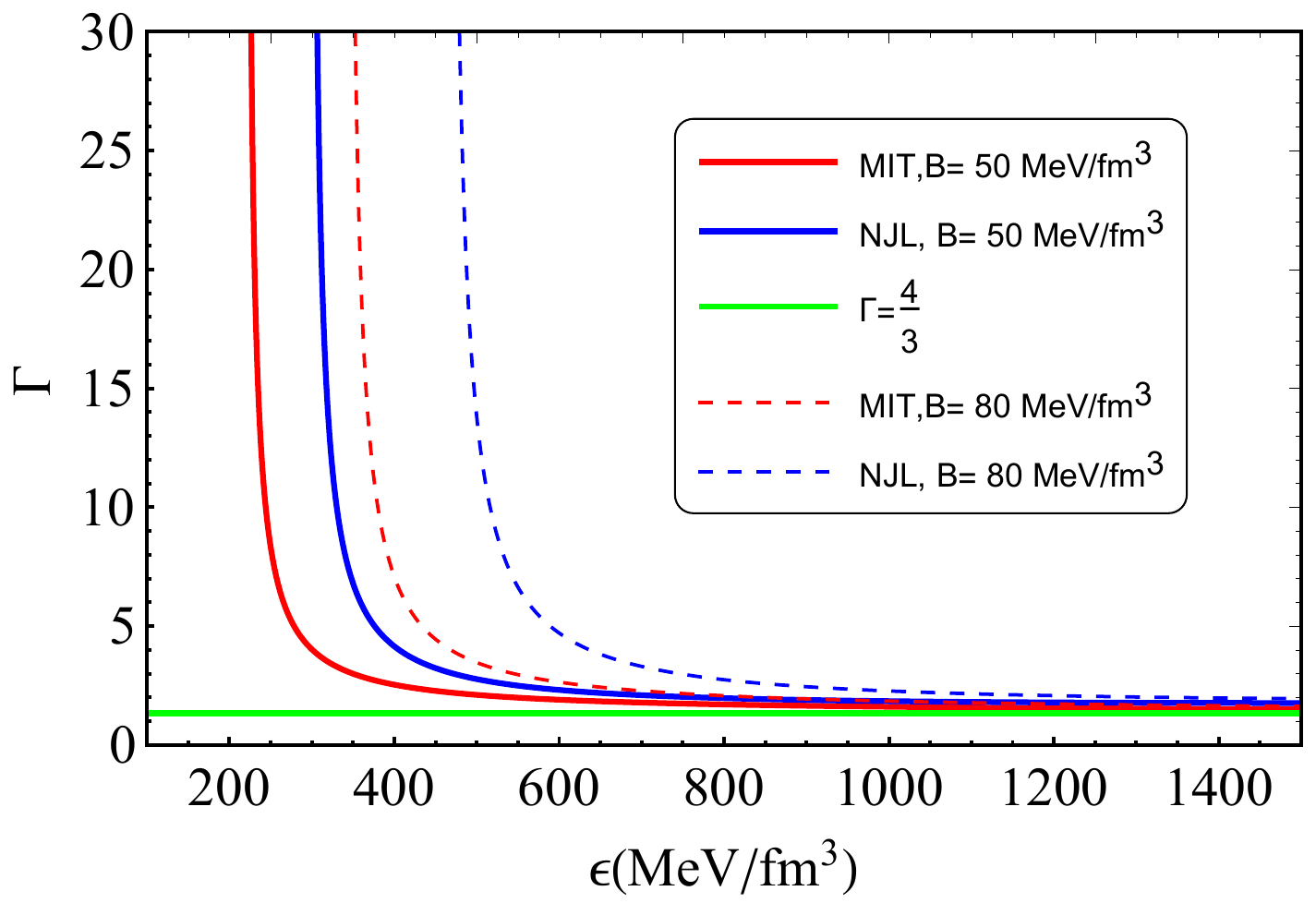}
	\caption{Adiabatic index ($\Gamma$) profiles for the MIT bag model and the NJL model, evaluated for two different bag constants, $B=50\,\mathrm{MeV/fm^3}$ and $B=80\,\mathrm{MeV/fm^3}$.}
	%three minimum baryon number densities: 2.5, 2.75, and 3 $n_0$. }
	\label{adia}
\end{figure}

The adiabatic index serves as a measure of the stiffness of matter, indicating how resistant it is to compression under varying pressure and energy density conditions. The adiabatic index, defined as $\Gamma=\frac{dP_r}{d\epsilon} \frac{P_r+\epsilon}{P_r}$, must exceed $\frac{4}{3}$ to ensure dynamical stability \citep{Glendenning2012, Sedaghat2024, Yazdizadeh2019, Buballa-2005}. This condition arises because, if $\Gamma$ falls below this threshold, the star becomes unstable and undergoes gravitational collapse \citep{Glendenning2012, Sedaghat2025, Buballa-2005}.
As illustrated in Fig. \ref{adia}, all EOSs considered in this study satisfy this requirement, thereby confirming the stability of the corresponding stellar configurations.
\subsection{Causality and Herrera cracking conditions}
\label{sos}
\begin{figure}
			\includegraphics[width=\columnwidth]{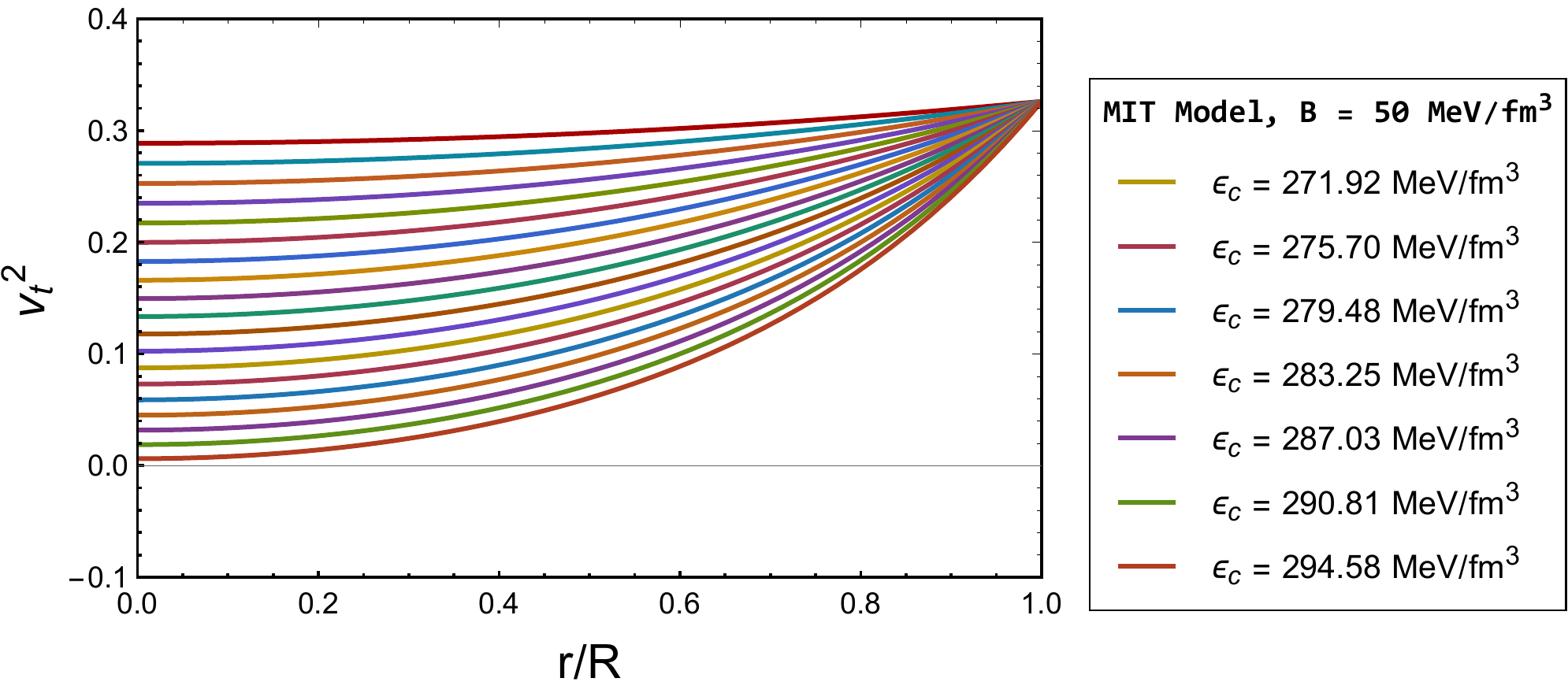}
			\includegraphics[width=\columnwidth]{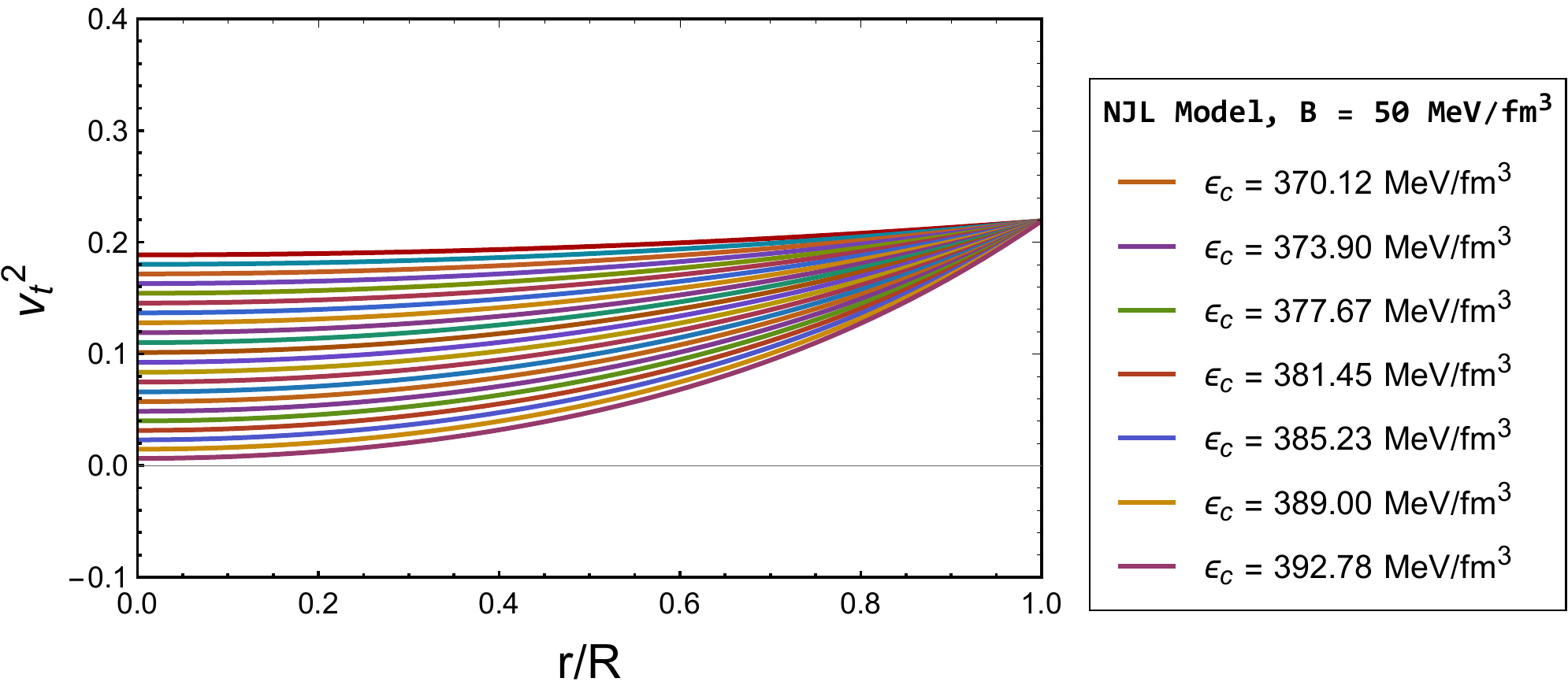}
					\caption{Squared tangential sound speeds, $v_t^2$, as a function of the radial coordinate for various central energy densities. The critical central energy densities for the MIT bag and NJL models ($B=50\,\mathrm{MeV/fm^3}$) are $294.58$ and $392.78\,\mathrm{MeV/fm^3}$, respectively.}
			\label{vt50}
		\end{figure}

\begin{figure}
			\includegraphics[width=\columnwidth]{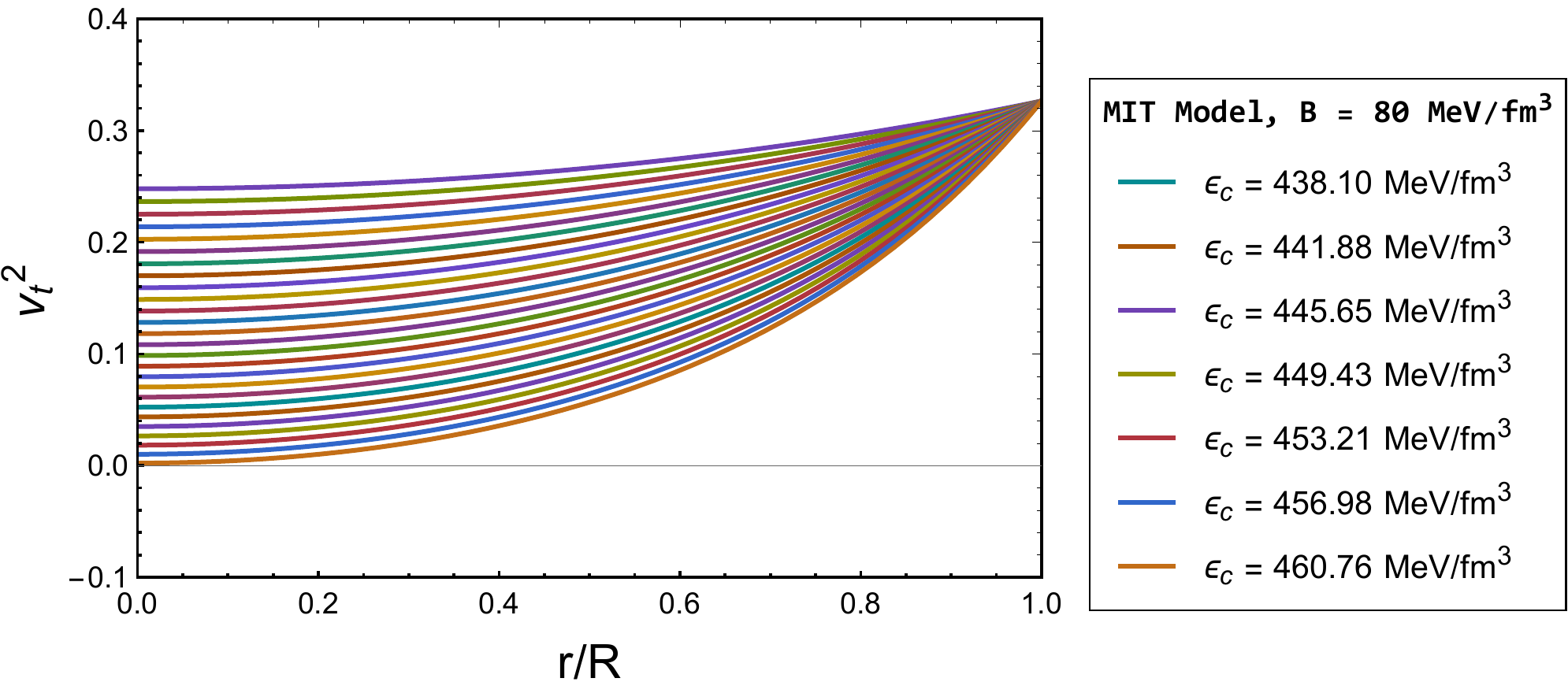}
			\includegraphics[width=\columnwidth]{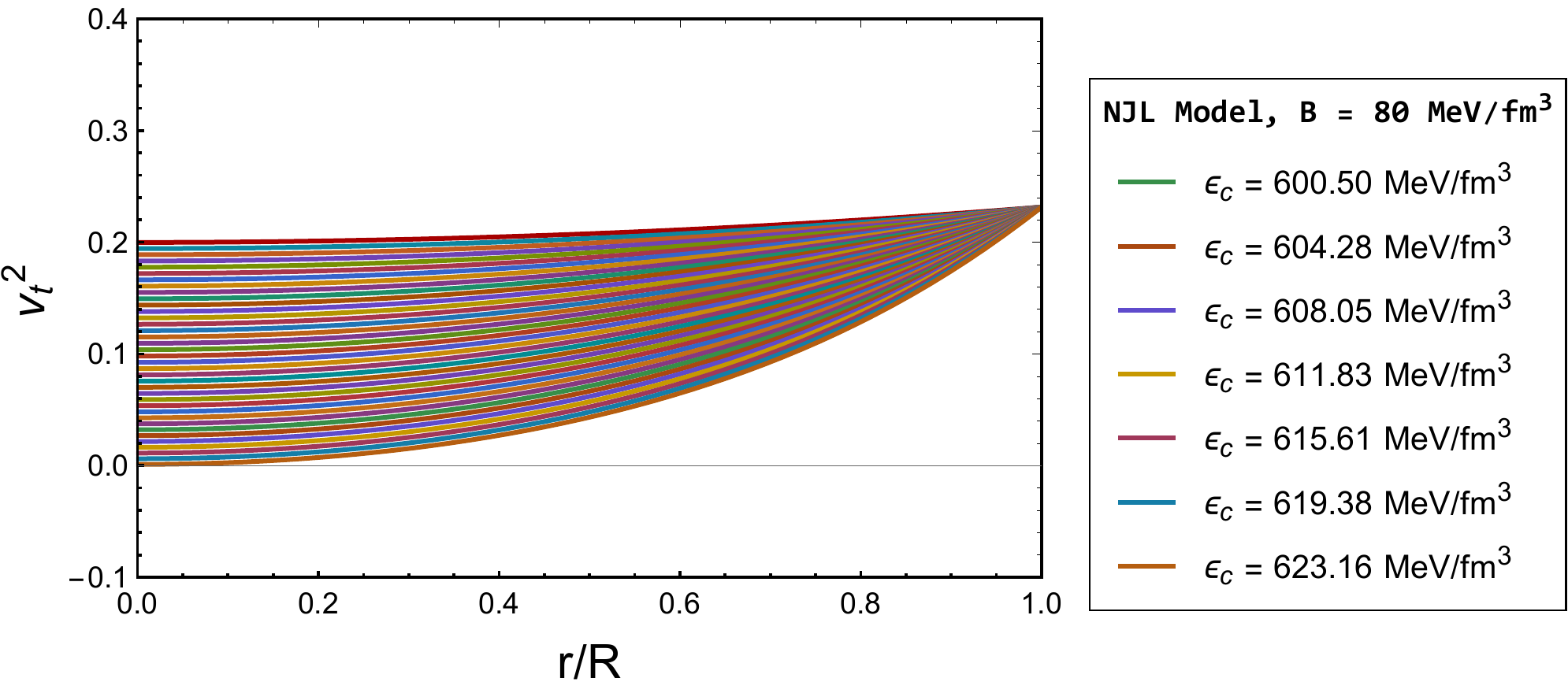}
			\caption{Squared tangential sound speeds, $v_t^2$, as a function of the radial coordinate for various central energy densities. The critical central energy densities for the MIT bag and NJL models ($B=80\,\mathrm{MeV/fm^3}$) are $460.76$ and $623.16\,\mathrm{MeV/fm^3}$, respectively.}
			\label{vt80}
		\end{figure}

In astrophysics, especially in the study of compact objects, the speed of sound is a crucial quantity. It tells us how pressure responds to changes in energy density inside the star. For an anisotropic fluid distribution, the radial and tangential sound speeds and the corresponding causalities are: \citep{Marczenko2024,Herrera1992}
\begin{align}
	v_r^2\equiv\frac{dP_r(r)}{d\epsilon(r)},\, \, \, \, \, \, \, \, \, 0 \leq v_r^2 \leq 1,
\end{align}
and
\begin{align}
	v_t^2\equiv\frac{dP_t(r)}{d\epsilon(r)},\, \, \, \, \, \, \, \, \, 0 \leq v_t^2 \leq 1.
\end{align}
These derivatives represent the material's response to compression. The stiffer the matter-meaning pressure changes more rapidly with respect to energy density-the higher the speed of sound will be. 
If the condition $v_r^{2}\leq \frac{1}{3}$ holds, it may indicate the presence of SQM \citep{Altiparmak2022, He2022, Marczenko2024}. This inequality is often associated with the conformal limit in quantum field theory, where the speed of sound squared approaches $\frac{1}{3}$ in units where the speed of light $c = 1$. In many models of dense matter, this limit serves as a theoretical upper bound for the stiffness of the EOS \citep{Sedaghat2024, Altiparmak2022, He2022}. 
\begin{figure}
	\includegraphics[width=\columnwidth]{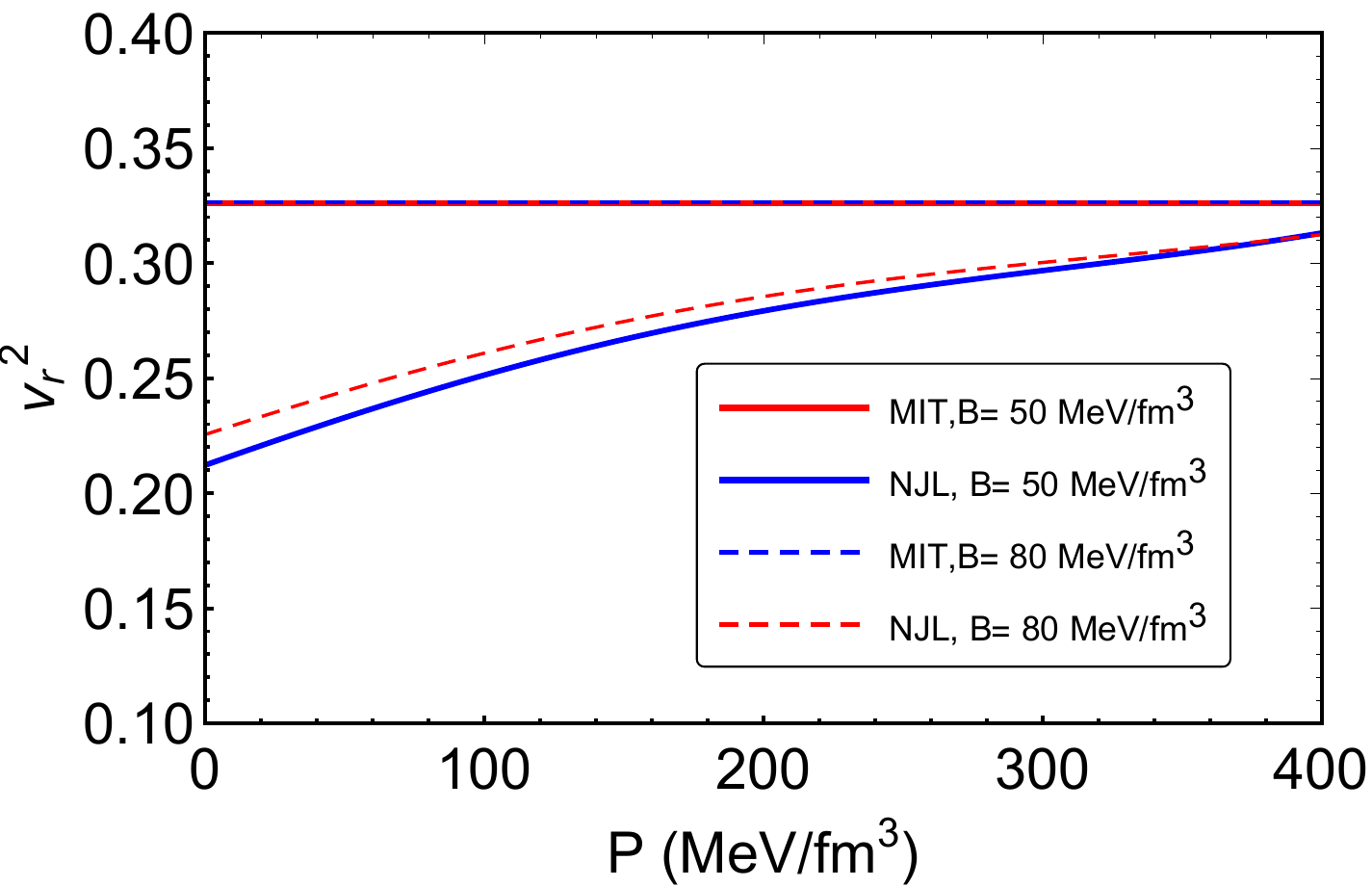}
	\caption{The squared sound speed versus pressure for the MIT bag model and the NJL model for two different bag constants, $B=50$ and $B=80\,\mathrm{MeV/fm^3}$.}
	\label{speed}
\end{figure}
 As shown in Fig.\ref{speed}, the speed of sound in the MIT bag model remains constant for all pressures, meaning that it is fixed from the surface to the center of the star. In contrast, the NJL model exhibits a very different behavior. As the pressure increases (moving from the surface toward the center of the star), the sound speed increases and approaches the asymptotic value of \(1/3\).
	This behavior is more realistic because, toward the stellar core, interactions become weaker and the system gradually approaches the behavior of free relativistic fermions. In the MIT bag model, however, the sound speed is constant and equal to that of a free relativistic gas at all pressures. As a result, it exceeds the sound speed predicted by the NJL model, leading to a stiffer EOS. We have also indicated the causality condition for tangential  velocity component in Figs. \ref{vt50} and \ref{vt80}. As the figures show,  for each value of the bag constant, There is a  critical central energy density, $\epsilon_c^{\rm crit}$, beyond which $v_t^2$ becomes negative. Furthermore, there is another stability condition so called Herrera cracking criterion \citep{Herrera1992}. The basic idea is that a local density perturbation may alter the balance between radial and tangential forces, potentially leading to the appearance of unstable regions inside the stellar interior. 	According to Herrera's criterion, potentially stable configurations satisfy
			\begin{figure}
				\includegraphics[width=\columnwidth]{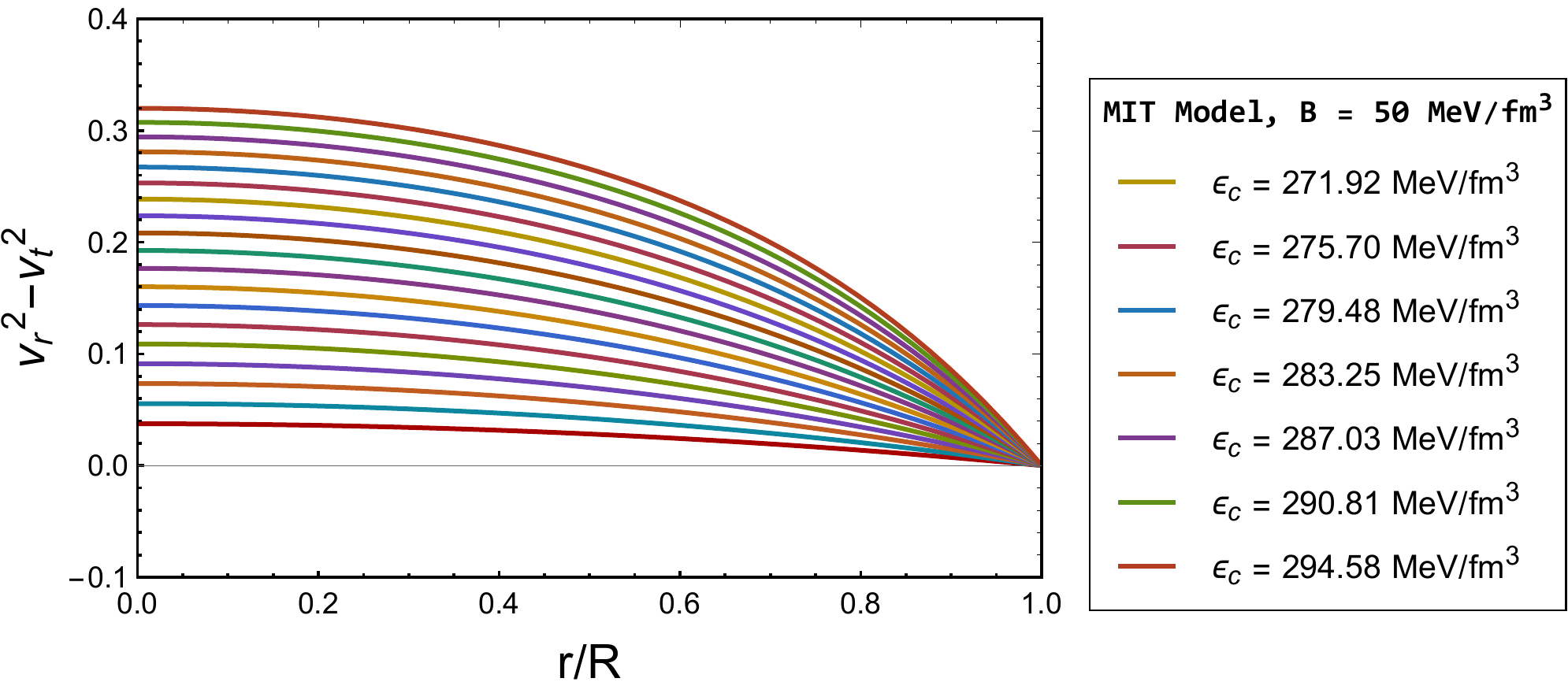}
				\includegraphics[width=\columnwidth]{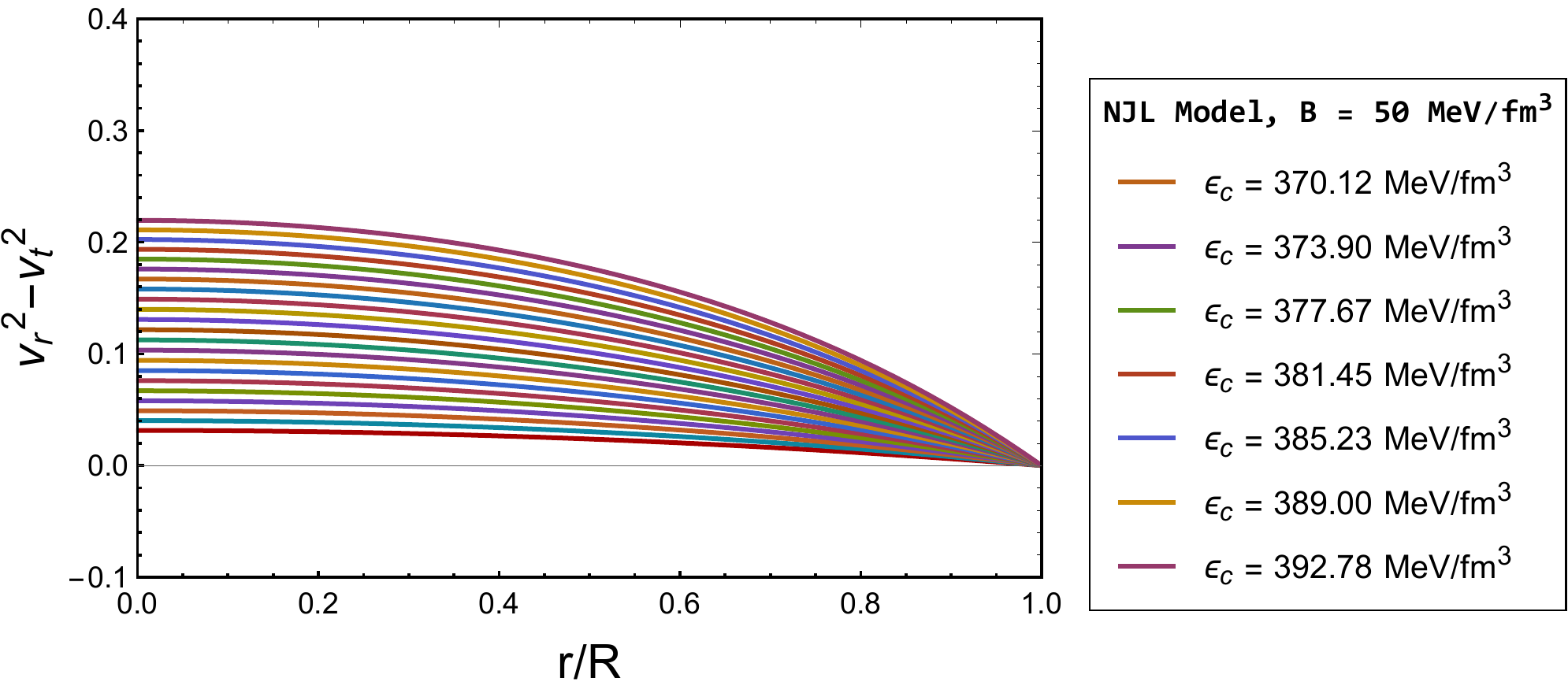}
							\caption{Difference between the squared radial and tangential sound speeds, $v_r^2 - v_t^2$, as a function of the radial coordinate for various central energy densities. The critical central energy densities for the MIT bag and NJL models ($B=50\,\mathrm{MeV/fm^3}$) are $294.58$ and $392.78\,\mathrm{MeV/fm^3}$, respectively. Horizontal lines indicate the threshold for the Herrera cracking condition.}
				\label{Herrera-condition50}
			\end{figure}
			\begin{figure}
				\includegraphics[width=\columnwidth]{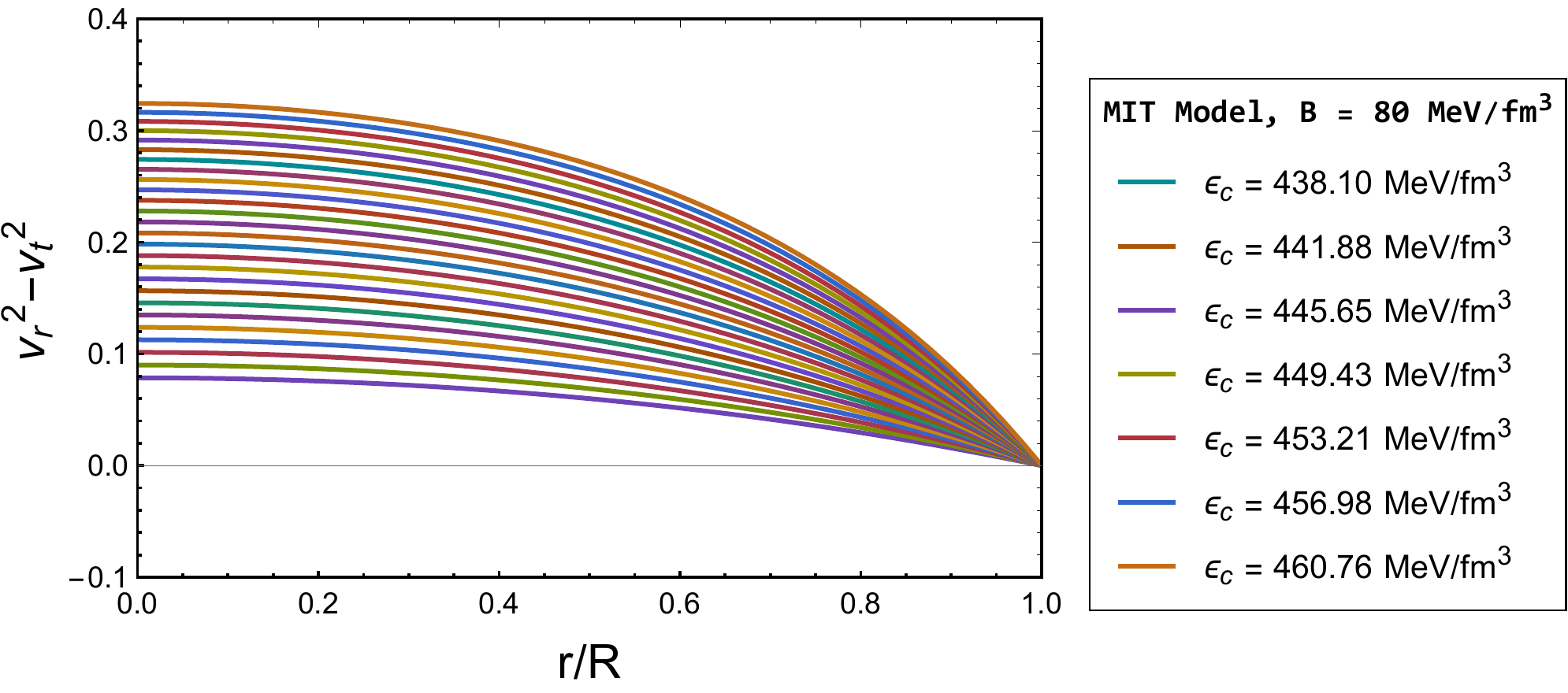}
				\includegraphics[width=\columnwidth]{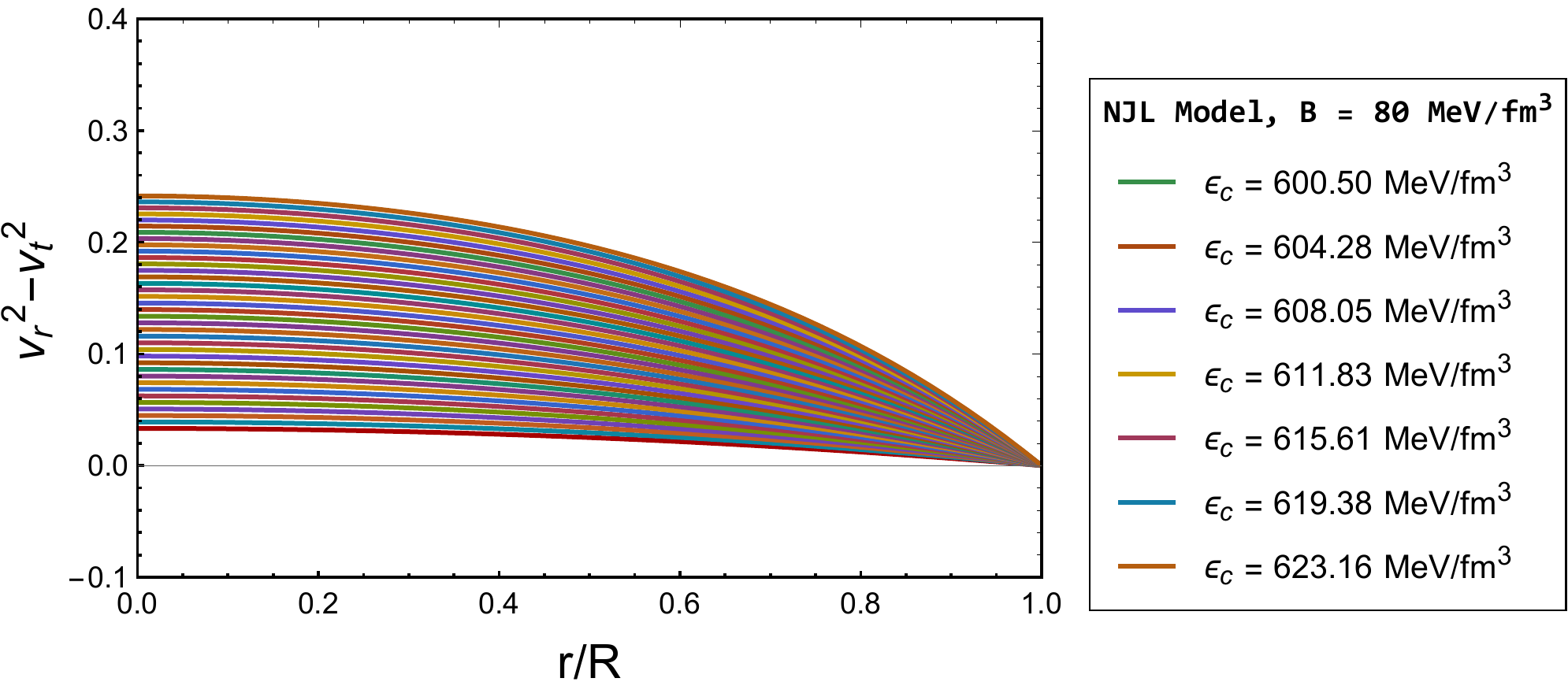}
				\caption{Difference between the squared radial and tangential sound speeds, $v_r^2 - v_t^2$, as a function of the radial coordinate for various central energy densities. The critical central energy densities for the MIT bag and NJL models ($B=80\,\mathrm{MeV/fm^3}$) are $460.76$ and $623.16\,\mathrm{MeV/fm^3}$, respectively. Horizontal lines indicate the threshold for the Herrera cracking condition.}
				\label{Herrera condition80}
			\end{figure}
	\label{herreracon}
	\begin{deluxetable}{lcccc}
		\tablecaption{Herrera cracking condition for the MIT bag model and NJL model with $B=50$ and $80\,\mathrm{MeV/fm^{3}}$. $M_{PH}$ and $R_{PH}$ denote the maximum permissible gravitational mass and its corresponding radius, respectively, as determined by the Herrera cracking condition. The red lines in Figure ~\ref{mr-mn} start at $M_{PH}$ and $R_{PH}$. The quantity $\epsilon_c^{\rm crit}$ represents the maximum energy density allowed by this condition.}\label{tab:H-mit-njl}
		\tablehead{
			\colhead{Model} &
			\colhead{$M_{\rm PH}\,(M_\odot)$} &
			\colhead{$R_{\rm PH}\,(\mathrm{km})$} &
			\colhead{$\epsilon_c^{\rm crit}\,(\mathrm{MeV/fm^{3}})$} &
			\colhead{$B\,(\mathrm{MeV/fm^{3}})$}
		}
		\startdata
		MIT  & 1.71 & 12.25 & 294.58 & 50 \\
		MIT     & 1.40 & 9.87 & 460.76  & 80 \\
		NJL      & 0.89 & 8.90 & 392.78 & 50 \\
		NJL & 0.84 & 7.53 & 623.16  & 80 \\
		\enddata
	\end{deluxetable}
	\begin{align}
		-1 \leq v_t^2-v_r^2 \leq 0,
	\end{align}
	throughout the stellar interior.
			Figures \ref{Herrera-condition50} and \ref{Herrera condition80} show the Herrera cracking condition by plotting  $v_r^2 - v_t^2$ as a function of the radial coordinate for different values of the bag constant. For each EOS, we consider several values of the central energy density and calculate the corresponding $v_r^2 - v_t^2$ profiles.
	The figures indicate that if the central energy density exceeds a critical value ($\epsilon_c^{\rm crit}$), the Herrera condition is no longer satisfied. Table~\ref{tab:H-mit-njl} summarizes the obtained values of  $\epsilon_c^{\rm crit}$ along with the corresponding masses ($M_{\rm PH}$) and radii ($R_{\rm PH}$) for various bag constant values within the NJL and MIT bag models. 
\subsection{Energy Conditions}
\label{energyCon}
As we know, our NJL and MIT model should agree with the energy conditions obtained from the limitation of energy-momentum tensor, $T_{\mu\nu}$, \citep{Hawking-Ellis,Poisson}.
We can investigate the energy conditions by the results obtained for the energy density and pressure of NJL and MIT models:

	\begin{scriptsize}
	\begin{align}
	\text{Null energy condition (NEC)} &\longrightarrow P_c + \epsilon_c \ge 0, \nonumber \\
	\text{Weak energy condition (WEC)} &\longrightarrow P_c + \epsilon_c \ge 0 \text{ and } \epsilon_c \ge 0, \nonumber \\
	\text{Strong energy condition (SEC)} &\longrightarrow P_c + \epsilon_c \ge 0 \text{ and } 3P_c + \epsilon_c \ge 0, \nonumber \\
	\text{Dominant energy condition (DEC)} &\longrightarrow \epsilon_c \ge |P_c|, \nonumber
\end{align}
\end{scriptsize}
where $\epsilon_c\equiv\epsilon(r=0)$ and $P_c\equiv P_r(r=0)$ are the energy density and pressure at the center of SQS. Since $\epsilon_c$ and $P_c$ are all positive and $\epsilon_c > P_c$ in our calculations,  the energy conditions are satisfied.

	\section{Dimensionless tidal deformability and the allowed range of the bag constant in absence of CFL phase} \label{tidalcon}
	This appendix has two main objectives. First, we describe how to calculate the tidal deformability of isotropic and anisotropic SQSs and present the results for a typical bag constant, $B=50~\mathrm{MeV\,/fm^{3}}$ within MIT bag model. Second, in the absence of the CFL phase, we determine the allowed range of $B$ for both isotropic and anisotropic configurations. The lower bound on $B$ is obtained by imposing  the tidal deformability inferred from the GW170817 event, while the upper bound is determined by requiring the $M$--$R$ plots to pass through  the observational constraints from different pulsars.
	
	The observation of gravitational waves from compact-binary mergers has established tidal deformability as a powerful probe of the internal composition of compact stars. The tidal response of a star to the external gravitational field of its companion is characterized by the dimensionless tidal deformability parameter, $\Lambda$, which encodes information about the stellar equation of state and internal structure. The calculation of $\Lambda$ requires the study of linear, static, quadrupolar perturbations of the background stellar configuration. Following the standard  formalism, the metric perturbation is described by a radial function $H(r)$, whose behavior inside the star is governed by the differential equation  \textcolor{black}{ \citep{Biswas2019,  BiswasBose2025Erratum}. We adopt the corrected form of this equation as presented in \cite{BiswasBose2025Erratum}.}
			\begin{equation}
		\begin{aligned}
		\frac{d\beta(r)}{dr} ={}&
		4e^{2\lambda(r)} H(r)
		\left(
		\frac{m(r)}{r^2}
		+4\pi r P_r(r)
		\right)^2
		\\
		&+\frac{6e^{\lambda(r)}}{r^2}H(r)
		\\
		&-4\pi e^{\lambda(r)}H(r)
		\left[
		4\epsilon(r)+\textcolor{black}{4 P_r(r)+4 P_t(r)}\right]\\
		&-4\pi e^{\lambda(r)}H(r)
		\left[
		\frac{\epsilon(r)+P_r(r)}{\mathcal{A}(r)}
		\left(1+f(r)\right)
		\right]
		\\
		&-\beta(r)
		\left[
		\frac{2}{r}
		+e^{\lambda(r)}
		\left(
		\frac{2m(r)}{r^2}\right)\right]\\
		&-\beta(r)\left[e^{\lambda(r)}
		\left(4\pi r\left[P_r(r)-\epsilon(r)\right]
		\right)
		\right],
		\end{aligned}
		\end{equation}
	where, $e^{\lambda(r)}=\left(1-\frac{2m(r)}{r}\right)^{-1}$, $\beta(r)\equiv dH(r)/dr$ represents the radial derivative of the metric perturbation function, $f\equiv d\epsilon(r)/dP_r(r)$ characterizes the local response of the energy density to variations in the radial pressure,  and $\mathcal{A}(r)\equiv dP_t(r)/dP_r(r)$ represents the response of the tangential pressure to variations in the radial pressure.
	%
	%where, $A(r)=\left(1-\frac{2m(r)}{r}\right)^{-1}$ and $\beta(r)\equiv dH(r)/dr$ represents the radial derivative of the metric perturbation function, while  $f\equiv \frac{d\epsilon(r)}{dP_r(r)} $ characterizes the local response of the energy density to variations in the radial pressure and $\mathcal{A}(r)\equiv\frac{dP_t(r)}{dP_r(r)}$. 
	Once the perturbation equations are solved and the corresponding boundary conditions are imposed, the dimensionless tidal deformability parameter, $\Lambda$, can be determined from the following equation
	\begin{equation}\label{DtidalD}
	\Lambda =\frac{2}{3}k_{2}(\frac{R}{M})^{5},
	\end{equation}
	where $k_2$ denotes the dimensionless tidal Love number associated with the quadrupole ($l=2$) deformation mode of the star \citep{Postnikov}. 
	The explicit expression for $k_2$ is given by
	\begin{align}
	k_{2}& =\frac{16\sigma ^{5}}{5}(1-2\sigma )^{2}\left[ 1+\sigma (y-1)-\frac{y%
	}{2}\right]  \notag \\
	& \times \left\{ 12\sigma \left[ 1-\frac{y}{2}+\frac{\sigma (5y-8)}{2}\right]
	\right.  \notag \\
	& +4\sigma ^{3}\left[ 13-11y+\sigma \left( 3y-2\right) +2\sigma ^{2}\left(
	1+y\right) \right]  \notag \\
	& +\left. 6(1-2\sigma )^{2}\left[ 1+\sigma (y-1)-\frac{y}{2}\right] \ln
	\left( 1-2\sigma \right) \right\} ^{-1},  \label{tln}
	\end{align}
	where, $\sigma$ is defined as $M/R$, and $y$ is expressed by,
	\begin{equation}\label{conSQS}
	y=\frac{R \beta(R)}{H(R)} - \frac{4\pi R^3 \epsilon_0}{M}.
	\end{equation}
	Here, $\epsilon_0$ denotes the energy density evaluated at the  radius of the SQS \citep{Li2020}.
		\begin{figure}
		\includegraphics[width=\columnwidth]{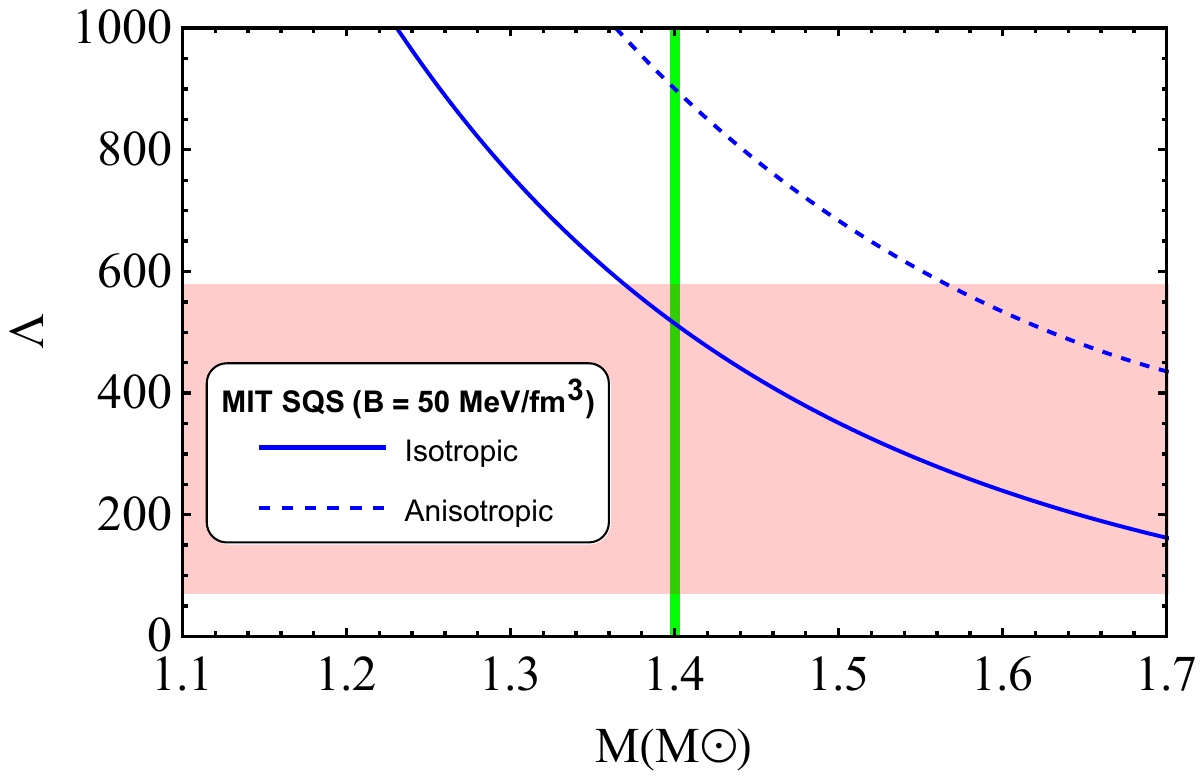}
		\caption{Dimensionless tidal deformability $\Lambda$ for anisotropic and isotropic MIT SQS configurations with $B=50\,\mathrm{MeV/fm^{3}}$ as a function of stellar mass. The shaded region indicates the observational constraint from GW170817, $70 \leq \Lambda_{1.4M_\odot} \leq 580$.}
		\label{Tidal}
	\end{figure}
	\begin{figure*}[htbp]
		\centering
		
		\begin{minipage}{0.48\textwidth}
			\centering
			\includegraphics[width=\textwidth]{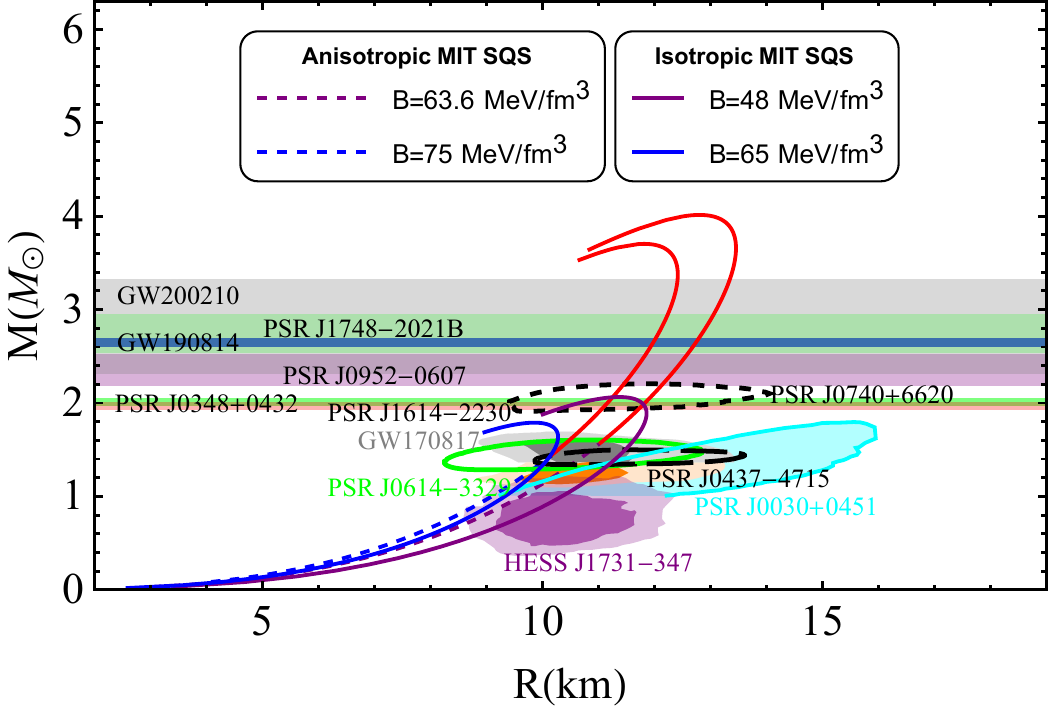}
		\end{minipage}
		\hfill
		\begin{minipage}{0.48\textwidth}
			\centering
			\includegraphics[width=\textwidth]{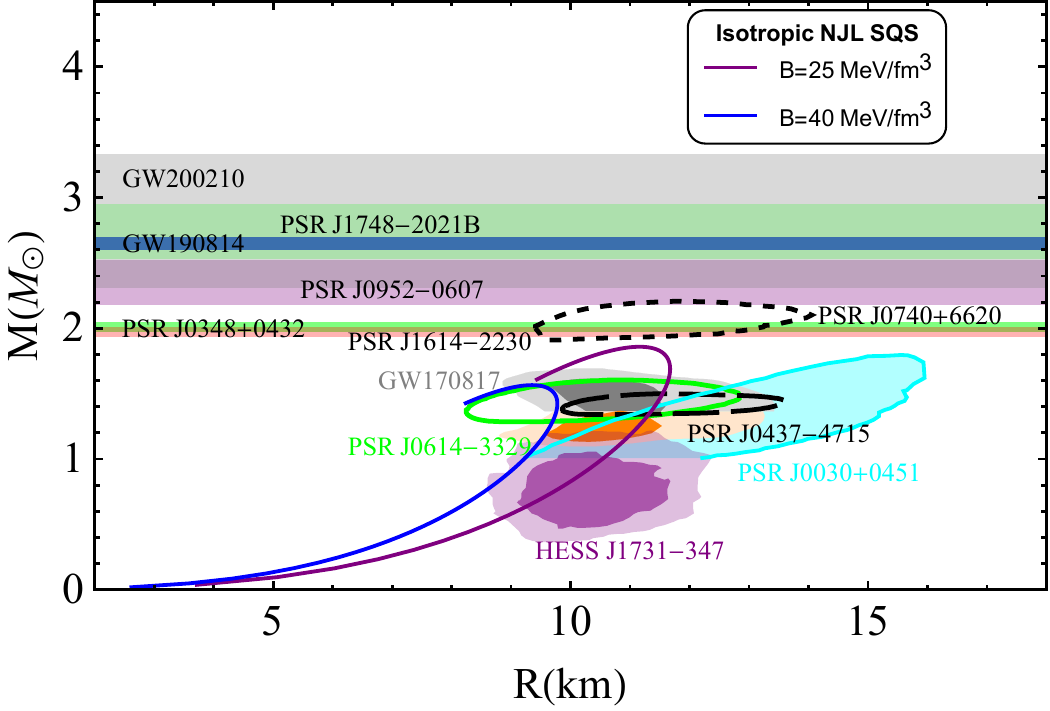}
		\end{minipage}
		
%		\vspace{0.3cm}
%		
%		\begin{minipage}{0.48\textwidth}
%			\centering
%			\includegraphics[width=\textwidth]{tidal_njl_iso_cfl.pdf}
%		\end{minipage}
%		\hfill
%		\begin{minipage}{0.48\textwidth}
%			\centering
%			\includegraphics[width=\textwidth]{tidal_njl_aniso_cfl.pdf}
%		\end{minipage}
		
			\caption{The left panel: Mass–radius relations for SQSs in the isotropic and anisotropic MIT bag model  for $B_{min}$ and $B_{max}$. The right panel: Mass–radius relations for SQSs in the isotropic NJL model  for $B_{min}$ and $B_{max}$. The description of observational horizontal bands and contour lines are the same as those presented in Figure~\ref{mr-mn}}
				\label{mr}
	\end{figure*}
%	\begin{figure}
%		\centering			\includegraphics[width=8.5cm]{MR_MIT_Aniso_Iso_No_CFL.pdf}
%				\caption{\textcolor{black}{Mass--radius relations of SQSs based on the MIT bag model for isotropic and anisotropic configurations and different values of the bag constant $B$. The observational horizontal bands and contour lines are the same as those presented in Figure~\ref{mr-mn}.}}
%		\label{mr}
%	\end{figure}
	\begin{deluxetable}{cccccccc}
		\tabletypesize{\scriptsize}
		\tablecaption{
				Properties of SQSs based on the isotropic
				and anisotropic MIT bag model and the isotropic NJL model for allowed range of bag constants in absence of CFL phase. $M_{\rm PH}$ and $R_{\rm PH}$ denote the maximum physically allowed gravitational mass and its corresponding radius, respectively. The quantity $\epsilon_c^{\rm crit}$ represents the maximum central energy density allowed by the causality condition. The quantity $\Lambda_{1.4M_\odot}$ represents the dimensionless tidal deformability of a $1.4\,M_\odot$ star, with the observational constraint from GW170817 given by $70\leq\Lambda_{1.4M_\odot}\leq580$.
				\label{tab:mit-njl-tidal}
		}
		\tablehead{
			\colhead{Configurations} &
			\colhead{$M_{\rm TOV}(M_\odot)$} &
			\colhead{$R_{\rm TOV}(\mathrm{km})$} &
			\colhead{$M_{\rm PH}(M_\odot)$} &
			\colhead{$R_{\rm PH}(\mathrm{km})$} &
			\colhead{$\epsilon_c^{\rm crit}(\mathrm{MeV/fm^{3}})$} &
			\colhead{$\Lambda_{1.4M_\odot}$} &
			\colhead{$B(\mathrm{MeV/fm^{3}})$}
		}
		\startdata
		\multicolumn{8}{c}{\textbf{MIT bag model}} \\
		\tableline
		Isotropic & 2.06 & 11.37 & 2.06 & 11.37 & -- & 577 & $B_{\min}=48$ \\
		Isotropic & 1.79 & 9.85 & 1.79 & 9.85 & -- & 254.89 & $B_{\max}=65$ \\
		Anisotropic &\color{black} 4.01 &\color{black} 12.81 &\color{black}1.56 &\color{black} 11.02 & \color{black}370.12 &\color{black} 578.38 & \color{black}$B_{\min}=63.6$ \\
		Anisotropic & 3.70 & 11.82 & 1.44 & 10.15 & 434.32 & 426.81 & $B_{\max}=75$ \\
		\tableline
		\multicolumn{8}{c}{\textbf{NJL model}} \\
		\tableline
		Isotropic & 1.86 & 11.16 & 1.86 & 11.16 & -- & 579.30 & $B_{\min}=25$ \\
		Isotropic & 1.57 & 9.35 & 1.57 & 9.35 & -- & 182.76 & $B_{\max}=40$ \\
		\enddata
	\end{deluxetable}
	In Fig.~\ref{Tidal}, we present $\Lambda$ as a function of the stellar mass for anisotropic and isotropic SQS configurations obtained from the MIT bag model with $B=50\,\mathrm{MeV/fm^{3}}$. The shaded band indicates the observational constraint on the tidal deformability inferred from the GW170817 event for a compact star with a mass of $1.4M_\odot$, which requires $70 \leq \Lambda_{1.4M_\odot} \leq 580$.
			As shown in Fig.~\ref{Tidal}, the isotropic MIT bag model with
		$B=50\,\mathrm{MeV/fm^{3}}$ gives
		$\Lambda_{1.4M_\odot}=514.06$, which lies within the observationally
		allowed range $70\leq\Lambda_{1.4M_\odot}\leq580$ inferred from GW170817. In contrast, the corresponding anisotropic
		configuration with $B=50\,\mathrm{MeV/fm^{3}}$ yields
	\textcolor{black}{	$\Lambda_{1.4M_\odot}=898.34$}, which is outside the allowed range. 
		
	 It is now expected  to obtain  the allowed range of $B$ for both isotropic and anisotropic configurations of MIT and NJL  models  in absence of CFL phase.
		 The permissible ranges of $B$ are determined by imposing the tidal deformability constraint from GW170817 together with the observed mass--radius constraints of compact stars, as illustrated in Figure~\ref{mr}. It should be mention the solid red lines in this figure are due to causality condition for the tangential sound speed ($0 \leq v_t^2 \leq 1$). For the NJL model, only the isotropic configurations are considered in this analysis. The anisotropic NJL configurations are not discussed because their maximum physically allowed masses do not reach $1.4M_{\odot}$. Therefore, they cannot provide physically relevant configurations for evaluating the tidal deformability at $1.4M_{\odot}$, and a corresponding constraint on the bag constant $B$ is not meaningful in this case.  
		In summary, we have  shown that within the allowed range of $B$, SQS configurations without the CFL phase are not consistent with observational evidence for SQSs with masses greater than $2.06\,M_\odot$. The corresponding results have been summarized in  Table~\ref{tab:mit-njl-tidal}. Motivated by this finding, we investigate the inclusion of the CFL phase in Section~\ref{CFL}.
			\section*{Acknowledgements}We wish to thank the Shiraz University Research Council.
					
%%%%%%%%%%%%%%%%%%%%%%%%%%%%%%%%%%%%%%%%%%%%%%%%%%%%%%%%%%%%%%%%%%%%%%%%%%%%%%%%%%%
%\clearpage
\FloatBarrier
\bibliographystyle{aasjournalv7}
\bibliography{references}
\end{document}